%% file: main.tex
\documentclass{article}
\usepackage{comment}
\usepackage{jheppub} %
\usepackage{graphicx} 
\usepackage{appendix}
\usepackage{lmodern}
\usepackage{amsmath}
\usepackage{mathtools}
\usepackage{cancel}
\usepackage{xfrac}
\usepackage{bm}
\usepackage{mathrsfs}
\usepackage[compatibility=false]{caption}
\usepackage{xcolor}
\usepackage{graphicx}
\usepackage{subcaption}
\usepackage{dirtytalk}
\usepackage{slashed}
\usepackage{braket}
\usepackage{slashed}
\usepackage{simplewick}

\allowdisplaybreaks

\newcommand{\vk}{\vec{k}}
\newcommand{\vp}{\vec{p}}
\newcommand{\vq}{\vec{q}}
\newcommand{\vz}{\vec{z}}
\newcommand{\vx}{\vec{x}}
\newcommand{\vy}{\vec{y}}
\newcommand{\vl}{\vec{\ell}}
\newcommand{\pr}{ {p^{\prime}} }

\def\psibar{\bar{\psi}}
\newcommand{\f}[1]{/\!\!\!{#1}}
\newcommand{\ob}[1]{\,\,\overbracket[0.4pt]{\!\!#1\!\!}\,\,}

\def\htm{\hat{t}}
\def\hum{\hat{u}}
\newcommand{\vppone}{\vp_{1,\perp}}
\newcommand{\vpptwo}{\vp_{2,\perp}}
\newcommand{\vkp}{\vk_\perp}
\newcommand{\vqp}{\vq_\perp}
\newcommand{\vlp}{\vl_\perp}
\newcommand{\abs}[1]{\left\vert #1 \right\vert}
\newcommand{\nc}{N_C}
\newcommand{\alphaem}{\alpha_{EM}}
\newcommand{\alphas}{\alpha_S}
\newcommand{\fq}{f_q}
\newcommand{\Rminus}{R^-}

\newcommand{\intnlonlt}{
	\int d x_A \, d^2 \vppone \,
	d x_B \, d^2 \vpptwo \,
	d^2 \vkp \, d y \, d^2 \vlp \nonumber \\
	&\quad \times \delta \left( x_A + x_{k} - \frac{q^+}{p_A^+} - \frac{1}{2yp_A^+ x_Bp_B^-}\abs{\vlp}^2 \right) \nonumber \\
	&\quad \times \delta \left( x_B(1-y) - \frac{q^-}{p_B^-} \right) 
	\delta^{(2)} ( \vppone + \vpptwo + \vkp - \vqp - \vlp )
}

\usepackage[normalem]{ulem}
\definecolor{ISnewText}{RGB}{0,115,190}    
\definecolor{ISnewLine}{RGB}{90,180,240}   
\definecolor{ISoldText}{RGB}{205,60,100}   
\definecolor{ISoldLine}{RGB}{245,130,160}  
\newcommand{\ISnewul}{\bgroup\markoverwith{\textcolor{ISnewLine}{\rule[-0.55ex]{2pt}{0.8pt}}}\ULon}
\newcommand{\ISoldul}{\bgroup\markoverwith{\textcolor{ISoldLine}{\rule[-0.55ex]{1.5pt}{0.8pt}\hspace{1.5pt}}}\ULon}
\newcommand{\IS}[1]{\ifmmode{\color{ISnewText}#1}\else{\color{ISnewText}[IS:~\ISnewul{#1}]}\fi}
\newcommand{\ISold}[1]{\ifmmode{\color{ISoldText}#1}\else{\color{ISoldText}[old:~\ISoldul{#1}]}\fi}

\title{Drell-Yan production at high transverse momentum in $p$-$A$ at Next-to-Leading Twist}

\author[a]{R.~Datta}
\affiliation[a]{Department of Physics and Astronomy, Wayne State University, 666 W. Hancock St., Detroit, MI 48201.}

\author[a]{R.~Dolan}

\author[a]{E.~Kolbusz}

\author[b]{I.~Soudi}
\affiliation[b]{Fakult\"{a}t f\"{u}r Physik, Universit\"{a}t Bielefeld, D-33615 Bielefeld, Germany.}

\author[c,d,e]{C.~Sirimanna}
\affiliation[c]{Department of Physics, Duke University, Durham, NC 27708.}
\affiliation[d]{Cyclotron Institute, Texas A\&M University, College Station, TX 77843.}
\affiliation[e]{Department of Physics and Astronomy, Texas A\&M University, College Station, TX 77843.}

\author[a]{A.~Majumder}

\author[a]{S.~A.~Jahan}

\author[a]{S.~F.~M.~Mehdi}
 
\author[a]{J.~A.~Raj}

\abstract{We calculate general expressions for Drell-Yan production at Next-to-Leading Order (NLO) and nuclear enhanced Next-to-Leading Twist, applied to the case of $p$-$p$ and $p$-$A$ collisions. Unlike prior attempts, we focus on the hard sector, where the transverse momentum of the dilepton ($q_\perp$) is of the order of the mass of the pair ($Q$): $\Lambda_{QCD} \ll q_\perp \sim Q$.  The entire set of diagrams, including some that have been neglected in prior analyses, is studied. The incoming hard partons undergo soft rescattering off gluons or quarks in a nucleon, prior to the hard interaction in another nucleon, that leads to the formation of the high $q_\perp$ dilepton pair. In the high energy limit, the largest corrections from scattering emanate from diagrams where the scattered gluon has an $x\ll 0.1$. We demonstrate that there are only 24 leading diagrams where the $x$ of the soft parton can become very small. Evaluating these, and combining with known resummed results at low $q_\perp \ll Q$ (using the Collins-Soper-Sterman prescription), we calculate the entire $q_\perp$ differential cross section, as well as $R_{pA}$, the $A$-scaled ratio of the $p$-$A$ to the $p$-$p$ cross section. The existence of these 2 different functional forms at low and high $q_\perp$ is shown to yield the non-monotonic structure in $R_{pA}$. }

\date{\today}

\begin{document}

\maketitle

\section{Introduction}
\label{Sec:intro}
\input{intro}

\section{Kinematics, Assumptions and Notation}
\label{Sec:assumption}
\input{kinematics}
\section{Drell-Yan at Leading Order, Leading and Next-to-Leading Twist} 
\label{Sec:LOLTandNLT}
\input{Sect_2_LO_and_NLT}

\section{Simple Phenomenology at Leading Order and Next-to-Leading Twist}
\label{Sec:LONLT-numerical}
\input{LONLT-numerical}

\section{Drell-Yan at Next-to-Leading Order, and Leading Twist}
\label{Sec:NLO_LT}
\input{Sect_3_NLO_and_LT}

\section{Next-to-Leading Order and Next-to-Leading Twist}
\label{Sec:NLO_NLT_diagram_discussion}
\input{Sect_NLO_NLT_qqbar_soft_G_t_channel}

\subsection{Leading diagrams at NLO and NLT from soft gluon scattering}
\label{Sec:NLO_NLT_leading}
\input{Sect_NLO_NLT_leading_expressions}

\section{Contributions from Asymmetric Scattering and Unitarization}
\label{Sect_non_central}
\input{Sect_NonCentralCut}

\section{Numerical Estimates for Drell-Yan at RHIC energies}
\label{Sec:NLO-NLT-numerical}
\input{Sect_Numerical}

\section{Summary and Outlook}
\label{Sec:summary}
\input{summary_outlook}

\acknowledgments 

The authors thank A.~Akbarov, G.~Fehmer, W.~Han, and N.~Senthilkumar for early discussions on the project.
This work was supported in part by the U.S. Department of Energy (DOE) under grant number DE-SC0013460. The work of C.~S. and E.~K. was also partially supported by the National Science Foundation (NSF) under grant number OAC-2004571, within the framework of the \textsc{Jetscape} collaboration. C.~S. was also supported in part by the U.S. DOE under grant number DE-FG02-05ER41367. 
I.S. acknowledges support by the Deutsche Forschungsgemeinschaft (DFG, German Research Foundation) through the CRC-TR 211 `Strong-interaction matter under extreme conditions'– project number 315477589 – TRR 211.
S.~A.~J. was supported in part by the U.S. DOE under grant number DE-SC0021969. S.~F.~M.~M. was supported in part by the U.S. DOE under grant number DE-SC0007983. J.~A.~R. was supported in part by the U.S. DOE under grant number DE-FG02-92ER40713.

\bibliographystyle{JHEP}
\bibliography{refs}

\end{document}

%% file: intro.tex

The Drell-Yan process~\cite{Drell:1970wh}, leading to the production of an $e^+ e^-$ or $\mu^+ \mu^-$ pair in a hadronic collision, represents one of the early successes of factorized perturbative QCD~\cite{Collins:1983ju}. 
At the time of this writing, Drell-Yan calculations in $p$-$p$ collisions have been extended to Next-to-Next-to-Leading Order (NNLO)~\cite{Hoche:2014uhw} (at leading twist), yielding reliable comparisons with experimental data. However, challenges remain in some Drell-Yan observables that have to be calculated at next-to-leading twist (NLT), particularly in the case of nuclear enhanced higher twist, as in $p$-$A$ collisions (and by extension in $A$-$A$ collisions).

In a $p$-$A$ collision, two types of nuclear enhanced initial-state effects are expected: The shadowing of the parton distribution functions of the nucleons in the nucleus~\cite{EuropeanMuon:1983wih}, and the pre-scattering~\cite{Cronin:1974zm} and (possible) energy-loss of the partons~\cite{Gavin:1991qk} from the proton prior to (or during) the production of the virtual photon that leads to the dilepton pair. Both of these scattering and energy-loss processes, along with the amount of shadowing, affect the differential cross section of the dilepton pair with an invariant mass of $Q > 0$ and a transverse momentum of $\vec{q}_T$ (in the remainder of this paper we will use $\vec{q}_\bot$ instead). 

Over a period of 30 years, generations of experiments from Fermilab to RHIC  have measured a bump like structure (or a jump) in the ratio of the differential cross section, as a function of (increasing) $q_\perp$, in $p$-$A$ divided by the $q_\perp$ differential cross section in $p$-$p$, scaled by the nuclear mass number $A$~\cite{NA10:1987azm,Alde:1990im,NuSea:1999egr,Leung:2018tql}. In all cases, the ratio is below unity at low $q_\perp$, then suddenly transitions to a value above unity around $2$~GeV, with or without a bump. Ignoring a possible slow drift of the location of the bump with the $\sqrt{s_{\rm NN}}$ of the collision, this structure has been noticed in the region $2~{\rm GeV} \lesssim q_\perp \lesssim 5~{\rm GeV}$, with a dilepton mass in the region $5~{\rm GeV} \lesssim Q \lesssim 8~{\rm GeV}$ (between the $J/\psi$ and $\Upsilon$ peaks). While there have been great advances in the theoretical description of Drell-Yan in $p$-$A$ collisions~\cite{Guo:1997it,Fries:1999jj,Fries:2000da,Fries:2002mu,Xing:2011fb,Ke:2024ytw,Alrashed:2021csd}, none of these papers has either addressed or succeeded in describing this bump (or jump) like structure. 
In this paper, we take the first step in understanding this non-monotonic structure in the ratio.

Following the classic work of Ref.~\cite{Collins:1984kg}, one can express the Drell-Yan differential cross section, in $p$-$p$, as a function of the transverse momentum ($q_\perp$), mass ($Q$) and rapidity ($Y$) as a sum of two contributions. 
A portion where $q_\perp \ll Q$, which includes the resummation of large logarithms, and a portion where $q_\perp \sim Q$, evaluated order-by-order in $\alpha_S$:
\begin{align}
\frac{\mathrm{d}^3\sigma}{\mathrm{d}Q^2\,\mathrm{d}Y\,\mathrm{d}q_\bot^2}
&=
\frac{4\pi^2\alpha_{EM}^2}{3 N_C Q^2 s}  \int \frac{\mathrm{d} b_\perp b_\perp}{2\pi} \,
 J_0 (b_\perp q_\perp) \sum_{j,a,b} e_j^2 
\,f_{a/A}(x_A, b_\perp, \mu, \zeta_A)
\,f_{b/B}(x_B, b_\perp, \mu, \zeta_B)
\nonumber\\
& +
\frac{4\pi^2\alpha_{EM}^2}{3 N_C Q^2 s}
\mathcal{Y}(q_\perp,Q,x_A,x_B)\;. \label{CSS-qT}
\end{align}
In the first line of the equation above, $b_\perp$ is the magnitude of the impact parameter, conjugate to the transverse momentum $q_\perp$. 
$J_0$ is the zeroth order Bessel function of the first kind. 
The factors $f_{(a,b)/(A,B)} (x_{A,B}, b_\perp, \mu, \zeta_{A,B}) $
represent the evolved transverse momentum dependent parton distribution functions (TMDPDFs), in impact parameter form, with the renormalization and rapidity scales $\mu$ and $\zeta_{A,B}$ respectively~\cite{Collins:2011zzd}. 
The first term with TMDPDFs is dominant at $q_\perp \ll Q$ and has large logarithmic corrections resummed within it. 
The second term with the $\mathcal{Y}(q_\perp,Q, x_A, x_B)$ is dominant and finite at $q_\perp \sim Q \gg \Lambda_{QCD}$.

Although the above decomposition into low and high $q_\perp$ portions has been demonstrated at leading twist in $p$-$p$, it is not clear whether this separation holds at next-to-leading twist in $p$-$A$. 
In this paper, we will assume that a separation similar to that in Eq.~\eqref{CSS-qT} holds. 
While a prescription for incorporating medium effects within the Sudakov factors of the TMDPDFs has been outlined in Ref.~\cite{Alrashed:2021csd}, no scheme of transition (matching) from the low $q_\perp$ to the high $q_\perp$ part exists. 
In this paper, we will discuss a matching procedure and also evaluate the in-medium corrections at high-$q_\perp$.

The low-$q_\perp$ portion in Eq.~\eqref{CSS-qT} above will be calculated using calibrated TMDPDFs tuned to both deep-inelastic scattering (DIS) and a subset of Drell-Yan (DY) data~\cite{Alrashed:2021csd}. 
In a sense, for the $q_\perp \ll Q$ part, we will be reproducing results that have already been calculated in Ref.~\cite{Alrashed:2021csd}, with only one parameter ($Q_0$) slightly readjusted to yield a better fit to the PHENIX Drell-Yan data. 
The main thrust of this paper will be to calculate the high-$q_\perp$ part of the formula above, at next-to-leading twist, and match the low-$q_\perp$ with the high-$q_\perp$ part of the calculation. 

In contrast to all prior efforts to calculate Drell-Yan production in $p$-$A$ from a multiple scattering perspective~\cite{Guo:1997it,Fries:1999jj,Fries:2000da,Fries:2002mu,Xing:2011fb,Ke:2024ytw}, the current effort, in the high-$q_\perp$ region, will decompose the contribution from the nuclear side into two separate Transverse Momentum Dependent Parton Distribution Functions (TMDPDFs). 
One of these will involve a hard parton, that interacts with the opposing hard parton from the proton, leading to the production of a high $Q^2$ dilepton, and the other will involve a softer parton which introduces a scattering on the hard parton from the proton. 
In this effort, we will assume that this factorization into multiple initial TMDPDFs holds at high $Q^2$~\cite{Rogers:2010dm}, i.e., factorization extends to next-to-leading twist~\cite{Qiu:1990xy,Qiu:1990xxa}.
The decomposition into multiple TMDPDFs naturally allows for an estimation of transverse momentum dependent shadowing effects in numerical comparisons with data. 
While experimentally constrained shadowing formulations exist for integrated parton distribution functions~\cite{Eskola:2009uj,Eskola:2016oht}, to date, there are no shadowing prescriptions for TMDPDFs (though one may surmise this from the work of Ref.~\cite{Alrashed:2021csd}). 

Yet another aspect that has not been given sufficient attention is the role played by off-forward or generalized transverse momentum dependent parton distribution functions (G-TMDPDFs)~\cite{Diehl:2003ny,Meissner:2009ww}. 
As we will demonstrate in Sec.~\ref{Sec:LOLTandNLT}, these functions (or rather the imaginary part of these functions) naturally arise in the consideration of pre-scattering or re-scattering of the hard partons, prior to or after the hard interaction that leads to a virtual photon~\cite{Xing:2011fb}. 
In this paper, we will consider processes where a hard parton in the proton in $p$-$A$ collisions will scatter twice, off two separate nucleons in a nucleus $A$. 
In both these scatterings, the hard parton from the proton \emph{could} encounter GTMDPDFs that are shadowed due to their presence in a nucleus. 
We will demonstrate that these off-forward functions are only dominant at $q_\perp \ll Q$, and will be subsumed within a $\hat{q}$-like formalism~\cite{Xing:2011fb}. 
This implies replacing the exact parton distribution function with an averaged transverse momentum distribution (which integrates out many properties of GTMDPDFs). 
It goes without saying that at present, no parametrizations of nuclear shadowing for GTMDPDFs exist.

In the interest of computational consistency, we will reformulate higher twist corrections, at high-$q_\perp$, in terms of regular forward TMDPDFs, with transverse widths parametrized in Ref.~\cite{Alrashed:2021csd} and used in the low-$q_\perp$ part of the calculation. 
We confine the calculation to only regular TMDPDFs as these appear in the leading terms at high transverse momentum ($q_\perp$), where $q_\perp \sim Q \gg \Lambda_{QCD}$. 
We demonstrate that, in this region, leading contributions involve TMDPDFs that do not have an off-forward component. 
In the following sections, we will first consider all possible contributions at NLO and NLT, in terms of Feynman diagrams (some of which have never been considered before). 
We will work under the assumption that the intrinsic transverse momentum of partons within a nucleon, denoted by $k_\perp$, is non-perturbative in origin: $k_\perp \sim \Lambda_{\rm QCD}$. 
For calculations at large $q_\perp \sim Q$, we will only retain 
contributions that are enhanced by the length of the nucleus (an $A^{\sfrac{1}{3}}$ enhancement). In this limit, only 24 of the 128 possible central cut diagrams contribute (these have to be combined with the corresponding 24 left and 24 right cut diagrams).

The remainder of the paper is organized as follows: 
In Sec.~\ref{Sec:assumption}, we delineate the specific momentum region where our calculations are carried out. 
In Sec.~\ref{Sec:LOLTandNLT}, we recall the basic process of Drell-Yan at leading order and leading twist, and then consider modifications from next-to-leading twist (NLT), where we first encounter the effects of scattering off soft quarks in the nucleus.
Calculations of Drell-Yan at next-to-leading order (NLO) and leading twist are presented in our notation in Sec.~\ref{Sec:NLO_LT}, for completeness.
The entire set of diagrams are discussed in Sec.~\ref{Sec:NLO_NLT_diagram_discussion}, and the leading diagrams in the limit $q_\bot \sim Q \gg \Lambda_{QCD}$ are identified. 
Results for leading diagrams at NLO and NLT from both soft gluon and quark scattering are presented and discussed in Secs.~\ref{Sec:NLO_NLT_leading},~\ref{Sec:NLO_NLT_leading_Q}. 
The contributions from left and right cut diagrams, where both scatterings are in the amplitude or in the complex conjugate are discussed in Sec.~\ref{Sect_non_central}.
Numerical simulations are presented in Secs.~\ref{Sec:LONLT-numerical} and~\ref{Sec:NLO-NLT-numerical}. Here the low-$q_\perp$ portion will be reproduced from Ref.~\cite{Alrashed:2021csd} and the high-$q_\perp$ part includes TMDPDFs factorized into a product of a collinear (integrated) PDF and a Gaussian in transverse momenta.  
A summary and outlook to upcoming work, in particular, an outlook to a more realistic calculation, is presented in Sec.~\ref{Sec:summary}.

%% file: kinematics.tex

All calculations in this paper will be in the high energy limit. 
In the case of Drell-Yan in a $p+p$ reaction, the opposing protons (with momenta $p_A$ and $p_B$) will be considered in the Breit frame, where 
$
p_A = (p_A, 0, 0, p_A) \equiv (p_A^+,0,0,0)
$
and
$
p_B = (p_B, 0, 0, -p_B) \equiv (0,p_B^-,0,0).
$
In the case of a $p+A$ reaction, the nucleus $A$ will always be in the ($+$)-direction with
$
P_A = (P_A^+ , 0,0,0) = A(p_A^+ ,0,0,0),
$
where $p_A$ is the average momentum per nucleon. 
Both $p_A^+$ and $p_B^-$ will constitute the largest scales in the problem, with 
$s_{\rm NN} = 2p_A^+ p_B^- + 2M^2 \simeq 2p_A^+ p_B^- \rightarrow \infty$. 
The partonic Mandelstam variable $\hat{s} \simeq 2 x_A x_B p_A^+ p_B^-$ will also be considered large, though much smaller than the corresponding hadronic variable ($\hat{s} \ll s$). 
The targeted experimental data engender a dilepton mass $Q$ between $4.8 - 8.2$~GeV~\footnote{Large mass Drell-Yan data are usually taken above the mass of the $J/\psi$ and below the mass of the $\Upsilon$.}, with a transverse momentum $q_\perp$, that lies between $1-6$~GeV. 
The incoming parton momenta $p_1^+ = x_A p_A^+$ and $p_2^- =  x_B p_B^- $ are limited by the momentum of the outgoing virtual photon and the recoiling jet with momentum $l$, such that
\begin{align}
    &p_1 + p_2 = l + q 
    \implies \hat{s} = (p_1 + p_2)^2 = 2p_1^+ p_2^- = Q^2 + 2 q \cdot l\;.
\end{align}

The focus of this paper is on the pre-scattering and stimulated emission experienced by hard partons, which will eventually produce a Drell-Yan pair with a mass $Q^2= (p_{e^+} + p_{e^{-}})^2$, and magnitude of transverse momentum $q_\bot = | { \vec{p}_{e^+ \bot}} + { \vec{p}_{e^- \bot}} | \sim Q$. 
Transverse momentum exchanges with nucleons prior to the hard interaction that lead to the production of a Drell-Yan dilepton pair will involve exchanges $k$, where $k_\perp \ll Q$. 
We will demonstrate that in each case, $k^+ \ll k_\perp$, and given that the gluons emanate from nucleons (within the nucleus $A$) with momentum $(p_A^+,0,0,0)$, we will further assume that $k^- \rightarrow 0$. 
The transverse momentum of the virtual photon $q_\perp$, based on the diagram considered, can range from $k_\perp$, up to and beyond the mass of the Drell-Yan pair $Q$. 
As a result, there are two scale hierarchies in this effort,
\begin{align}
    & k^- \ll k^+ \ll k_\perp \sim q_\perp \ll Q \lesssim \sqrt{\hat{s}} \ll \sqrt{s_{\rm NN} } 
    \,\,{\rm for\,\, LO \, resummed \,\, diagrams,   } 
    \nonumber \\
    &k^- \ll k^+ \ll k_\perp \ll q_\perp \sim Q \lesssim \sqrt{\hat{s}} \ll \sqrt{s_{\rm NN} } 
    \,\,{\rm for\,\, NLO\,\, diagrams}.
    \label{eq:scale-hierarchy}
\end{align}

The first line represents the hierarchy of scales for cross sections at low $q_\perp \ll Q$. It includes realistic TMDPDFs parametrized in Ref.~\cite{Alrashed:2021csd}, where large logarithms have been resummed within Sudakov form factors included in the definition of the TMDPDF. 
The second line represents the hierarchy of scales for cross sections at high $q_\perp \sim Q$. 
Such large transverse momenta are generated by hard emission that recoils against the high-$q_\perp$ dilepton pair. 
The exact form of the TMDPDF used in this regime has a rather small effect on the numerical results at large-$q_\perp$. 
However, our analysis seems to indicate that the exact form is relevant to the matching between the low-$q_\perp$ and high-$q_\perp$ portions. 
The systematics of this will be explored elsewhere. 
In this effort, for the large $q_\perp$ regime, we will only use the simplest version of the TMDPDF where one can factorize the TMDPDF into a collinear PDF and a Gaussian in transverse momenta. 
The width of the Gaussian in transverse momenta will be set equal to that used in the low-$q_\perp$ part of the calculation.

Any calculation at Next-to-Leading Order (NLO) in $p$+$p$, involving a hard scale $Q$, will engender an extra factor of 
$\alpha_S (Q^2) \ll 1$, compared to the leading order (LO) contribution. 
However, this suppression is only obvious on integration over the transverse momentum $q_\perp$ of the dilepton.
At large transverse momentum ($q_\perp \gg \Lambda_{QCD}$) the NLO contribution actually dominates~\cite{Field:1989uq,Ellis:1981hk}. 
As we move to the case of NLO at Next-to-Leading Twist (NLT) in $p$+$A$, this will involve another factor of $\alpha_S$ due to the extra rescattering of the partons from the proton within the nucleus prior to the hard scattering that produces the virtual photon and recoiling jet. 
The suppression from the extra factor of $\alpha_S$ is compensated by the enhanced probability of secondary scattering off the larger number of nucleons from which secondary scattering can take place. 
For a nucleus with $A$ nucleons, this enhancement is typically of the order of $A^{1/3}$. 
As a result, we will only consider length enhanced NLO-NLT contributions, i.e., diagrams that scale as $\alpha_S^2 A^{1/3}$, at large $q_\perp$. 
Any diagrams at NLO-NLT that do not permit the length enhancement of $A^{1/3}$ will be ignored.

In the next section, we illustrate the first example of this as the leading order leading twist calculation is extended to next-to-leading twist. 
This example will also allow for a clear demonstration of our formalism, and how the rescattering contributions can be re-organized into gluon transverse momentum dependent parton distribution functions (gTMDPDF) and even off-forward distributions of quarks and gluons. 

%% file: Sect_2_LO_and_NLT.tex

The main results derived in this paper will be presented in Sec.~\ref{Sec:NLO_NLT_diagram_discussion}, where calculations at next-to-leading order and next-to-leading twist (NLO-NLT) will be presented. In those calculations, we will always assume that the double scattering or twist-4 matrix element, computed in the nuclear state, can always be factorized into two forward transverse momentum dependent parton distribution functions (TMDPDFs), using methods similar to those in Ref.~\cite{Kumar:2025rsa} for the case of DIS on a large nucleus. In this section, we will describe the assumptions involved in this factorization, using next-to-leading twist corrections to the leading order Drell-Yan process. 

In the process of describing the factorization of TMDPDFs at next-to-leading twist, we will encounter the issue of the scattering of hard incoming partons off soft quarks (anti-quarks). We will demonstrate that these contributions are actually comparable to the typical case of soft gluon scattering, and will play a considerable role even at NLO-NLT. The final form of the results at leading order and next-to-leading twist (LO-NLT) will allow for the construction of the virtual correction in Sec.~\ref{Sec:NLO-NLT-numerical}.

\subsection{Leading Order and Leading Twist}

In its most simple form, the Drell-Yan process describes the annihilation of a quark (with momentum $p_2$) in a nucleon $B$ with an anti-quark (with the exact anti-color of the quark), with a momentum $p_1$ in an opposing nucleon $A$ (and vice versa):
\begin{align}
    p_A + p_B \longrightarrow q_\gamma + p_X + p_Y 
    \longrightarrow p_{\ell^+} + p_{\ell^-} + p_X + p_Y\;,
\end{align}
where the states $X$ and $Y$ represent the remainder of the nucleon that does not participate in the quark-anti-quark-to-photon process. %
Hence, $p_1 = p_A - p_X$, and $p_2 = p_B - p_Y$. 
The momentum of the virtual photon is $q = p_{\ell^+} + p_{\ell^-} $, with $q^2 \equiv  Q^2 \gg \Lambda^2_{QCD}$.
In this section, we carry out the evaluation of this process at leading order and leading twist, followed by the case at next-to-leading twist.

\begin{figure}[h]
    \includegraphics{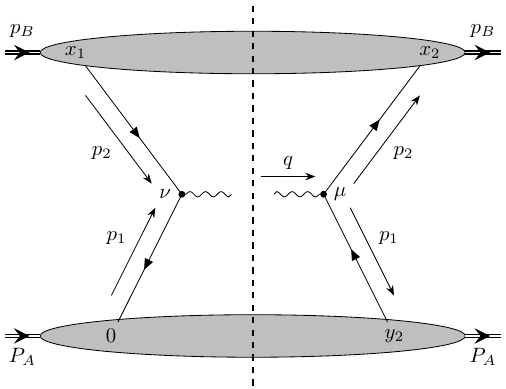}
    \centering
    \caption{A leading order leading twist diagram for Drell-Yan dilepton production.}\label{fig:LOLT}
\end{figure}

At leading order and at leading twist, one of the two diagrams contributing to Drell-Yan dilepton production is that in Fig.~\ref{fig:LOLT}. 
In this case, the quark emanates from nucleon $B$, and the anti-quark from nucleon $A$. 
One may easily incorporate the opposite case using the appropriate PDF, based on the flavor of the nucleon, and the flavor of the quark/anti-quark. 
The diagram is drawn as a cross section, with the amplitude on the left of the cut (dashed line), and the complex conjugate on the right of the cut. 
All diagrams in this effort will be drawn using cut diagrams. 

The cross section for diagram in Fig.~\ref{fig:LOLT}, may be decomposed into its leptonic and hadronic parts:
\begin{align}
    d \sigma = \frac{d^3 p_{\ell^+} d^3 p_{\ell^-}}{ (2\pi)^6 2E_{\ell^+} 2E_{\ell^-}}   
    \frac{1}{2E_A 2E_B | v_A - v_B |}\frac{\mathcal{L}_{\mu \nu} W^{\mu \nu} }{Q^4} \;.
    \label{eq:basic_cross_section}
\end{align}
In the above equation, $|v_A - v_B|\simeq 2$ is the relative velocity of the incoming nucleons (with energies $E_A$ and $E_B$). 
In the single photon approximation, the leptonic tensor is given as
\begin{align}
    \mathcal{L}_{\mu \nu} = \frac{4}{3}e^2 \left[ q_\mu q_\nu - Q^2 g_{\mu \nu}   \right]\;. 
    \label{eq:leptonic_tensor}
\end{align}
Due to the Ward identity $q^\mu W_{\mu \nu} = q^\nu W_{\mu \nu} = 0$, the term proportional to $q_\mu q_\nu$ in the leptonic tensor does not contribute to the cross section.

The hadronic tensor is different in each case. 
We work out the leading examples to illustrate our methodology. 
In the case of leading order (LO) and leading twist (LT), we obtain:
\begin{align}
    W_1^{\mu \nu} &= e^2 f_q^2 {\rm Disc.} \left[ \int d^4 y_2 \langle\,\, \underbracket[.4pt]{\!\!p_A \ob{ p_B | \psibar_i}(y_2) \gamma^\mu \psi_i\!\!}\,\,(y_2) 
    \,\,\underbracket[0.4pt]{\!\!\psibar_j(0) \gamma^\nu \ob{\psi_j(0) | p_B} p_A\!\!} \,\, \rangle \right] e^{-iq\cdot y_2} \nonumber \\ 
 &= e^2f_q^2 \sum_{X,Y}\int d^4 y_2   {\rm Tr} \left[ 
 \langle Y | \psi_j(0) |p_B\rangle \langle p_B | \psibar_i(y_2) | Y \rangle 
 \gamma^\mu    \langle p_A | \psi_i(y_2) | X \rangle 
 \langle X | \psibar_j(0) | p_A \rangle \gamma^\nu \right] 
 e^{-iq\cdot y_2} \nonumber \\
 &= e^2 f_q^2 \sum_{X,Y} \int d^4 p_1 \delta^4 (p_1 - p_A + p_X) 
 d^4 p_2 \delta^4 (p_2 - p_B +p_Y) (2\pi)^4 \delta^4 ( p_1 + p_2 - q) \nonumber \\
 &\times {\rm Tr} \left[ \langle Y | \psi_j(0) | p_B \rangle  \langle p_B | \psibar_i(0) |Y \rangle  
 \gamma^\mu  \langle p_A | \psi_i(0) | X \rangle \langle X | \psibar_j(0) | p_A \rangle \gamma^\nu\right]\;.
\end{align}
In the equation above $| X \rangle, |Y \rangle$ represent arbitrary states which are summed over, thus 
$\sum_X | X \rangle \langle X | = \sum_Y | Y \rangle \langle Y | = 1 $. The subscripts $i,j$ refer to color indices. The factor $f_q$ accounts for the fractional charges of the quarks. 
In the third line of the equation above, we have carried out all position integrals and decoupled the incoming quark and anti-quark matrix elements. We will carry out this step at the start of the evaluation of each and every diagram that follows. The incoming quark matrix element, combined with its respective delta function, can be simplified as
\begin{align}
    T^B_q(p_2) &\equiv \sum_Y\delta^4(p_2 - p_B + p_Y ) 
    \langle Y | \psi_j(0) | p_B \rangle  \langle p_B | \psibar_i(0) |Y \rangle  \nonumber \\
    &= \sum_Y \int \frac{d^4 y_2}{(2\pi)^4}  e^{-i p_2 y_2}  
    \langle Y | \psi_k(0) | p_B \rangle  \langle p_B | \psibar_k(y_2) |Y \rangle  \frac{\delta_{i,j}}{N_C} \nonumber \\
    &\simeq \frac{\gamma^\mu}{2} \frac{\delta_{j,i}}{N_C}\int \frac{d^4 y_2}{ (2\pi)^4} e^{-i p_2 \cdot y_2} 
    \langle p_B | \psibar(y_2) \frac{\gamma_\mu}{2} \psi(0) | p_B \rangle\;. 
    \label{eq:quark_matrix_element}
\end{align}
In the equation above, we have ignored parity violating ($\gamma^5$) terms, and terms with $\sigma^{\mu \nu}$ that lead to Boer-Mulders functions~\cite{Boer:1997nt,Boer:2003cm}. Since $|p_B\rangle$ is colorless, the color indices $i,j$ in the amplitude and its complex conjugate have to be the same. Repeated indices (like $k$) will always imply implicit summation (unless explicitly excluded). In the final line, we suppress the summed color indices. In all following matrix elements, we will not make this color algebra explicit, other than the overall factor. However, this should always be expected to be included. 
While the steps above are trivial and have been repeated in almost all prior calculations, we will delve into the underlying assumptions, as these will be used in more complicated diagrams below. 
When boosted to the Breit frame where the nucleon moves with large $p_B^-$ and the parton momenta obey the hierarchy $p_2^- \gg p_{2,\perp} \gg p_2^+ \rightarrow 0$, the matrix element $\langle p_B | \psibar \gamma^- \psi | p_B \rangle \propto p_B^-$ is enhanced by the boost.
The $\gamma_\perp$ and $\gamma^+$ projections are suppressed by powers of $M/p_B^-$, because they involve the smaller components of the quark field.
Keeping only the leading (large-component) term simplifies the quark matrix element to
\begin{align}
    T^B_q(p_2) &\simeq \frac{\gamma^+}{2} \frac{\delta_{j,i}}{N_C} \int \frac{d^4 y_2}{ (2\pi)^4} e^{-i p_2 \cdot y_2} 
    \langle p_B | \psibar(y_2) \frac{\gamma^-}{2} \psi(0) | p_B \rangle\;.
    \label{eq:leading_projection_quark_matrix_element}
\end{align}
The anti-quark matrix element can be similarly simplified using the assumption that $p_1^+ \gg p_{1,\perp} \gg p_1^- \rightarrow 0$, in the opposing nucleon $(A)$ (with explicit color indices on the fermion operators suppressed):
\begin{align}
    T^A_{\bar{q}} (p_1) &= \delta^4 (p_1 - p_A + p_X)    
    \langle p_A | \psi(0) | X \rangle \langle X | \psibar(0) | p_A \rangle \nonumber \\
    &= \frac{\gamma^-}{2} \frac{\delta_{i,j}}{N_C} \int \frac{d^4 x_2}{(2\pi)^4} e^{-ip_1 \cdot x_2} 
    {\rm Tr.}\left[ \frac{\gamma^+}{2} \langle p_A | \psi(x_2) \psibar (0) | p_A \rangle \right]\;.
    \label{eq:antiquark_matrix_element}
\end{align}

The full hadronic tensor now has the generic form 
\begin{align}
    W_1^{\mu \nu } &\propto \int d p_1 d p_2  \delta^4(p_1 + p_2 - q) {\rm Tr.} \left[ T^B_q (p_2)   \gamma^\mu T^A_{\bar{q}}(p_1) \gamma ^\nu \right]\;,
\end{align}
In the limit $p_1^+ \gg p_{1,\perp} \gg p_1^- \rightarrow 0$ and $p_2^- \gg p_{2,\perp} \gg p_2^+ \rightarrow 0 $, we obtain a simplification of the 4 dimensional $\delta$-function as
\begin{align}
    \delta^4 (p_1 + p_2 -q) = \delta (p_1^+ - q^+) \delta(p_2^- - q^-) \delta^2(\vec{p}_{1,\perp} + \vec{p}_{2,\perp} - \vec{q}_\perp )\;.
\end{align}
In this limit, $p_1^-$ and $p_2^+$ can be integrated out, yielding $\delta(x_2^+) \delta(y_2^-) $. This yields
\begin{align}
    W_1^{\mu \nu} &=  \int dx_A d x_B d^2 p_{1,\perp} d^2 p_{2,\perp} H_1^{\mu \nu} 
    (2\pi)^4 \delta \left( x_A - \frac{q^+}{p_A^+} \right) 
    \delta \left( x_B - \frac{q^-}{p_B^-}\right)
    \delta^2 (\vec{p}_{1,\perp} + \vec{p}_{2,\perp} - \vec{q}_{\perp}  ) \nonumber \\
    &\times \frac{(4\pi \alpha_{EM} f_q)^2}{N_C} f_A(x_A, p_{1,\perp}) f_B(x_B, p_{2,\perp}),
    \label{eq:W1-final-form}
\end{align}
where the hard scattering element $H_1^{\mu \nu} = {\rm Tr.} \left[  \gamma^+ \gamma^\mu \gamma^- \gamma^\nu \right]/4 $ and the transverse momentum dependent parton distribution functions are given as in Ref.~\cite{Collins:1981uw}. With color indices suppressed (and similarly for the anti-quark distribution),
\begin{align}
    f_B(x_B, p_{2,\perp} ) &= \int \frac{d y_2^+  d^2 y_{2,\perp}} {(2\pi)^3} 
    e^{-ix_B p_B^- y_2^+ + i \vec{p}_{2,\perp} \cdot \vec{y}_{2,\perp}} 
    \langle p_B | \psibar(y_2) \frac{\gamma^-}{2} \psi(0) | p_B \rangle\;.
\end{align}

Using the relation $-g_{\mu \nu} H_1^{\mu \nu} = 2$, we obtain the squared matrix element ($ \mathcal{L}_{\mu \nu} W^{\mu \nu} / Q^4 $) of the leading order leading twist process as
\begin{align}
    |\mathcal{M}_1|^2 &=  \int dx_A d x_B d^2 p_{1,\perp} d^2 p_{2,\perp}  
    (2\pi)^4 \delta \left( x_A - \frac{q^+}{p_A^+} \right) 
    \delta \left( x_B - \frac{q^-}{p_B^-}\right)
    \delta^2 (\vec{p}_{1,\perp} + \vec{p}_{2,\perp} - \vec{q}_{\perp}  ) \nonumber \\
    &\times \frac{128 \pi^2 \alpha_{EM}^2 f_q^2}{3 Q^2 N_C} f_A(x_A, p_{1,\perp}) f_B(x_B, p_{2,\perp})\;.
    \label{eq:M_LO_LT}
\end{align}

In impact parameter space, this is easily rewritten as
\begin{align}
    |\mathcal{M}_1|^2 &=  \int dx_A d x_B d^2 b_\perp 
    e^{-i \vec{b}_\perp \cdot \vq_\perp} 
    (2\pi)^2 \delta \left( x_A - \frac{q^+}{p_A^+} \right) 
    \delta \left( x_B - \frac{q^-}{p_B^-}\right)  \nonumber \\
    &\times \frac{128 \pi^2 \alpha_{EM}^2 f_q^2}{3 Q^2 N_C} 
    f_A(x_A, \vec{b}_\perp) f_B(x_B, \vec{b}_\perp)\;.
\end{align}

\subsection{Leading Order and Next-to-Leading Twist}

\begin{figure}[h]
    \includegraphics{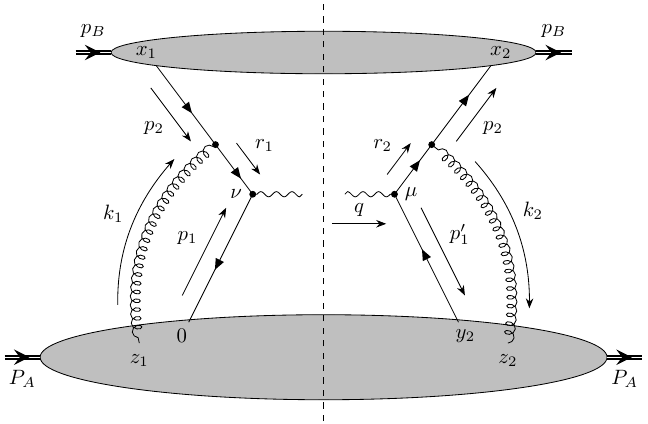}
    \centering
    \caption{A next-to-leading twist contribution to the leading order diagram for Drell-Yan dilepton production, involving soft gluons from the nucleus.}\label{fig:LONLT}
\end{figure}

We now consider the case of leading order and next-to-leading twist. 
One of these contributions is represented by the diagram in Fig.~\ref{fig:LONLT}. 
Other contributions will include the case of double scattering on the left or right of the cut line. 
One will notice that the blob representing a nucleus with momentum $P_A = A p_A$ is shown as a larger gray ellipse compared to the proton with momentum $p_B$. 
This is done to avoid any confusion regarding the side that represents the nucleus.
We will always consider the nucleus to travel in the positive $z$-direction with $p_A^+$ large and $p_A^- , p_{A,\bot} \simeq 0$.
The proton will always travel in the negative $z$-direction with $p_B^-$ large and $p_B^+ , p_{B,\bot} \simeq 0$.

A comment on terminology is warranted: We refer to this diagram as Leading Order and Next-to-Leading Twist. 
A quick observation of the diagram indicates that the order of coupling is $g^2 \sim \alpha_S$, and thus one could refer to it as a next-to-leading order contribution.
In this paper, couplings of the hard process via scattering off soft gluons from the nucleus will not be considered to constitute a higher order. 
In a large nucleus, several of these contributions will be length enhanced i.e., each factor of $\alpha_S$ that corresponds to scattering will contain a factor of $A^{1/3}$. 
Thus, these contributions could scale as $\alpha_S A^{1/3} \gtrsim 1$~\cite{Luo:1992fz,Luo:1993ui,Luo:1994np,Guo:1997it}.
As a result, these contributions are not as suppressed as one may na\"{i}vely imagine. 
We will only consider length enhanced contributions and ignore those that are not length enhanced. 
Next-to-leading order contributions, considered in the subsequent sections, will refer to couplings of radiated gluons or quarks (anti-quarks). 
In order to distinguish from the hard gluons radiated into the final state, or hard incoming gluons in the initial state (e.g., in the case of Compton scattering), we refer to the gluons in Fig.~\ref{fig:LONLT}, and similar gluons in all subsequent diagrams, as \emph{scattering gluons}.

In this and all diagrams in this paper, we will use $A^- = 0$ gauge. 
The nuclear state will be decomposed into the product of two nucleon states, with one nucleon state producing the anti-quark and the other nucleon state producing the soft gluon: 
\begin{align}
    \langle P_A | \mathcal{O}_Q \mathcal{O}_G | P_A \rangle 
    = C(p_\alpha, p_\beta, \Delta) 
    \langle p_\beta - \Delta | \mathcal{O}_Q | p_\beta + \Delta \rangle  
    \langle p_\alpha + \Delta | \mathcal{O}_G | p_\alpha - \Delta \rangle\;.
    \label{eq:twist-4-to-twist-2}
\end{align}
In the equation above, $\mathcal{O}_Q, \mathcal{O}_G$ are quark and gluon operator products, and $p_\alpha, p_\beta$ are the mean momenta of the nucleon states that source the gluon and the anti-quark respectively. 
Note that the total momentum in both the amplitude and complex conjugate is $p_\alpha + p_\beta$, with a correlated off-set of $\Delta$ between amplitude and complex conjugate. 
The factor $C(p_\alpha, p_\beta, \Delta)$ is a measure of this correlation and can be calculated given a knowledge of the nuclear wave-function. 
The momentum offset is actually determined by the exchanged partons; we leave the factor $\Delta$ undetermined above, allowing for the partonic portion of the diagram to set $\Delta$. 
In some cases, the topology of the diagram will permit partons to acquire a momentum offset that will balance this hadronic momentum offset while maintaining a length enhancement, and in some cases, the offset will not be allowed in conjunction with length enhancement.

The Feynman rule for the hadronic tensor of the diagram in Fig.~\ref{fig:LONLT} can be straightforwardly written as
\begin{align}
   W_2^{\mu \nu} &= \int d^4 x_1 d^4 x_2 d^4 z_1 d^4 z_2 d^4 y_2 
   \langle \ob{p_B | 
    \psibar}(x_2) (-ig t^a) \gamma^\zeta 
    \!\int\! \frac{d^4 r_2}{ (2\pi)^4} \frac{ -i\f{r}_2}{r_2^2 - i\epsilon}  
    e^{-ir_2\cdot (z_2 - y_2) } (-ie)\gamma^\mu 
     e^{-iq\cdot y_2}\nonumber \\
    &\times  C(p_\alpha, p_\beta, \Delta) \langle p_\beta \ob{- \Delta | \psi}(y_2)
    \ob{\psibar(0) | p_\beta +} \Delta \rangle 
    (ie)\gamma^\nu \int \frac{d^4 r_1}{(2\pi)^4} \frac{ i\f{r}_1}{r_1^2 + i\epsilon}
    e^{ir_1\cdot z_1}
    (ig t^b) \gamma^\eta \ob{\psi(x_1) | p_B} \rangle
    \nonumber \\
    &\times \langle p_\alpha \ob{+ \Delta | A^a_{\zeta}} (z_2)  
    \ob{A^b_\eta (z_1) | p_\alpha -} \Delta \rangle
     \delta^4(x_1 - z_1) \delta^4(x_2 - z_2)\;.
\end{align}
Throughout this paper, in all diagrams, the incoming partons from the proton will be located at $x_1,x_2$, the hard partons from the nucleus will be at $y_2,0$, and the soft partons at $z_1,z_2$. 
In many cases, some of these locations will be duplicates. 
For example, in the case above, the locations $x_1 = z_1$ and $x_2 = z_2$. 
This is indicated by the delta functions on the last line of the equation above.

The cut line in Fig.~\ref{fig:LONLT} indicates the presence of a sum over identical states on either side of the cut.  
Each \emph{soft} matrix element can be decomposed with the cut as
\begin{align}
    \langle p_B | \psibar(z_2) | X \rangle \langle X | \psi(z_1) | p_B \rangle
    &= e^{i(p_B - p_X)\cdot(z_2 - z_1)} 
    \langle p_B | \psibar(0) | X \rangle \langle X | \psi(0) | p_B \rangle, \nonumber \\
    \langle p_\beta - \Delta | \psi(y_2) | Y \rangle 
    \langle Y | \psibar(0) | p_\beta + \Delta \rangle 
    &= e^{i(p_\beta -\Delta - p_Y )\cdot y_2} \langle p_\beta - \Delta | \psi(0) | Y \rangle 
    \langle Y | \psibar(0) | p_\beta + \Delta \rangle \nonumber \\
    \langle p_\alpha + \Delta | A^a_\zeta (z_2) |Z \rangle 
    \langle Z | A^b_\eta (z_1) | p_\alpha - \Delta \rangle 
    &= e^{i(p_\alpha + \Delta - p_Z) \cdot z_2} e^{-i(p_\alpha - \Delta - p_Z) \cdot z_1}
    \nonumber \\
    &\times \langle p_\alpha + \Delta | A^a_\zeta (0) |Z \rangle 
    \langle Z | A^b_\eta (0) | p_\alpha - \Delta \rangle\;. 
    \label{eq:extracted-phases-fig-2}
\end{align}
In the products above, we have already set $x_1 = z_1$ and $x_2 = z_2$.   
The hadronic momenta that appear in the lines above, e.g., $p_B - p_X, p_\beta - \Delta -p_Y, p_\alpha + \Delta - p_Z$ can now be replaced with partonic momenta by introducing the  obvious $\delta$-functions
\begin{align}
    &\int d^4 p_2 \delta^4 (p_2 - p_B + p_X)  
    \int d^4 p_1^{\prime} \delta^4 ( p_1^{\prime} - p_\beta + \Delta + p_Y ) \nonumber \\
    &\times \int d^4 k_1 \delta^4( k_1 - p_\alpha + \Delta + p_Z ) 
    \int d^4 k_2 \delta^4(k_2 - p_\alpha - \Delta + p_Z)\;. 
     \label{eq:introduced-deltas-fig-2}
\end{align}
Including all other phase factors, and integrating over all space-time locations, we obtain
\begin{align}
 (2 \pi)^4 \delta^4 ( p_2 + k_2 - r_2) 
 (2 \pi)^4 \delta^4 (p_2 + k_1 - r_1) 
(2 \pi)^4 \delta^4 ( r_2 + p_1^{\prime} - q)\;.
\end{align}
The first two $\delta$-functions above can be used to replace the integrals over the internal momenta, setting $r_1 = p_2 + k_1$, and $r_2 = p_2 + k_2$.
The last $\delta$-function will remain un-integrated as the overall four momentum conserving $\delta$-function: $(2\pi)^4 \delta^4 ( p_1^{\prime} + k_2 + p_2 - q)$. 
The 4 introduced $\delta$-functions in Eq.~\eqref{eq:introduced-deltas-fig-2} can now be recombined with the hadronic matrix elements, as done in Eqs.~(\ref{eq:quark_matrix_element}, \ref{eq:leading_projection_quark_matrix_element}, \ref{eq:antiquark_matrix_element}), to obtain
\begin{align}
    T_q^{p_B} (p_2) &\simeq \frac{\gamma^+}{2} \frac{\delta_{j,i}}{N_C} 
    \int \frac{d^4 x_2}{ (2\pi)^4} e^{-i p_2 \cdot x_2} 
    \langle p_B | \psibar(x_2) \frac{\gamma^-}{2} \psi(0) | p_B \rangle\;, \nonumber \\
    T_{\bar{q}}^{p_\beta} (p_1^{\prime}) &\simeq \frac{\gamma^-}{2} \frac{\delta_{k,l}}{N_C} 
    \int \frac{d^4 y_2}{(2\pi)^4} e^{-ip_1^{\prime} \cdot y_2} 
    {\rm Tr.}\left[ \frac{\gamma^+}{2} 
    \langle p_\beta - \Delta | \psi(y_2) \psibar (0) | p_\beta + \Delta \rangle \right]\;, 
    \nonumber \\
    {T_g}_{\zeta \eta}^{p_\alpha}(k_1,k_2) &\simeq \frac{ g_{\zeta +} g_{\eta +} \delta^{a,b}}{N_C^2 - 1}  \int 
    \frac{d^4 z_1 d^4 z_2}{ (2\pi)^4 (2\pi)^4} e^{i (k_1\cdot z_1 - k_2\cdot z_2)} 
    \langle p_\alpha + \Delta | {A^c}^{+} (z_2) {A^c}^+ (z_1) | p_\alpha - \Delta \rangle\;. 
    \label{eq:q_qbar_g_matrix_element_Fig_2}
\end{align}
In the last equation, the gluon matrix element contains an implied sum over adjoint color, where the color indices have been suppressed. 
In $A^-=0$ gauge, for gluons emanating from a nucleus traveling in the ($+$)-direction, the dominant component of the gauge field is $A^+$~\cite{Majumder:2009ge}. 
This can be easily reasoned from linear response as presented in the appendix of Ref.~\cite{Majumder:2009ge}. 
Since, in this paper, we are concerned with the leading terms at next-to-leading twist, we will eschew any further discussion of the sub-leading components of the gauge field or the gauge link in the definition of the TMDPDF~\cite{Collins:2011zzd}.

In addition to the above simplifications, we also simplify the two internal propagators, 
\begin{align}
    \frac{e^{ik_1 \cdot z_1}}{r_1^2 + i\epsilon } &\simeq 
    \frac{e^{i (k_1^+ z_1^- + k_1^- z_1^+ - \vk_{1,\perp}\cdot \vz_{1, \perp} ) } }
    { 2 p_2^- (p_2^+ + k_1^+) - |\vk_{1,\perp} + \vp_{2,\perp} |^2  + i \epsilon} 
    \simeq \frac{e^{i (k_1^+ z_1^- + k_1^- z_1^+ - \vk_{1,\perp}\cdot \vz_{1, \perp} ) } }
    { 2 p_2^- k_1^+ - |\vk_{1,\perp} + \vp_{2,\perp} |^2  + |\vp_{2,\perp}|^2 + i \epsilon} 
    \nonumber \\
    \frac{e^{-ik_2 \cdot z_2}}{r_2^2 - i\epsilon } &\simeq 
    \frac{e^{-i (k_2^+ z_2^- + k_2^- z_2^+ - \vk_{2,\perp}\cdot \vz_{2, \perp} ) } }
    { 2 p_2^- (p_2^+ + k_2^+) - |\vk_{2,\perp} + \vp_{2,\perp} |^2  - i \epsilon} 
    \simeq \frac{e^{-i (k_2^+ z_2^- + k_2^- z_2^+ - \vk_{2,\perp}\cdot \vz_{2, \perp} ) } }
    { 2 p_2^- k_2^+ - |\vk_{2,\perp} + \vp_{2,\perp} |^2  
    + |\vp_{2,\perp}|^2 
    - i \epsilon}\;.
    \label{eq:denominators_double_gluon_scatt_no_rad}
\end{align}
In the denominators of the above equations, only terms that scale as $\lambda^2 Q^2$ (or lower powers of $\lambda$) are retained. 
The scale of hard momenta such as $p_1^+ , p_2^-$ is $Q$, while the scale of softer transverse momenta $k_\perp \sim \lambda Q$, where $\lambda \ll 1$.
The approximations in Eq.~\eqref{eq:denominators_double_gluon_scatt_no_rad} lead to the neglecting of $k_1^-$ and $k_2^-$ from all factors other than the phase factors $\exp{ [ i ( k_1^- z_1^+ - k_2^- z_2^+ ) ]}$. 
Integrating out $k_1^-, k_2^-$ leads to $\delta(z_1^+) \delta(z_2^+)$, restricting the gluon matrix element to only the ($-$) and ($\perp$) spatial components, i.e. $z_1^+ = z_2^+ = 0$.
In the rightmost equality, we set $p_2^+ = \sfrac{|\vp_{2,\perp}|^2}{(2p_2^-)} + \delta p_2^+$. We expect $\delta p_2^+ \rightarrow 0$, and thus have neglected it in the equations  above. 
The absence of ${p_1^{\prime}}^-$  from all terms other than phase factors allows this momentum component to be integrated out, leading to $ \delta(y_2^+)$.
Similarly, integrating out $\delta p_2^+$ leads to $\delta (x_2^-)$. 

Before carrying out integrations of $k_1^+,k_2^+$, we shift ${p_1^\prime}^+ \rightarrow {p_1^\prime}^+ - k_2^+ $. This removes the small factor of $k_2^+$ from the 
$\delta ( {p_1^\prime}^+ + k_2^+ - q^+ )$ [changing only the ($+$)-component of the $\delta$-function to $\delta ({p_1^\prime}^+  - q^+ ) $] and introduces an $\exp{(ik_2^+ y_2^-)}$ phase factor. 
The factors of $k_1^+, k_2^+ $ can now be integrated via contour integration, yielding
\begin{align}
\int dk_1^+ \frac{e^{i (k_1^+ z_1^-  - \vk_{1,\perp}\cdot \vz_{1, \perp} ) } }
{ 2 p_2^- k_1^+ - (\vk_{1,\perp}^2 + 2\vp_{2,\perp} \cdot \vk_{1,\perp} )  + i \epsilon} 
&= -\frac{2\pi i \theta(-z_1^-)}{2p_2^-} 
e^{ i \frac{(\vk_{1,\perp}^2 + 2\vp_{2,\perp} \cdot \vk_{1,\perp} ) }{2p_2^-} z_1^- 
 - i \vk_{1,\perp} \cdot \vz_{1,\perp} }\;,
  \label{eq:contour_integration_fig_2} \\
\int dk_2^+ \frac{e^{-i [k_2^+ (z_2^- - y_2^-)  - \vk_{2,\perp}\cdot \vz_{2, \perp} ] } }
{ 2 p_2^- k_2^+ - (\vk_{2,\perp}^2 + 2\vp_{2,\perp} \cdot \vk_{2,\perp} )  - i \epsilon} 
&= \frac{2\pi i \theta( y_2^- - z_2^- )}{2p_2^-} 
e^{ -i \frac{\vk_{2,\perp}^2 + 2\vp_{2,\perp} \cdot \vk_{2,\perp} }{2p_2^-} ( z_2^- - y_2^-) 
+ i \vk_{2,\perp} \cdot \vz_{2,\perp} }\;.
\nonumber
\end{align}
The overall energy-momentum conserving $\delta$-function can now be resurrected 
by introducing a reverse shift $\pr_1^+ \rightarrow \pr_1^+ + \sfrac{ ( \vk_{2,\bot}^2 + 2\vp_{2,\bot}\cdot \vk_{2,\bot}) }{2p_2^-}$, so that the $y_2^-$ factors in the phase lie entirely within the anti-quark correlator; this now takes the form
\begin{align}
    \Phi^+_{\bar{q}} (\pr_1^+, \pr_{1,\perp} ) &\simeq 
    \int \frac{d y_2^- d^2 y_{2,\perp}}{(2\pi)^3} 
    e^{-i \pr_1^+ y_2^- + i \vec{\pr}_{1,\perp} \cdot \vy_{2,\perp}} 
    {\rm Tr.}\left[ \frac{\gamma^+}{2} 
    \langle p_\beta - \Delta | \psi(y_2^-,\vy_{2,\bot}) 
    \psibar (0) | p_\beta + \Delta \rangle \right] .
\end{align}
Given the large scale of the momentum $\pr_1^+$, the location $y_2^- \rightarrow 0$. 
As a result, both gluon locations are constrained on the same side of the origin: Both $z_1^-\leq 0$ and $z_2^-\leq 0$. 
Given that both anti-quark locations at $y_2$ and $0$ in Eq.~\eqref{eq:q_qbar_g_matrix_element_Fig_2} are confined within one nucleon, both gluon operators at $z_1^-,z_2^-$ can be located in another nucleon, far from the nucleon that produces the hard anti-quark (but still within the nucleus). 
As we will demonstrate below, this integration over $\bar{z}^- = \sfrac{(z_1^- + z_2^-)}{2}$ from $0$ to the boundary of the nucleus leads to the $A^{1/3}$ length enhancement.

The fate of the remaining momentum components of the scattering gluon controls the impact of any possible off-forward distributions. 
At this point in the calculation, if $k_{1,\bot} \neq k_{2,\bot}$ then $k_1^+ \neq k_2^+$; this results in doubly off-forward distributions. 
We further assume that the difference between the transverse momenta $|k_{1,\perp} - k_{2,\perp}| \gg 1/d_N$, the inverse size of a nucleon. This implies that the scattering within a nucleon is almost translationally invariant in the transverse coordinate. 
In the language of off-forward PDFs, we are assuming that the transverse \emph{off-forwardness} is negligible, i.e., $\Delta \equiv (\Delta^+, 0,0,0)$. 
We decompose the $k_{1,\perp},k_{2,\perp}$ exponentials in terms of the mean and difference of momenta and spatial positions:
\begin{align}
    e^{i(\vk_{1,\bot}\cdot \vz_{1,\bot} - \vk_{2,\bot} \cdot \vz_{2,\bot})} 
    = e^{i (\vk_\bot \cdot \delta\vz_\bot + \delta\vk_\bot \cdot \vz_\bot)}\;.
\end{align}
Translation invariance of the matrix element in the mean transverse location implies
\begin{align}
    &\int \frac{d^2 z_\perp d^2 \delta z_\perp}{(2\pi)^4}
    e^{i (\vk_\bot \cdot \delta\vz_\bot + \delta\vk_\bot \cdot \vz_\bot)}
    \langle p_\alpha + \Delta^+ | 
    A^{+} \left(0,z_2^-,\vz_{\bot} + \frac{\delta \vz_\bot}{2} \right) 
    {A^c}^+ 
    \left(0,z_1^-,\vz_{\bot} - \frac{\delta\vz_\bot}{2}   \right) 
    | p_\alpha - \Delta^+ \rangle \nonumber \\
    &\simeq \int \frac{d^2 z_\perp d^2  \delta z_\perp}{(2\pi)^4}
    e^{i (\vk_\bot \cdot \delta\vz_\bot + \delta\vk_\bot \cdot \vz_\bot)} 
    \langle p_\alpha + \Delta^+ | 
    A^{+} \left(0,z_2^-,\frac{\delta \vz_\bot}{2} \right) 
    {A^c}^+ \left(0,z_1^-, - \frac{\delta\vz_\bot}{2}   \right) | p_\alpha - \Delta^+ \rangle
    \nonumber \\
    &\simeq \delta^2(\delta\vk_\perp) \int \frac{d^2 \delta z_\perp}{(2\pi)^2}
    e^{i (\vk_\bot \cdot \delta\vz_\bot ) }
    \langle p_\alpha + \Delta^+ | 
    {A^c}^+ \left(0,z_2^-,\frac{\delta \vz_\bot}{2} \right) 
    {A^c}^+ \left(0,z_1^-, - \frac{\delta\vz_\bot}{2}   \right) | p_\alpha - \Delta^+ \rangle\;.
    \label{eq:translation_invariance}
\end{align}
In the equation above, we have not written the phase factors and integrals over the light-cone locations $z_1^-,z_2^-$. These are present, and will be discussed below.

It should be pointed out that the assumption of $|\delta \vk_\bot| = |k_{1,\perp} - k_{2,\perp}| \gg 1/d_N$, and the ensuing assumption of transverse translation invariance, is by no means obvious. 
We make this assumption in the interest of simplicity. 
It avoids the appearance of double off-forward distributions, which would make the numerical evaluation of our final results considerably more complicated, as no parametrizations for doubly off-forward distributions exist. 
The work of Ref.~\cite{Echevarria:2016mrc} indicates that generalized transverse momentum dependent distributions (GTMDs) produce momentum offsets $\Delta_\perp$ that are not necessarily negligible.  
However, with the assumption that $\vk_{1,\perp} = \vk_{2,\perp} = \vk_{\perp}$, we obtain $k_1^+ = k_2^+ = k^+ = \sfrac{(k_\perp^2  + 2 \vp_{2,\perp}\cdot \vk_{\perp} ) }{(2p_2^-)}$, and thus $\Delta^+ = 0$, removing all off-forwardness in the distributions.

Incorporating these simplifications, we obtain the hadronic tensor as 
\begin{align}
W_2^{\mu \nu} &= \int d x_A p_A^+ d^2 p_{1,\bot}  
d x_B p_B^- d^2 p_{2,\bot}
d^2 k_\perp
{\rm Tr.} \!\left[ \frac{\gamma^+}{2}\gamma^- \frac{\gamma^+ p_2^-}{2p_2^-} 
\gamma^\mu \frac{\gamma^-}{2} \gamma^\nu  \frac{\gamma^+ p_2^-}{2p_2^-} \gamma^- \right] 
\nonumber \\
&\times 4\pi \alpha_{EM} f_q^2 \int\limits_{-R^-}^0  d z^- \frac{2\pi  g^2 C(p_\alpha, p_\beta) }{2N_C^2} 
\int \frac{d \delta z^- d^2 \delta z_\perp}{(2\pi)^3} 
e^{ -i \frac{( \vk_\perp^2 + 2\vp_{2,\perp}\cdot \vk_\perp )}{2 p_2^-} \delta z^- + i \vk_{\perp} \cdot \delta z_\perp }
\nonumber \\
&\times \langle p_\alpha | {A^c}^+ \!\left(\!0,z^- \!\!+ \frac{\delta z^-}{2} , \frac{\delta \vz_\perp}{2} \!\right)\! 
{A^c}^+ \!\left(\!0,z^- \!\!- \frac{\delta z^-}{2} , \frac{-\delta \vz_\perp}{2} \!\right)\! | p_\alpha \rangle
\nonumber \\
&\times  (2\pi)^4 \delta( p_1^+ + k^+ - q^+) \delta( p_2^- - q^-) 
\delta^2(\vp_{1,\perp} + \vp_{2,\perp} + \vk_\perp  - \vq_\perp ) 
f(x_A, p_{1,\perp}) f(x_B, p_{2,\perp} )\;. \label{eq:W2_no_rad_before_derivative}
\end{align}
We now further assume that the typical transverse momenta $p_{1,\perp}$ and $p_{2,\perp}$ possess similar magnitudes. 
That is, configurations where $p_{1,\perp} \ll p_{2,\perp}$ are rare. 
As a result, a rotation of $p_{2,\perp}$ at a fixed $\vk_\perp$ can be compensated by a rotation of $\vp_{1,\perp}$ leaving the sum $\vp_{1,\perp} + \vp_{2,\perp} + \vk_\perp $ in the delta function above unchanged.
Thus, ignoring rare configurations where $p_{1,\perp} \ll p_{2,\perp}$, we can carry out the angular integration of $\vp_{2,\perp}$ without affecting the momentum balance of the delta function.
This leads to 
\begin{align}
    \int_{-\pi}^{\pi} d \theta \exp\left( i \delta z^-\frac{p_{2,\perp} k_\perp}{ p_2^-} \cos{\theta}   \right) = 2\pi J_0 \left( \frac{p_{2,\perp} k_\perp \delta z^-}{p_2^-} \right) \simeq 2 \pi\;, 
\end{align}
where the final approximate equality is in the limit $p_2^- \gg p_{2,\perp} , k_{\perp}$, and $\delta z^-$ is limited to the Lorentz contracted length of the boosted nucleon.

In order to define the gluon TMDPDF, we multiply and divide the gluon matrix element in the second line of Eq.~\eqref{eq:W2_no_rad_before_derivative} with $k^+ = \sfrac{ k_\perp^2}{2p_2^-}$. This turns the ``hard part" of the hadronic tensor, the portion that does not contain matrix elements, spatial integrals, associated phases, or $\delta$-functions, to
\begin{align}
    H^{\mu \nu} &= \frac{ 2\pi e^2 g^2 }{2 N_C^2}{\rm Tr.} 
    \left[ \frac{\gamma^+}{2} \gamma^\mu \frac{\gamma^-}{2} \gamma^\nu   \right] 
    \frac{ k_\perp^2 }{2p_2^-}\;.
\end{align}
The factor of $k_\perp^2$ in the numerator above is absorbed in the gluon matrix element:
\begin{align}
&\int  \frac{d \delta z^- d^2 \delta z_\perp}{(2\pi)^3} 
k_\perp^2 
\frac{e^{ -i k^+ \delta z^- + i \vk_{\perp} \cdot \delta \vz_\perp } }{k^+}
    \langle p_\alpha | {A^c}^+ \left(0, \frac{\delta z^-}{2} , \frac{\delta \vz_\perp}{2} \right) 
{A^c}^+ \left(0,- \frac{\delta z^-}{2} , -\frac{\delta \vz_\perp}{2} \right)  | p_\alpha \rangle 
\nonumber \\
&= \int  \frac{d \delta z^- d^2 \delta \vz_\perp}{(2\pi)^3} 
\frac{e^{ -i k^+ \delta z^- + i \vk_{\perp} \cdot \delta \vz_\perp } }{k^+}
 (-\nabla_\perp^2)   
 \langle p_\alpha | {A^c}^+ \left(0, \frac{\delta z^-}{2} , \frac{\delta \vz_\perp}{2} \right) 
{A^c}^+ \left(0, - \frac{\delta z^-}{2} , -\frac{\delta \vz_\perp}{2} \right)  | p_\alpha \rangle 
\nonumber \\
&= \int  \frac{d \delta z^- d^2 \delta \vz_\perp}{(2\pi)^3} 
\frac{e^{ -i k^+ \delta z^- + i \vk_{\perp} \cdot \delta \vz_\perp } }{k^+}
 (-\vec{\nabla}_\perp)\cdot  
\langle p_\alpha | \vec{\nabla}_\perp {A^c}^+ \left(0, \frac{\delta z^-}{2} , \delta \vz_\perp \right) 
{A^c}^+ \left(0, - \frac{\delta z^-}{2} , 0 \right)  | p_\alpha \rangle 
\nonumber \\
&= \int  \frac{d \delta z^- d^2 \delta \vz_\perp}{(2\pi)^3} 
\frac{e^{ -i k^+ \delta z^- + i \vk_{\perp} \cdot \delta \vz_\perp } }{k^+}
\langle p_\alpha | \vec{\nabla}_\perp {A^c}^+ \left(0, \frac{\delta z^-}{2} , 0 \right) 
\cdot \vec{\nabla}_\perp 
{A^c}^+ \left(0, - \frac{\delta z^-}{2} , -\delta \vz_\perp \right)  | p_\alpha \rangle 
\nonumber \\
&\simeq \int  \frac{d \delta z^- d^2 \delta \vz_\perp}{(2\pi)^3} 
\frac{e^{ -i k^+ \delta z^- + i \vk_{\perp} \cdot \delta \vz_\perp } }{k^+}
\langle p_\alpha | {F^c}_\perp^{,+} \left(0, \frac{\delta z^-}{2} , \frac{\delta \vz_\perp}{2} \right) 
\cdot 
{F^c}_\perp^{,+} \left(0, - \frac{\delta z^-}{2} , -\frac{\delta \vz_\perp}{2} \right)  | p_\alpha \rangle 
\nonumber \\
&= G \left(\frac{k^+}{p_\alpha^+}, k_\perp \right)\;,
\label{eq:gauge_corr_gluon_pdf}
\end{align}
where we have repeatedly used translation invariance in the transverse coordinate to generate the correlator of field strength tensors. It should be noted that we have used the approximation in the Breit frame where ${F^a}_\perp^{, +} = \nabla_\perp {A^a}^+ - \partial^+ A^a_\perp + gf^{abc}A^b_\perp {A^c}^+ \simeq \nabla_\perp {A^a}^+$. 
Also, in the above equation, we have used the shorthand $k^+ = \sfrac{ k_\perp^2 }{2p_2^-}$. In the absence of $\Delta^+$, we have also assumed translation invariance in $z^-$.

We make one further approximation, that all nucleons in the nucleus carry, on average, the same momentum, i.e., $p_\alpha \simeq p_\beta \simeq p_A$. We scale $k^+$ with respect to $p_A^+$ using the notation, 
\begin{align}
    k^+ = \frac{k_\perp^2 }{2p_2^-} = \frac{ k_\perp^2 }{2p_2^- p_A^+} p_A^+ \equiv x_{k} p_A^+\;.
\end{align}
The location $y^- = 0$ is the location of anti-quark production. Thus, the $z^-$ integration in Eq.~\eqref{eq:W2_no_rad_before_derivative} ranges from this location to the boundary of the nucleus, in the direction where the nucleon impinges on the nucleus. This leads to the length enhancement factor of $R^-$ which is approximately the nuclear radius, assuming that the mean location of the hard scattering is the center of the nucleus. One may point out that $R^-$ may be a reduced length under Lorentz contraction. The actual enhancement factor is the probability of soft prescattering in a large nucleus, where the incoming hard parton from the proton can scatter anywhere over several nucleons. Thus the actual enhancement factor is $\sim A^{1/3}$. The Lorentz contracted length is compensated by the enhanced density which is contained in $C(p_\alpha,p_\beta)$. In the limit of no correlation between the nucleons $p_\alpha$ and $p_\beta$, the factor $C(p_\alpha, p_\beta)$ is given by the form required by the $3 \rightarrow 2$ cross section~\cite{Majumder:2008jy,Majumder:2007hx}:
\begin{align}
    C(p_\alpha, p_\beta) = \frac{ A \rho_N }{ 2 p_A^+ }\;,
\end{align}
where $\rho_N$ is the nucleon density within a nucleus of mass number $A$.

Incorporating all these modifications, and contracting with the leptonic tensor, we obtain the final form of the matrix element squared from double gluon scattering and no radiation: 
\begin{align}
    |\mathcal{M}_2|^2 &= \int d x_A dx_B d^2 p_{1,\bot} d^2 p_{2,\bot} d^2 k_\perp 
    (2\pi)^4 \delta \left( x_A + x_{k} - \frac{q^+}{p_A^+}  \right) 
    \delta \left( x_B - \frac{q^-}{p_B^-}   \right) 
    \label{eq:W2-final-result} \\
    &\times \delta^2 ( \vp_{1,\bot} + \vp_{2,\bot} + \vk_\bot - \vq_\bot ) 
    \frac{128 \pi^2 \alpha_{EM}^2 f_q^2}{3 Q^2 N_C} f_A(x_A , p_{1,\bot})  f_B(x_B, p_{2,\perp}) \nonumber \\
    &\times \left[ C(p_\alpha, p_\beta)  G_A( x_{k}, k_\bot)
    \frac{16\pi^2  \alpha_S R^- }{4N_C p_2^- } \right]\;. 
    \nonumber
\end{align}
In the equation above, the portion in square brackets ($[]$) highlights the additional multiplicative contribution compared to Eq.~\eqref{eq:M_LO_LT}. The factor $C(p_\alpha, p_\beta) R^-$ provides the length (or rather the nuclear) enhancement. 
However, there is a suppression by a factor of $p_2^-$ in the denominator. Additionally, the smallness of $x_k$  indicates that the PDF $G_A(x_k,k_\perp)$ may indeed be a large number.

In this subsection, we started from the diagram in Fig.~\ref{fig:LONLT}, which includes a pre-scattering of the incoming quark from the projectile proton on the gluon field of the large nucleus prior to the hard annihilation process that leads to the production of the dilepton pair. 
We have demonstrated that the largest length (or nuclear) enhanced contribution can be factorized into the product of 3 separate TMDPDFs, with no off-forwardness. This is true only in the limit where we ignore the transverse off-forwardness within each nucleon distribution. We have further assumed that the transverse momenta of the partons within each nucleon have a similar distribution that is typically peaked near a mean value. This assumption allowed us to drop the 
cross phase factor: $\exp \left( i \sfrac{ \vk_\perp\cdot \vp_{2,\perp}}{(p_2^-)} \right) $. This yields a simpler final form of the ``doubly" factorized next-to-leading twist correction to leading order Drell-Yan production. 

\subsection{Quark scattering contributions at Leading Order and Next-to-Leading Twist}\label{sec:exotic_LO_NLT}

\begin{figure}[h]
    \includegraphics{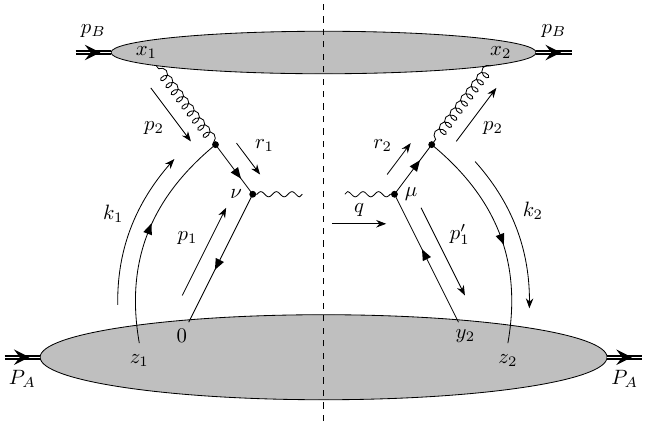}
    \centering
    \caption{A next-to-leading twist contribution to the leading order diagram for Drell-Yan dilepton production, involving soft quarks from the nucleus.}\label{fig:LONLT-exotic}
\end{figure}

At next-to-leading twist, novel contributions from scattering off soft quarks (anti-quarks) can arise. 
For instance, consider the diagram in Fig.~\ref{fig:LONLT-exotic}, showing the case of a hard gluon with momentum $p_2^-$ emanating from the incoming proton and scattering off a soft quark (at $z_1$) within a nucleon of the large nucleus $A$. 
This converts the gluon into a hard quark, which takes the entire sum of the momenta of the hard gluon and the soft quark off which it scatters. 
This hard quark now annihilates a hard anti-quark sourced out of a different nucleon.

The Feynman rule for the hadronic tensor in the diagram in Fig.~\ref{fig:LONLT-exotic} is straightforwardly given as, 
\begin{align}
W^{\mu \nu}_{\ref{fig:LONLT-exotic}} \!\!&= C(p_\alpha, p_\beta) \!\!\int\!\! d^4 z_2 d^4 z_1 d^4 y_2 
\langle \ob{p_\alpha | \psibar} (z_2) (-ig) t^a\gamma^\alpha  
\!\!\int\!\! \frac{d^4 r_2}{(2\pi)^4} \frac{-i \f r_2  e^{-ir_2\cdot(z_2 - y_2)} }{r_2^2 - i\epsilon} 
(-ie) \gamma^\mu \langle \ob{p_\beta | \psi}(y_2) 
\nonumber \\
&\times \ob{\psibar(0) | p_\beta} \rangle ie \gamma^\nu 
\!\!\int\!\! \frac{d^4 r_1}{(2\pi)^4} \frac{ i \f r_1  e^{ir_1\cdot(z_1)} }{r_1^2 + i\epsilon}
(ig) t^b \gamma^\beta \ob{ \psi(z_1) | p_\alpha } \rangle
\langle \ob{ p_B | A^{b}_\beta} (z_2) \ob{ A^a_\alpha (z_1) | p_B  } \rangle\;.
\end{align}
In the equation above, we have already simplified and removed the factor of 
$\int d^4 x_1 d^4 x_2 \delta^4(x_1 - z_1) \delta^4(x_2 - z_2)$. 
The expression also does not contain an offset factor of $\Delta$ either in the correlation factor $C(p_\alpha,p_\beta)$ or in the bras and kets of the matrix elements.
The kinematics of the above diagram is identical to that of Fig.~\ref{fig:LONLT}, and thus we expect that the partonic portion cannot redistribute a momentum offset. 

As the topology of momentum flow in Fig.~\ref{fig:LONLT-exotic} is identical to that of 
Fig.~\ref{fig:LONLT}, the extracted phase factors [as in Eq.~\eqref{eq:extracted-phases-fig-2}] and the introduced $\delta$-functions [as in Eq.~\eqref{eq:introduced-deltas-fig-2}] will be identical. 
The quark, anti-quark, and gluon matrix elements in this case can be simplified as 
\begin{align}
    T_q^{p_\alpha} (k_1,k_2) &\simeq \frac{\gamma^-}{2} \frac{\delta_{j,i}}{N_C} 
    \int \frac{d^4 z_1 d^4 z_2}{ (2\pi)^8} e^{i ( k_1 \cdot z_1 - k_2 \cdot z_2 )} 
    \langle p_\alpha | \psibar(z_2) \frac{\gamma^+}{2} \psi(z_1) | p_\alpha \rangle 
    = \frac{\gamma^-}{2} \frac{\delta_{j,i}}{N_C} \Phi_q^{p_\alpha} (k_1,k_2)\;, 
    \nonumber \\
    T_{\bar{q}}^{p_\beta} (p_1^{\prime}) &\simeq \frac{\gamma^-}{2} \frac{\delta_{k,l}}{N_C} 
    \int \frac{d^4 y_2}{(2\pi)^4} e^{-ip_1^{\prime} \cdot y_2} 
    {\rm Tr.}\left[ \frac{\gamma^+}{2} 
    \langle p_\beta  | \psi(y_2) \psibar (0) | p_\beta \rangle \right] 
    = \frac{\gamma^-}{2} \frac{\delta_{k,l}} {N_C} \Phi_{\bar{q}}^{p_\beta}  ( \pr_1 )\;, 
    \label{eq:q_qbar_g_matrix_element_Fig_3} \\
    {T_g}_{\zeta \eta}^{p_B}(p_2) &\simeq \frac{ -{g_\perp}_{\zeta \eta} \delta^{a,b}}{2(N_C^2 - 1)}  \int 
    \frac{d^4 x_2}{ (2\pi)^4 } e^{ -i p_2 \cdot x_2 } 
    \langle p_B | {A^c}^i (x_2) {A^c}^i (0) | p_B \rangle 
    = \frac{-{g_\perp}_{\zeta \eta} \delta^{a,b} }{2(N_C^2 - 1)} \Phi_g^{p_B} (p_2)\;. \nonumber
\end{align}
In the above equation, the index $i$ runs over the transverse indices $1,2$; similarly the introduced \emph{reduced} metric tensor ${g_\perp}_{\zeta \eta} = g_{\zeta \eta} - g_{00} - g_{33} \equiv g_{\zeta \eta} - g_{+-} - g_{-+}$. In $A^-=0$ gauge, the largest components of the gauge field in the projectile, boosted in the $(-)$-direction, are the perpendicular (transverse) components.

One can factorize the quark, anti-quark, and gluon matrix elements in the above diagram to write the hadronic tensor as
\begin{align}
    W^{\mu \nu}_{\ref{fig:LONLT-exotic}} &= \int d x_A p_A^+ d^2 p_{1,\bot}  
d x_B p_B^- d^2 p_{2,\bot}
d^2 k_\perp
{\rm Tr.} \left[ \frac{\gamma^-}{2}\gamma^\alpha \frac{\gamma^+ p_2^-}{2p_2^-} 
\gamma^\mu \frac{\gamma^-}{2} \gamma^\nu  \frac{\gamma^+ p_2^-}{2p_2^-} \gamma^\beta \right] f(x_A, p_{1,\perp})
\nonumber \\
&\times \!\!\int\limits_{-R^-}^0\!\!\!\! d z^- \frac{2\pi e^2 f_q^2 g^2 C(p_\alpha, p_\beta) (-{g_\perp}_{\alpha \beta})  }{ 4 N_C^2 p_2^-} 
(2\pi)^4 \delta( p_1^+ + k^+ - q^+) \delta( p_2^- - q^-) 
\delta^2(\vp_{1,\perp} + \vp_{2,\perp} + \vk_\perp  - \vq_\perp ) 
\nonumber \\
&\int \frac{d \delta z^- d^2 \delta z_\perp}{(2\pi)^3} 
e^{ -i \frac{ k_\perp^2 + 2\vp_{2,\perp}\cdot \vk_{\perp} }{2 p_2^-} \delta z^- + i \vk_{\perp} \cdot \delta z_\perp }
\!\langle p_\alpha | \psibar \!\left(\!0,z^- \!\!+ \frac{\delta z^-}{2} , \frac{\delta \vz_\perp}{2} \!\right)\! 
\frac{\gamma^+}{2} \psi \!\left(\!0,z^- \!\!- \frac{\delta z^-}{2} , \frac{-\delta \vz_\perp}{2} \!\right)\! | p_\alpha \rangle
\nonumber \\
& \int \frac{d x_2^+ d^2 x_{2,\bot} }{(2\pi)^3} 
\frac{e^{ - i p_2^- x_2^+ + i \vp_{2,\bot}\cdot \vx_{2,\perp} } }{p_2^-}
\langle p_B | F^{- i} (x_2^+, \vx_{2,\bot} ) F^{- i} (0)    | p_B \rangle ,
\label{eq:W3_no_rad_before_derivative}
\end{align}
where $p_2^- = x_B p_B^-$. 
Also note that the two gluon vector potentials are multiplied and divided by factors of $p_2^-$ to obtain the factor of ${p_2^-}^2 {A^c}^i(x_2^+) {A^c}^i (0)$. 
This is combined with the exponential function $\exp[ - i p_2^- x_2^+ ]$, yielding 
$\partial^- {A^c}^i (x_2^+,x_{2,\bot}) \partial^- {A^c}^i(0) \simeq {F^c}^{- i} (x_2^+,x_{2,\bot}) {F^c}^{-i}(0) $. 
As in the preceding subsection, we assume $p_{1,\perp} \approx p_{2,\perp}$ and integrate out the angle between $\vp_{2,\perp}$ and $\vk_{\perp}$. 
Assuming translation invariance in $z^-$ for the quark distribution, and contracting with the factor $- 4 g_{\mu \nu}/(3Q^2)  $, we obtain the square of the matrix element as 
\begin{align}
|  \mathcal{M}_{\ref{fig:LONLT-exotic} } |^2 &= \int d x_A  d^2 p_{1,\bot}  
d x_B  d^2 p_{2,\bot} d^2 k_\perp 
(2\pi)^4 \delta \left( x_A + x_{k} - \frac{q^+}{p_A^+}  \right) 
    \delta \left( x_B - \frac{q^-}{p_B^-}   \right) 
    \nonumber \\
    &\times \delta^2 ( \vp_{1,\bot} + \vp_{2,\bot} + \vk_\bot - \vq_\bot ) 
    \frac{128 \pi^2 \alpha^2_{EM} f_q^2}{3 Q^2 N_C} f_A(x_A , p_{1,\bot})  
    G_B(x_B, p_{2,\perp}) \nonumber \\
    &\times \left[ C(p_\alpha, p_\beta) f_A( x_{k}, k_\bot)
    \frac{8\pi^2  \alpha_S R^- }{2 N_C 2 x_B p_B^-} \right]. 
    \label{eq:W3-final-result}
\end{align}

Several comments are in order: First, we note that this contribution shows no parametric suppression compared to the diagram of Fig.~\ref{fig:LONLT}. 
All factors of transverse momentum have been expanded out of the hard part in Eq.~\eqref{eq:W3_no_rad_before_derivative}. 
As such, no factors of $k_\perp$ (or $p_{1,\perp}, p_{2, \perp}$) remain, and thus no gradient expansion in $k_\perp$ need be carried out. 
In Eq.~\eqref{eq:W3-final-result}, the hard quark distribution function of the projectile proton [$f_B(x_B,p_{2,\bot})$] is replaced with a gluon distribution function $G_B(x_B,p_{2,\bot})$. 
The soft distribution in Eq.~\eqref{eq:W2-final-result} is a gluon, whereas it is a quark distribution in Eq.~\eqref{eq:W3-final-result}. 
Given the ranges of $x_B$ and $x_{k}$ probed in these reactions, this exotic contribution is comparable to the regular gluon scattering diagram in Fig.~\ref{fig:LONLT}, despite typically being neglected in several prior efforts. 

In the preceding subsections, we have shown how the next-to-leading twist contribution can be factorized into a contribution from three separate transverse momentum dependent parton distribution functions. 
By no means is this a formal proof of ``double" factorization at next-to-leading twist, and demonstrating an all orders proof is not the goal of this effort. 
At this order, the transverse momentum of the dilepton pair $q_\perp$ is arbitrary. 
Given the soft range of transverse momenta in a TMDPDF, the typical $q_\perp $ is much smaller than the hard scale $Q$ (the dilepton invariant mass). 
In the subsequent sections, we will analyze contributions at next-to-leading order and next-to-leading twist, where we will identify a regime ($q_\perp \sim Q$) allowing for a similar double factorization. 
As a result, calculations assuming double factorization would be expected to be reliable in this regime.

%% file: LONLT-numerical.tex

At this point in the calculation, a phenomenological evaluation of the previous terms will help to orient the discussion. 
We have calculated the transverse momentum and invariant mass differential cross section for Drell-Yan pairs ($\sfrac{d\sigma}{dQ^2 d^2 q_\perp} $) at leading order. 
Calculations in $p$-$p$ are carried out at leading twist. 
There is no nucleus and thus no nuclear enhancement, so next-to-leading twist contributions are quite suppressed. 
Calculations in $p$-$A$ are carried out up to next-to-leading twist (NLT), where the higher twist contributions are nuclear enhanced. 

The quantity that has typically been measured in experiments is the mass number ($A$) scaled ratio of differential cross sections, either differential in rapidity $d Y$ or integrated over rapidity\footnote{Note: In this paper, we use the capitalized $Y$ for rapidity to distinguish it from the momentum fraction $y$.}:
\begin{align}
    R_{p A} &= \frac{ \int\limits^{Q^2_{max}}_{Q^2_{min} } dQ^2 \frac{d\sigma^{p+A}}{dQ^2 d^2 q_\perp d Y }   }
    { A \int\limits^{Q^2_{max}}_{Q^2_{min} } dQ^2 \frac{d\sigma^{p+p}}{dQ^2 d^2 q_\perp d Y}  } , 
    {\rm \,\,for\, colliders,\, and \,\,  }
R_{p A} = \frac{ \int\limits^{Q^2_{max}}_{Q^2_{min} } dQ^2 \frac{d\sigma^{p+A}}{dQ^2 d^2 q_\perp }   }
    { A \int\limits^{Q^2_{max}}_{Q^2_{min} } dQ^2 \frac{d\sigma^{p+p}}{dQ^2 d^2 q_\perp }  } , 
    {\rm \,\,for\, fixed\, target.  }
\end{align}
The mass number $A$ removes the trivial nuclear enhancement in the cross section where $\sigma^{p+A} \simeq A \, \sigma^{p+p}$. 
The cross section in $p+A$ collisions will be expressed as $\sigma^{p+A}_{LT} + \sigma^{p+A}_{NLT}$, the sum of the leading twist (LT) and next-to-leading twist (NLT) cross sections.

The cross section can be obtained from the matrix element as
\begin{align}
    d\sigma
&=
\frac{1}{512\,\pi^5\, s}
\int
dQ^2\, d^2\mathbf q_\perp\, dq^+\;
\frac{|\mathcal M|^2}{q^+}  = \frac{1}{512\,\pi^5\, s}
\int
dQ^2\, d^2\mathbf q_\perp\, dY |\mathcal M|^2. 
\label{eq:cross_section_from_matrix_element}
\end{align}
The low $q_\perp$ ($ \Lambda_{QCD} \lesssim q_\perp \ll Q$) part of the $q_\perp$ spectrum is dominated by the leading order contribution.
The matrix element at leading order is given in Eq.~\eqref{eq:M_LO_LT}. 
We use the first integral, involving $q^+$, as the delta functions can be used to simplify these further. 
Carrying out the $q^+$ and $x_B $ integrations using delta functions, noting that $x_Ax_B s = Q^2 + q_\perp^2$, we obtain
\begin{align}
    \frac{d\sigma}{dQ^2 d^2 q_\perp} &= \frac{4 \pi \alpha_{EM}^2 \sum_q f_q^2}{3 Q^2 N_c s} \int \frac{d x_A}{x_A} d^2 p_{1,\perp} f(x_A,p_{1,\perp}) f\left( \frac{x_{A,min}}{x_A}, | \vec{q}_\perp - \vec{p}_{1,\perp } | \right),  \label{eq:pp_DY_cross_LO}
\end{align}
where $x_{A, min} = {( Q^2 + q_\perp^2 )}/{s}$. 

In this effort, for the $q_\perp \sim Q$ portion of the calculation, we will make the simplest factorized Gaussian approximation for the transverse momentum dependent parton distribution function. The TMDPDF is written as the product of a collinear PDF which carries the $x$ and scale dependence, while the transverse momentum distribution is obtained from a normalized Gaussian with a fixed narrow width:
\begin{align}
    f(x,k_\perp,\,\mu^2) \simeq f (x,\mu^2) \frac{e^{ - \frac{k_{\perp}^2}{\sigma} } }{\pi \sigma}. 
    \label{eq:simpleTMD}
\end{align}
In this section, we will illustrate the effect of this choice at $q_\bot \ll Q$. 

In more realistic formulations of TMDPDFs~\cite{Aybat:2011zv,Landry:2002ix,Alrashed:2021csd}, the transverse momentum, forward momentum fraction $x$, and the scale $\mu$ are correlated. 
These TMDPDFs encounter broadening in $p+A$ collisions as described in Ref.~\cite{Alrashed:2021csd}. 
Calculations with such realistic TMDPDFs will be presented in Sec.~\ref{Sec:NLO-NLT-numerical} for the low $q_\perp \ll Q$ region.  
Here we will use the simple \emph{ansatz} of Eq.~\eqref{eq:simpleTMD} just for illustration. 
Our goal is to demonstrate that at low $q_\perp \ll Q$, the ratio $R_{pA}$ is a rising function of $q_\perp$. 
%
%
%
The simple ansatz above is sufficient for this demonstration.

All calculations carried out in this paper will integrate the differential cross section over a dilepton mass range from 5~GeV $\lesssim Q \lesssim$ 8~GeV. 
Experimental data that show a maximum in $R_{pA}$ as a function of $q_\perp$ are also restricted to this range, which lies between the $J/\psi$ and $\Upsilon$ resonances. 
This region is expected to be dominated by the Drell-Yan spectrum.

Focusing only on the transverse momentum distributions in Eq.~\eqref{eq:pp_DY_cross_LO}, we can integrate out the $\vec{p}_{1,\perp}$ distribution as
\begin{align}
   \mathcal{I}_p &= \int dp_{1,\perp} p_{1,\perp} d\phi \frac{1}{(\pi \sigma)^2 }
    \exp \left( - \frac{p_{1,\perp}^2}{\sigma} \right)
    \exp \left(  -\frac{ p_{1,\perp}^2 + q_\perp^2 + 2 p_{1,\perp} q_\perp \cos(\phi) }
    {\sigma} \right) \nonumber \\ 
    &= \int dp_{1,\perp} p_{1,\perp} \frac{1}{(\pi \sigma)^2 } 
    \exp \left( - \frac{2 p_{1,\perp}^2}{\sigma} \right)
    \exp \left( - \frac{q_{\perp}^2}{\sigma} \right) 2\pi 
    I_0 \left( \frac{2 q_\perp p_{1,\perp}}{\sigma}  \right) \nonumber \\
    &= \frac{1}{2 \pi \sigma} \exp \left( - \frac{q_{\perp}^2}{2\sigma} \right)\;.
\end{align}
Thus, adding contributions to $q_\perp$ from both $p_{1,\perp}$ and $p_{2,\perp}$ leads to a doubling of the squared width of the distribution: $\langle q_\perp^2 \rangle  = \langle p_{1,\perp}^2 + p_{2,\perp}^2 \rangle \simeq 2 \sigma$. This yields the exceedingly simple form of the double differential cross section in $p$-$p$ collisions
\begin{align}
     \frac{d\sigma}{dQ^2 d^2 q_\perp} &= \frac{4 \pi \alpha_{EM}^2 \sum_q f_q^2}{3 Q^2 N_c s}
     \frac{1}{2 \pi \sigma} \exp \left( - \frac{q_{\perp}^2}{2\sigma} \right) 
     \int\limits_{x_{A,min}}^1 \frac{d x_A}{x_A} f^{q}_A(x_A,Q^2) f^{\bar{q}}_B
     \left( \frac{x_{A,min}}{x_A}, Q^2 \right) \nonumber \\
     &= C_1(Q^2) \frac{\exp \left( - \frac{q_{\perp}^2}{2\sigma} \right) }{2 \pi \sigma}.
\end{align}
In the equation above, the $x_A$ integral and all factors of coupling and overall constants are contained in the factor of $C_1(Q^2)$. Only the transverse momentum factor has been written out separately.

Combining Eq.~\eqref{eq:W2-final-result} and Eq.~\eqref{eq:W3-final-result}, we obtain the cross section at leading order and next-to-leading twist as
\begin{align}
    \frac{d^3\sigma}{dQ^2 d^2 q_\perp} &= \frac{4 \pi \alpha_{EM}^2 \sum_q f_q^2}{3 Q^2 N_c s} 
    \int dx_A  d^2 p_{1,\perp} d^2 p_{2,\perp} 
    \frac{f_A^q(x_A,Q^2)}{x_A + x_\sigma}  C(p_\alpha, p_\beta) 
    \frac{8\pi^2  \alpha_S R^- }{4N_C x_B p_B^- }
    \label{eq:CS-LO-NLT-1}\\
    &\times \left[ 2f_B^{\bar{q}} \left( \frac{x_{min}}{x_A+x_\sigma},Q^2 \right) 
    G_A(x_\sigma, Q^2)  + G_B\left( \frac{x_{min}}{x_A+x_\sigma},Q^2 \right) 
    f_A^{\bar{q}} (x_\sigma, Q^2) \right] \nonumber \\
    &\times \frac{1}{(\pi \sigma)^3 }
    \exp \left( - \frac{p_{1,\perp}^2}{\sigma} \right) 
    \exp \left( - \frac{p_{2,\perp}^2}{\sigma} \right)
    \exp \left( - \frac{|q_\perp - p_{1,\perp} - p_{2,\perp} |^2}{\sigma} \right) 
    \nonumber \\
    &= C^{\prime}_2(Q^2) \int d^2 p_{1,\perp} d^2 p_{2,\perp}  
    \frac{1}{(\pi \sigma)^3 }
    \exp \left( - \frac{p_{1,\perp}^2}{\sigma} \right) 
    \exp \left( - \frac{p_{2,\perp}^2}{\sigma} \right)
    \exp \left( - \frac{|q_\perp - p_{1,\perp} - p_{2,\perp} |^2}{\sigma} \right). \nonumber
\end{align}
Where, $x_{min} \simeq x_{A,min} - x_{\sigma} $ (replacing $x_k$ with $x_\sigma$).
In the last line of the above equation, the integral over $x_A$ and all factors that do not contain any transverse momenta are contained in the factor $C^{\prime}_2(Q^2)$. 
The prime on the factor indicates that these PDFs are evaluated in a large nucleus and thus have nuclear modification (shadowing) factors. 
Shifting $p_{1,\perp} \rightarrow p_{1,\perp} + q_\perp$, we can carry out the integrals over $p_{2,\perp}$ followed by $p_{1,\perp}$, yielding the simple relation
\begin{align}
    \frac{d^3\sigma}{dQ^2 d^2 q_\perp} &= 
    C^{\prime}_2(Q^2) \frac{\exp \left( - \frac{q_{\perp}^2}{3\sigma} \right) }{3 \pi \sigma}.
\end{align}
At next-to-leading twist, the transverse momentum delta function sets $q_\perp = p_{1,\perp} + p_{2,\perp} + k_\perp$. 
Since each has a squared width of $\sigma$, the squared width of $q_\perp = 3 \sigma$. 

The inclusion of left and right cut diagrams at LO-NLT will contribute negative terms of the form $- C_3(Q^2) \exp( - q_\perp^2/ (2\sigma) ) / (2\pi \sigma)  $, that unitarize the NLT cross section at leading order. 
Numerically, unitary cross sections can be included by using normalized Gaussian distributions. 
Using normalized Gaussians, the scaled ratio of cross sections is given as,
\begin{align}
    R_{p A} &= \frac{ C^{\prime}_1(Q^2) 
    \frac{\exp \left( - \frac{q_{\perp}^2}{2\sigma} \right) }{2 \pi \sigma}  +  
    C^{\prime}_2(Q^2) 
    \frac{\exp \left( - \frac{q_{\perp}^2}{3\sigma} \right) }{3 \pi \sigma} }
    {  AC_1(Q^2) \frac{\exp \left( - \frac{q_{\perp}^2}{2\sigma} \right) }
    {2 \pi \sigma} }.
\end{align}
The ratio above makes it clear that the numerator has a wider distribution in $q_\perp$ than the denominator, and as a result, this is a rising ratio starting from $q_\perp = 0$.

The above exercise is solely for illustration. 
In the actual numerical implementations in Sec.~\ref{Sec:NLO-NLT-numerical}, we will use calibrated TMDPDFs for both $p$-$p$ and $p$-$A$ collisions. 
These are not simple Gaussians in transverse momentum, but include several higher order terms resummed within them.
However, the distributions in $p$-$A$ are wider in transverse momentum due to the effect of multiple scattering. 
These will be discussed in detail in Sec.~\ref{Sec:NLO-NLT-numerical}.

%% file: Sect_3_NLO_and_LT.tex
%

In this effort, we will derive explicit expressions for Drell-Yan pairs produced at large transverse momentum $q_\perp \sim Q $ (dilepton mass), with $Q \gg \Lambda_{\rm QCD}$.
As demonstrated in the preceding section, leading order Drell-Yan, both at leading and next-to-leading twist, leads to dileptons with transverse momentum approximately equal to  
$\sqrt{ p_{1,\perp}^2 + p_{2,\perp}^2 }$ and 
$\sqrt{ k_\perp^2 + p_{1,\perp}^2 + p_{2,\perp}^2 }$, respectively.
Thus, these terms will produce a very diminished contribution for $q_\perp \sim Q \gg \Lambda_{QCD}$.

\begin{figure}[h]
    \centering
    \includegraphics[width=0.95\textwidth]{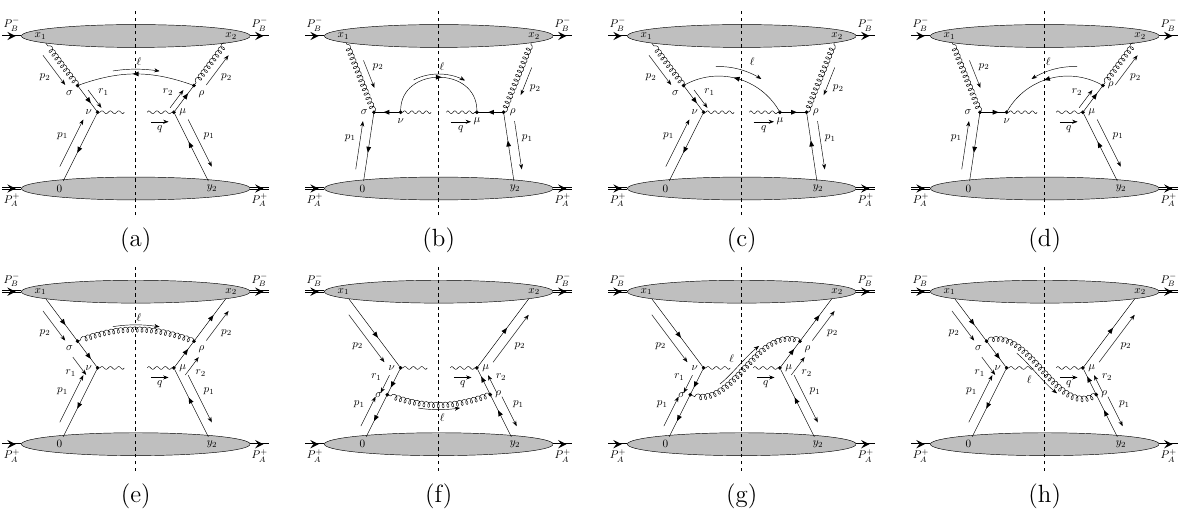}
    \centering
    \caption{Next-to-leading order leading twist diagrams for Drell-Yan dilepton production.}\label{fig:NLOLT}
\end{figure}

Large $q_\perp$ dilepton pair production is dominated by contributions at next-to-leading order (NLO) and even next-to-next-to-leading order (NNLO)~\cite{Ellis:1981hk,Altarelli:1984pt}.
In this section, we will briefly discuss the contributions at NLO at leading twist.
These terms, both with and without TMDPDFs, have been discussed several times in the literature, and are now considered textbook science~\cite{Field:1989uq}.
We include a discussion here to re-express these contributions in the same notation as used in the preceding section and in the subsequent sections.
This allows the reader to quickly relate the changes from next-to-leading twist contributions to these diagrams (Fig.~\ref{fig:NLOLT}), as well as appreciate the appearance of novel contributions from soft quark (anti-quark) scattering, which cannot be reduced to these diagrams.

We now consider NLO QCD corrections to the leading twist Drell-Yan process.
The addition of one QCD vertex allows the radiation of partons from the initial state.
For example, in quark-anti-quark annihilation, a gluon can be radiated before the virtual photon production.
Alternatively, diagrams involving gluon PDFs are possible; in these processes, a gluon from the hadron splits into a quark-antiquark pair.
One of these quarks then annihilates with an antiquark from the other hadron to produce the virtual photon as shown in Fig.~\ref{fig:NLOLT}.
In the Compton scattering diagrams in Fig.~\ref{fig:NLOLT}-(a), (b), (c), and (d), the gluon is always shown to emanate from the projectile proton.
The opposite case where the gluon emanates from a nucleon in the target nucleus are also included in numerical calculations using crossing symmetry.
Similarly, in the annihilation diagrams in Fig.~\ref{fig:NLOLT}-(e), (f), (g), and (h), the quark always emanates from the projectile proton while the anti-quark is shown to always emanate from a nucleon in the target nucleus.
The opposite case can be taken into account using crossing symmetry.

We proceed to derive the matrix element for gluon-initiated processes.
Taking the momentum of the radiated parton to be $\ell$, the hadronic tensor for the $t$-channel NLO DY diagram is expressed as
\begin{align}
    W_{\ref{fig:NLOLT}-a}^{\mu \nu}
     & = \int d^4 x_1 d^4 x_2 d^4 y_2~
    \langle \ob{p_A | \psi}(y_2)(-ie)\gamma^\mu
    \!\int\! \frac{d^4 r_2}{ (2\pi)^4} \frac{ -i\f{r}_2}{r_2^2 - i\epsilon}
    e^{-ir_2\cdot (x_2 - y_2) } (-ig t^a) \gamma^\rho
    e^{-iq\cdot y_2}\nonumber\\
     & \times  \int \frac{d^4 \ell}{{(2\pi)}^4}
    e^{-i\ell\cdot (x_2 - x_1)}
    (2\pi)\delta\left(\ell^2\right) (\slashed{\ell})
    (ig t^b) \gamma^\sigma
    \int \frac{d^4 r_1}{(2\pi)^4} \frac{ i\f{r}_1}{r_1^2 + i\epsilon}
    e^{ir_1\cdot x_1}
    (ie)\gamma^\nu
    \ob{\psibar(0) | p_A} \rangle
    \nonumber\\
     & \times \langle \ob{p_B  | A^a_{\rho}} (x_2)  \ob{A^b_\sigma (x_1) | p_B} \rangle\;.
\end{align}
Similarly to Sec.~\ref{sec:exotic_LO_NLT}, the quark and gluon correlators are extracted from the hadronic tensor.
We write
\begin{align}
    \langle \ob{p_A | \psi}(y_2)\ob{\psibar(0) | p_A} \rangle
    = & \int \frac{d^4 p_1}{{(2\pi)}^4} e^{ip_1\cdot y_2} \Phi_{\bar{q}}(p_1)\;,\\
    \langle \ob{p_B  | A^a_{\rho}} (x_2)  \ob{A^b_\sigma (x_1) | p_B} \rangle
    = & \int \frac{d^4 p_2}{{(2\pi)}^4} e^{-ip_2\cdot (x_1 - x_2)} \Phi_{\rho\sigma}^{ab}(p_2)\;.
\end{align}
Combining these expressions, we find the hadronic tensor for the diagram in Fig.~{\ref{fig:NLOLT}-(a)} as
\begin{align*}
    W_{\ref{fig:NLOLT}-a}^{\mu \nu}
     & = e^2 g^2 (t^at^b)\int \frac{d^4p_1}{{(2\pi)}^4}\frac{d^4p_2}{{(2\pi)}^4}~
    d^4 \ell d^4 r_1 d^4 r_2~~
    \delta^{(4)}(p_1+p_2-\ell-q)
    \delta^{(4)}(r_1 + \ell - p_2)
    \nonumber\\
     & \times
    \delta^{(4)}(r_2 + \ell - p_2)
    (2\pi)\delta\left(\ell^2\right)
    {\rm Tr.}\left[\Phi_{\bar{q}}(p_1)\gamma^\mu \frac{\slashed{r}_2}{r_2^2} \gamma^\rho \slashed{\ell}\gamma^\sigma\frac{\slashed{r}_1}{r_1^2}\gamma^\nu\right]
    \Phi_{\rho\sigma}^{ab}(p_2)\;.
\end{align*}

The delta functions over $r_1$ and $r_2$ can be used to relate these intermediate momenta with the external momenta $p_1, p_2, \ell$. 
We simplify the overall momentum conserving delta function by factoring it into its $\pm$ and $\perp$ components:
\begin{align}
    \delta^{(4)}(p_1+p_2-\ell-q)
    = \delta (p_1^+ - \ell^+ - q^+)
    \delta (p_2^- - \ell^- - q^-)
    \delta^{(2)}(p_{1,\perp} + p_{2,\perp} - \ell_{\perp} - q_\perp).
\end{align}
Beyond this point, some approximations will have to be made to evaluate this expression. 
In the unpolarized limit, the coefficients of the largest spin projections of the correlators yield TMDPDFs. For the case of an anti-quark and the gluon, these are given as
\begin{align}
    \int dp_1^-~\Phi_{\bar{q}}(p_1)
     & = \frac{\gamma^-}{2} f_{\bar{q}}(x_A, p_{1,\perp})\;,\\
    \int dp_2^+~\Phi_{\rho\sigma}^{ab}(p_2)
     & = \frac{-g_{\perp\rho\sigma}}{2x_B} \delta^{ab} G(x_B, p_{2,\perp})\;.
\end{align}
These projectors allow for the factorization of the hard part of the cross section, involving partonic momenta, from the non-perturbative part, involving TMDPDFs, as
\begin{align}
    W_{\ref{fig:NLOLT}-a}
     & = e^2 g^2 \frac{{\rm Tr.}[t^at^b] \delta^{ab}}{N_C(N_C^2 -1)}
    \int dx_A p_A^+ d^2 p_{1,\perp} dx_B p_B^- d^2 p_{2,\perp} d^2\ell_{\perp}~
    \delta^{(4)}(p_1+p_2-q-\ell)
    \nonumber\\
     & \times \frac{1}{2\ell^-}
    {\rm Tr.}\left[
        \frac{\gamma^-}{2}\gamma^\mu
        \frac{\slashed{p}_2-\slashed{\ell}}{{(p_2-\ell)}^2}
        \gamma^\rho \slashed{\ell} \gamma^\sigma
        \frac{\slashed{p}_2-\slashed{\ell}}{{(p_2-\ell)}^2}
        \gamma_\mu\right] \frac{-g_{\perp\rho\sigma}}{2x_B}
    p_A^+ f_{\bar{q}}(x_A, p_{1,\perp})
    G(x_B, p_{2,\perp}).
\end{align}
Following the same methods as above for the other diagrams in Fig.~\ref{fig:NLOLT}, leads to similar expressions with different Dirac traces.
Evaluating these traces we find
\begin{align}
T_{\ref{fig:NLOLT}-a}
    &=  \frac{g_{\perp\rho\sigma}}{{(p_2-\ell)}^4}
    {\rm Tr.}\left[\gamma^\mu (\slashed{p}_2-\slashed{\ell}) \gamma^\rho \slashed{\ell} \gamma^\sigma (\slashed{p}_2-\slashed{\ell})\gamma_\mu \frac{\gamma^-}{2}\right]
     \nonumber \\
    &=  -8 y x_B p_B^- \frac{{(1-y)}^2\vl_\perp^2+y^2{\left(\vl_\perp - \vp_{2,\perp}\right)}^2}{{\left(\vl_\perp - y\vp_{2,\perp}\right)}^4}
    \;,\\
    T_{\ref{fig:NLOLT}-b}
    &=  \frac{g_{\perp\rho\sigma}}{{(p_1+p_2)}^4}
    {\rm Tr.}\left[\gamma^\rho (\slashed{p}_1+\slashed{p}_2) \gamma^\mu\slashed{\ell} \gamma_\mu (\slashed{p}_1+\slashed{p}_2)\gamma^\sigma \frac{\gamma^-}{2}\right]
    \nonumber \\
    &=  8\frac{x_A p_A^+x_B p_B^-
    {\left(\vl_\perp - y\vp_{1,\perp} - y\vp_{2,\perp}\right)}^2
    +{(\vp_{1,\perp})}^2{(\vl_{\perp})}^2
    }{y^2 x_A p_A^+{\left[x_A x_B p_A^+ p_B^- - \vp_{1,\perp}\cdot\vp_{2,\perp}\right]}^2}
    \;,\\
    T_{\ref{fig:NLOLT}-c}
    &=  T_{\ref{fig:NLOLT}-d}
    = \frac{g_{\perp\rho\sigma}}{{(p_2-\ell)}^2{(p_1+p_2)}^2}
    {\rm Tr.}\left[\gamma^\rho (\slashed{p}_1+\slashed{p}_2) \gamma^\mu\slashed{\ell} \gamma^\sigma (\slashed{p}_2-\slashed{\ell})\gamma_\mu \frac{\gamma^-}{2}\right]
    \nonumber \\
    &=  \frac{4yx_B p_B^- \left[-2\vl_{\perp}\cdot(\vl_{\perp}-y\vp_{1,\perp}-y\vp_{2,\perp}) - 2y\vp_{1,\perp}\cdot\vp_{2,\perp} -\frac{\vl_{\perp}^2 \vp_{1,\perp}^2}{x_Ap_A^+}\right] }{\left[x_A x_B p_A^+ p_B^- - \vp_{1,\perp}\cdot\vp_{2,\perp}\right]{\left(\vl_\perp - y\vp_{2,\perp}\right)}^2}
    \;.
\end{align}
In the above equations, all factors of the small transverse momenta $\vp_{1,\perp}$ and $\vp_{2,\perp}$ are retained. For high transverse momentum Drell-Yan pair production with $q_\perp \sim Q$, most of the transverse momentum of the lepton pair is generated via recoil off the radiated quark/anti-quark. Thus $\vq_\perp \sim - \vec{\ell}_\perp$ (i.e., nearly equal and opposite) and $\ell_\perp \gg p_{1,\perp},p_{2,\perp}$.

Collecting all the hadronic tensors and contracting with the leptonic tensor, we find the full matrix element square for Compton production of Drell-Yan pairs as the sum of four terms. Dropping factors of $p_{1,\perp}$ and $p_{2,\perp}$ relative to $\ell_\perp$, $q_\perp$, we obtain
\begin{align}
   |\mathcal{M}_{Compton}|^2  &= | \mathcal{M}_{\ref{fig:NLOLT}-a} |^2
    +| \mathcal{M}_{\ref{fig:NLOLT}-b} |^2
    +| \mathcal{M}_{\ref{fig:NLOLT}-c} |^2
    +| \mathcal{M}_{\ref{fig:NLOLT}-d} |^2
    =
    \int dx_A  d^2 p_{1,\perp}
    d x_B d^2 p_{2,\perp}
    \int \frac{dy d^2 \ell_\perp}{{(2\pi)}^3}
    \nonumber\\
     & \times
    {(2\pi)}^4
    \delta\left(x_A - \frac{q^+}{p_A^+} - \frac{\vl_\perp^2}{2yx_B p_B^-p_A^+}\right)
    \delta\left((1-y)x_B - \frac{q^-}{p_B^-}\right)
    \nonumber\\
     & \times
    \delta^{(2)}\left(\vp_{1,\perp} + \vp_{2,\perp} - \vq_\perp - \vl_\perp\right)
    \frac{128 \pi^2\alpha_{EM}^2 f_q^2}{3Q^2}
    f_A(x_A, p_{1,\perp} )G_B(x_B, p_{2,\perp})
    \nonumber\\
     & \times
    \left[
        \frac{2\pi\alpha_s }{N_C}
        \left(
        \frac{{(1-y)}^2+y^2}{\vl_{\perp}^2}
        +\frac{\vl_{\perp}^2 + 4 y^2 x_A p_A^+ x_B p_B^- }{4{(y  x_B p_B^- x_A p_A^+)}^2}
        \right)
        \right]\;. \label{eq:NLO_Compton}
\end{align}
We should point out that in the above term, factors of $\vp_{1,\perp}$ and $\vp_{2,\perp}$ are dropped from all expressions, except from the 2-D delta function of transverse momenta. 
This is because $|\ell_\perp + q_\perp |  \ll |\ell_\perp|$ ($\ell_\perp$ and $q_\perp$ are almost equal and opposite). Simplifying all factors of $\pi$ and $N_C$, we obtain
\begin{align}
 |\mathcal{M}_{Compton}|^2  &= \int dx_A\,d^2p_{1,\perp}\,
dx_B\,d^2p_{2,\perp}
\int dy\,d^2\ell_\perp 
\delta\left(
x_A-\frac{q^+}{p_A^+}
-\frac{\ell_\perp^2}
{2yx_Bp_B^-p_A^+}
\right) \nonumber
\\
&\quad\times
\delta\left(
(1-y)x_B-\frac{q^-}{p_B^-}
\right)
\delta^{(2)}\left(
p_{1,\perp}+p_{2,\perp}
-q_\perp-\ell_\perp
\right)  \nonumber
\\
&\quad\times 
\frac{512\pi^4\alpha_{EM}^2\alpha_s f_q^2}
{3N_CQ^2}
\left[
 \left(
        \frac{{(1-y)}^2+y^2}{\vl_{\perp}^2}
        +\frac{\vl_{\perp}^2 + 4 y^2 x_A p_A^+ x_B p_B^- }{4{(y  x_B p_B^- x_A p_A^+)}^2}
        \right)
\right] \nonumber
\\
&\quad\times
f_A(x_A,p_{1,\perp})
G_B(x_B,p_{2,\perp}). \label{eq:NLO_Compton_final}
\end{align}

The annihilation contribution, highlighted in Fig.~\ref{fig:NLOLT} (e)-(h) can be obtained using the same set of steps as for the Compton contribution above.
The spinor trace and gluon polarization sum, within the hard part of the diagrams in Fig.~\ref{fig:NLOLT} (e)-(h), is carried out below. We have retained the leading spin projectors and factored out the parts that will yield TMDPDFs, and we also drop factors of $p_{1,\perp}, p_{2,\perp}$ compared to $\ell_\perp$:
\begin{align}
    T_{\ref{fig:NLOLT}-e}
    &=  \frac{d_{\rho\sigma}(\ell)}{{(p_2-\ell)}^4}
    {\rm Tr.}\left[\gamma^\mu (\slashed{p}_2-\slashed{\ell}) \gamma^\rho \frac{\gamma^+}{2} \gamma^\sigma (\slashed{p}_2-\slashed{\ell})\gamma_\mu \frac{\gamma^-}{2}\right]
    \nonumber \\
    &=  4\frac{{(1-y)}^2\vl_{\perp}^2 + {(\vl_{\perp} - y\vp_{2,\perp})}^2}{{\left(\vl_\perp - y\vp_{2,\perp}\right)}^4}
    \nonumber  \\
    &=  4\frac{1 + {(1-y)}^2}{\vl_\perp^2}\;,\\
    T_{\ref{fig:NLOLT}-f}
    &=  \frac{d_{\rho\sigma}(\ell)}{{(p_1-\ell)}^4}
    {\rm Tr.}\left[\gamma^\rho (\slashed{p}_1-\slashed{\ell}) \gamma^\mu \frac{\gamma^+}{2} \gamma_\mu (\slashed{p}_1-\slashed{\ell})\gamma^\sigma \frac{\gamma^-}{2}\right]
    \nonumber \\
    &=  4\frac{{(\vl_{\perp} - \vp_{1,\perp})}^2}{{\left[-2 y x_A p_A^+ x_B p_B^- - 2 \frac{{(\vp_{1,\perp})}^2{(\vl_{\perp})}^2}{4y x_A p_A^+ x_B p_B^-} + 2 \vp_{1,\perp}\cdot \vl_\perp\right]}^2}
    \nonumber \\
    &=  \frac{\vl_{\perp}^2}{{\left(y x_A p_A^+ x_B p_B^-\right)}^2}\;,\\
    T_{\ref{fig:NLOLT}-g}
    &=  T_{\ref{fig:NLOLT}-h}
    = \frac{d_{\rho\sigma}(\ell)}{{(p_2-\ell)}^2{(p_1-\ell)}^2}
    {\rm Tr.}\left[\gamma^\rho (\slashed{p}_1-\slashed{\ell}) \gamma^\mu\frac{\gamma^+}{2} \gamma^\sigma (\slashed{p}_2-\slashed{\ell})\gamma_\mu \frac{\gamma^-}{2}\right]
    \nonumber \\
    &=  4\frac{-(\vl_{\perp}-y\vp_{2,\perp})\cdot(\vl_{\perp} - \vp_{1,\perp} - \vp_{2,\perp})}{y \htm \hum}
    \nonumber \\
    &=  2\frac{-1}{y x_A p_A^+ x_B p_B^-}\;.
\end{align}

Following the same steps as in the case of Compton scattering, we can drop all factors of $\vp_{1,\perp}, \vp_{2,\perp}$ from all terms above where they appear next to a factor of the hard momenta $\ell_\perp$. 
Combining all the four terms above, along with the soft terms leading to TMDPDFs, factorizing the momentum conserving delta functions, and contracting with the leptonic tensor, we obtain the matrix element squared for the NLO correction to the annihilation contribution as  

\begin{align}
     |\mathcal{M}_{Annihilation}|^2 &= | \mathcal{M}_{\ref{fig:NLOLT}-e} |^2
    +| \mathcal{M}_{\ref{fig:NLOLT}-f} |^2
    +| \mathcal{M}_{\ref{fig:NLOLT}-g} |^2
    +| \mathcal{M}_{\ref{fig:NLOLT}-h} |^2 \nonumber \\
    & =
    \int dx_A  d^2 p_{1,\perp}
    d x_B d^2 p_{2,\perp}
    \int dy d^2 \ell_\perp \delta\left(x_A - \frac{q^+}{p_A^+} - \frac{\vl_\perp^2}{2yx_B p_B^-p_A^+}\right)
    \nonumber\\
     & \times  
    \delta\left((1-y)x_B - \frac{q^-}{p_B^-}\right) \delta^{(2)}\left(\vp_{1,\perp} + \vp_{2,\perp} - \vq_\perp - \vl_\perp\right)
    \nonumber\\
     & \times
    \frac{512 \pi^4\alpha_{EM}^2 \alpha_s f_q^2}{3Q^2} \frac{(N_C^2 - 1)}{N_C^2} \left[    
    \left(
        \frac{1+{(1-y)}^2}{y \vl_{\perp}^2}
        +\frac{\vl_{\perp}^2 - 4 y x_A p_A^+ x_B p_B^- }{4{(y  x_B p_B^- x_A p_A^+)}^2}
    \right)
        \right]\;
    \nonumber\\
     & \times f_A(x_A, p_{1,\perp} )f_B(x_B, p_{2,\perp})
    \;. \label{eq:NLO_annihilation}
\end{align}

The reader will note the shifted delta functions that determine $x_A $ and $x_B$ in both Eqs.~\eqref{eq:NLO_Compton} and~\eqref{eq:NLO_annihilation}, 
compared to the leading order terms in Eq.~\eqref{eq:M_LO_LT}. 
The shifts include the extra energy-momentum that has to be included in the incoming hard partons to allow for the production of a hard recoiling quark or gluon, leading to the production of high-$q_\perp$ lepton pair. 
The reader more used to the form in terms of Mandelstam variables will be able to easily convert the last line of either equation to the form involving Mandelstam variables, using the conversions $\hat{s} = 2x_A p_A^+ x_B p_B^- $, $ \hat{t} = - \sfrac{ \ell_\perp^2}{ y }$ and $\hat{u} = -y \hat{s}$. 

The two sets of matrix elements above, from Eqs.~\eqref{eq:NLO_Compton_final} and  \eqref{eq:NLO_annihilation}, represent the real part of the high $q_\perp$ contribution outlined in Eq.~\eqref{CSS-qT}. The annihilation diagram above will also have an imaginary part at NLO, from loops. While not described in this section, these will be included in the numerical evaluations in Sec.~\ref{Sec:NLO-NLT-numerical}.
While the above expressions are widely available in the literature, we still present these in our notation here to allow for straightforward comparisons with the results at next-to-leading order and next-to-leading twist, that will be presented in the subsequent sections. 

%% file: Sect_NLO_NLT_qqbar_soft_G_t_channel.tex

Extending the NLO calculations in the preceding section to next-to-leading twist (NLT)  involves the inclusion of diagrams with double scattering, either via quarks or gluons. 
The simplest case involves taking the NLO diagrams from the preceding section and simply including scattering of any propagators above the photon lines via two gluons that emanate from the nucleus. 
All parton propagators (or lines from the proton) that are above the virtual photon emission are traveling in the direction of the proton, with large ($-$)-components of momentum, and can thus scatter off soft gluons from the nucleus.
See the diagrams in Figs.~\ref{fig:NLONLT-qqbar-soft-G-t-u-channel}, \ref{fig:NLONLT-Compton-soft-G-t-and-s-channel}, \ref{fig:NLONLT-Compton-soft-G-ts-channel-interference}, \ref{fig:NLONLT-reverse-Compton-soft-G-t-channel} where the annihilation and Compton diagrams for Drell-Yan at NLO are modified via gluon scattering from the large nucleus. 

If the gluons are on either side of the cut line, referred to as central cut diagrams, the transverse momentum $k_\perp$, brought in by the gluon, contributes to the transverse momentum $\delta$-function. 
As a result, these diagrams broaden the $q_\perp$ distribution. 
Diagrams with both gluons on the left or right of the cut (right or left cut diagrams respectively) do not change the transverse momentum budget and thus do not broaden the $q_\perp$ distribution. 
These, however, contribute negative corrections to the case of 
$\vq_\perp = - \vl_\perp + \vp_{1,\perp} + \vp_{2,\perp} $, reducing the normalization and unitarizing the entire distribution.  
We will list all leading left and right cut contributions and briefly discuss them in Sec.~\ref{Sect_non_central}.

Besides scattering off gluons, the partons from the proton can scatter off quarks or anti-quarks in the nucleus, prior to the hard process that forms the virtual photon. 
These will lead to an entire slew of new contributions, some of which have not been considered before. 
All such contributions are included in Figs.~\ref{fig:NLONLT-gluon-annihilation-Compton-soft-Q-channel}, \ref{fig:NLONLT-Compton-interference-soft-Q-channel}, \ref{fig:NLONLT-annihilation-soft-Q-channel}.
In the remainder of this section we will discuss the general form of contributions from Fig.~\ref{fig:NLONLT-qqbar-soft-G-t-u-channel}, isolating the leading diagrams at large $q_\perp \gg k_\perp \gg k^+ $, which in turn lead to diagrams without any off-forward contributions.

\subsection{Dominant and sub-dominant contributions at \texorpdfstring{$q_{\bot}^{2} \simeq Q^{2}$}{q² ≃ Q²}}

\begin{figure}[h!]
    \includegraphics[width=0.95\textwidth]{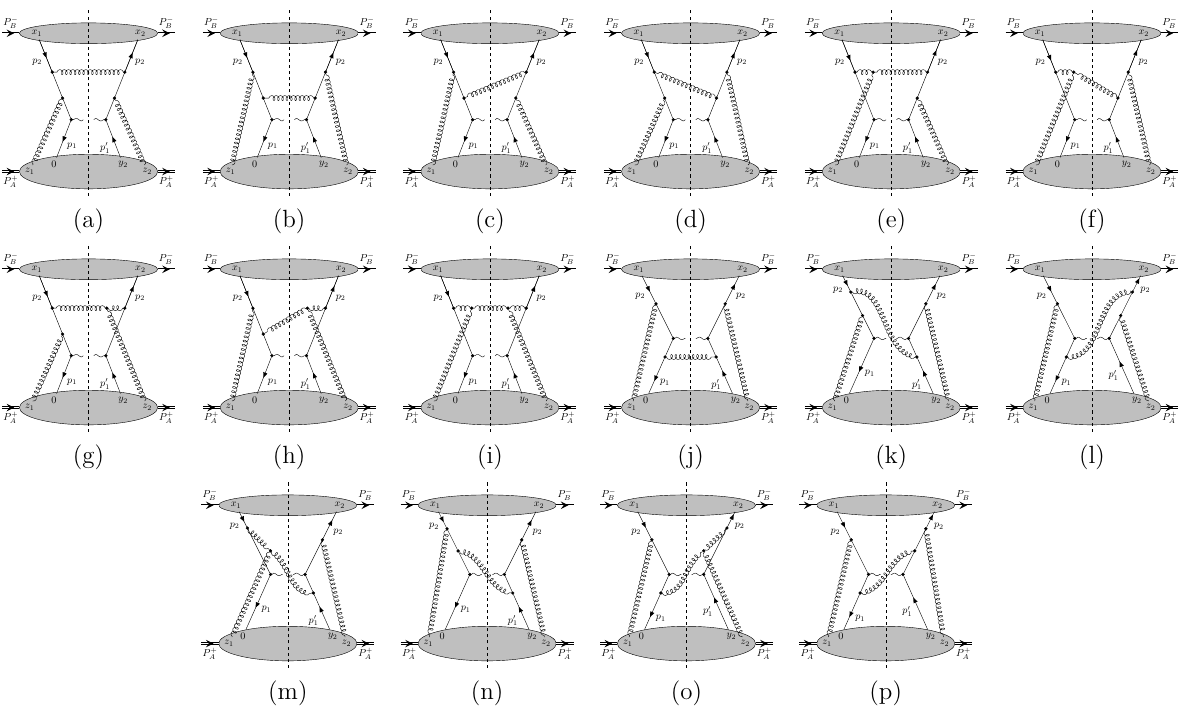}
    \centering
    \caption{Annihilation diagrams at next-to-leading order (NLO) and next-to-leading twist (NLT) with soft gluon scattering.}
    \label{fig:NLONLT-qqbar-soft-G-t-u-channel}
\end{figure}

Starting with the case of annihilation where the quark emanates from the projectile proton ($p_B$) and the anti-quark emanates from a nucleon ($p_\beta$) in the nucleus, we consider all the cases that the partons from the proton can scatter off the soft gluon field from another nucleon ($p_\alpha$) in the nucleus. 
All 16 central cut diagrams where the hard gluon is radiated in the $t$, $u$ and the $t$-$u$ interference channels, with single scattering in the amplitude and complex conjugate are included in Fig.~\ref{fig:NLONLT-qqbar-soft-G-t-u-channel}.

A majority of these diagrams are subleading in the limit where $q_\perp^2 \simeq Q^2 \gg \Lambda_{QCD}$. 
As discussed in Sec.~\ref{Sec:LONLT-numerical}, we will decompose the resulting TMDPDFs into products of collinear PDFs and Gaussian distributions for the transverse momenta 
[$G(x,k_\perp) = G(x) \exp( -k_\perp^2/\sigma)$]. 
Within this approximation, it is easy to see that values of $k^2_\perp \gg \sigma \simeq \Lambda_{QCD}^2$ are suppressed. In addition, smaller values of $x$ $[= k^+/p_A^+ = k_\perp^2/(2p_2^-p_A^+)]$ lead to greatly enhanced values of $G(x)$. 

In this sub-section, we outline the derivation of two diagrams in Fig.~\ref{fig:NLONLT-qqbar-soft-G-t-u-channel}. 
We will focus on diagrams (b) and (i).
We will demonstrate that within the scale hierarchy chosen in Eq.~\eqref{eq:scale-hierarchy}, diagram (i) is negligible compared to diagram (b). 
For the case of diagram~\ref{fig:NLONLT-qqbar-soft-G-t-u-channel}-(i), the final state version of this diagram, in the case of DIS on a large nucleus, yields the largest contribution at next-to-leading order and next-to-leading twist. 
In several previous efforts, integration over the transverse momentum and expansion of the transverse momentum $\delta$-function cause this contribution to vanish~\cite{Xing:2012nn}. 
However, this contribution is non-vanishing in the case where the $\delta$-function is not expanded.

We start by writing out the hadronic tensor for Fig.~\ref{fig:NLONLT-qqbar-soft-G-t-u-channel}-(i) as 
\begin{align}
    W^{\mu \nu} &= C(p_\alpha, p_\beta, \Delta )  \frac{e^2 g^4}{ 2 N_C} 
    \int d^4 x_1 d^4 x_2 d^4 y_2 d^4 z_1 d^4 z_2 
    \frac{d^4 r_1}{ (2\pi)^4} \frac{d^4 r_2}{ (2\pi)^4} 
    \frac{d^4 q_1}{ (2\pi)^4} \frac{d^4 q_2}{ (2\pi)^4}
    \frac{d^4 \ell}{ (2\pi)^4}
   \nonumber \\
    &\times \langle \ob{p_B | \psibar}(x_2) \gamma^\zeta \frac{\f r_2}{r_2^2 - i\epsilon} 
\gamma^\mu \langle p_\beta \ob{ - \Delta | \psi}(y_2) \ob{\psibar(0) | p_\beta + } \Delta \rangle
\gamma^\nu \frac{ \f r_1}{r_1^2 + i \epsilon} \gamma^\eta \ob{\psi(x_1) | p_B} \rangle
\nonumber \\
    &\times \frac{d_{\zeta \sigma} (q_2)}{ q_2^2 - i\epsilon } 
    V^{\sigma \rho \delta}(-q_2,-k,\ell) d_{\delta \gamma} (\ell) 2\pi \delta^+ (\ell^2) 
    V^{\gamma \alpha \beta}(-\ell, q_1, k) \frac{d_{\alpha \eta} ( q_1)}{q_1^2 + i \epsilon}
    \nonumber \\
    &\times \langle p_\alpha \ob{+ \Delta | A}\!_\rho^c (z_2) \ob{A_\beta^c(z_1) | p_\alpha -} \Delta \rangle ,
    \label{fig:NLO-NLT-double-3-gluon-vertex-initial} 
\end{align}
where the gluon polarization sum in $n\cdot A = n^+ A^- = A^-=0$ gauge is given as 
$d_{\alpha \beta} (l) = -g_{\alpha \beta} + \sfrac{ (l_\alpha n_\beta + n_\alpha l_\beta) }{l\cdot n }$. 
In the equation above, we have already summed and averaged over all color factors, 
included in the $\frac{e^2 g^4}{ 2 N_C} $ factor, which also contains the electromagnetic coupling. 
The remainder of the 3-gluon vertex is $V^{\gamma \alpha \beta} = g^{\gamma \alpha} ( -\ell - q_1)^\beta + g^{\alpha \beta} (q_1 - k )^\gamma + g^{\beta \gamma} (k + \ell )^\alpha $, and 
similarly for the vertex on the other side of the cut line $V^{\sigma \rho \delta}$.

Focusing on the pole structure of the diagram, we note the presence of four internal propagators:
\begin{align}
    P = \frac{1}{r_2^2 - i\epsilon} \frac{1}{r_1^2 + i\epsilon} 
    \frac{1}{q_2^2 - i\epsilon} \frac{1}{q_1^2 + i\epsilon}\;. 
\end{align}
We introduce the incoming and outgoing partonic momenta from the nucleons, labeled as $p_2$ for the quark from the incoming proton, $p_1$ and $p_1'$ for the incoming and outgoing anti-quark momentum from a nucleon in the nucleus, and $k_1$, $k_2$ for the incoming and outgoing momenta of the soft gluon from a nucleon in the nucleus. 
Invoking the 4-momentum conserving $\delta$-functions from each vertex, we obtain the relations: 
$q_1 = \ell - k_1$, $q_2 = \ell - k_2$, $r_1 = p_2 - \ell + k_1$ and $r_2 = p_2 -\ell  + k_2$.

The overall 4-momentum conserving $\delta$-function sets $p_1 + p_2 + k  = q  + \ell$, with $|q_\perp| \simeq |\ell_\perp| \sim Q$, and the transverse momenta of the incoming partons being much smaller ($p_{1,\perp} , p_{2,\perp} , k_\perp \ll Q$). 
We expect $\ell^- = y p_2^- \sim Q$  for $y \lessapprox 1$. As a result, $\ell^+ = \ell_\perp^2/(2\ell^-) \sim Q$ due to the on-shell condition. 
Thus all four components of $\ell$ are of the order of the hard scale, embodied by the dilepton mass $Q$. 

Incorporating these conditions, we can simplify the four propagators to obtain
\begin{align}
    q_1^2 &= k_1^2 - 2 \ell^+ k_1^- - 2\ell^- k_1^+ + 2 \vec{\ell}_\perp \cdot \vec{k}_\perp 
    \simeq - 2\ell^- k_1^+ + 2 \vec{\ell}_\perp \cdot \vec{k}_\perp\;,
    \nonumber \\
    q_2^2 &= k_2^2 - 2 \ell^+ k_2^- - 2\ell^- k_2^+ + 2 \vec{\ell}_\perp \cdot \vec{k}_\perp
    \simeq - 2\ell^- k_2^+ + 2 \vec{\ell}_\perp \cdot \vec{k}_\perp\;,
    \nonumber \\
    r_1^2 &= k_1^2 - 2\ell^+ k_1^- + 2 (p_2^- - \ell^-)k_1^+ + 2 \vl \cdot ( \vk_\perp + \vp_{2,\perp} ) 
    \simeq 2 (p_2^- - \ell^-)k_1^+ + 2 \vl \cdot ( \vk_\perp + \vp_{2,\perp} )\;,
    \nonumber \\
    r_2^2 &= k_2^2 - 2\ell^+ k_2^- + 2 (p_2^- - \ell^-)k_2^+ + 2 \vl \cdot ( \vk_\perp + \vp_{2,\perp} ) 
    \simeq 2 (p_2^- - \ell^-)k_2^+ + 2 \vl \cdot ( \vk_\perp + \vp_{2,\perp} )\;. 
    \label{eq:NLONLT-fourpoles}
\end{align}
Ignoring the $k_1^2$, $k_2^2$, and $\ell^+ k_1^-$ or $\ell^+ k_2^-$ terms, we note that the poles of these terms require $k_1^+ \simeq k_2^+ \sim (\vec{\ell}_\perp \cdot \vec{k}_\perp )/\ell^- $ 
or $[\vec{\ell}_\perp \cdot ( \vec{k}_\perp + \vp_{2,\perp})]/[2(p_2^- - \ell^-)] $. 
These will correspond to values of momentum fraction $x = (\vec{\ell}_\perp \cdot \vec{k}_\perp )/\ell^- p_A^+$ or $x = [\vec{\ell}_\perp \cdot ( \vec{k}_\perp + \vp_{2,\perp})]/[2(p_2^- - \ell^-) p_A^+] $. 
For most values of the angle between $\vl_\perp$ and $\vk_\perp$, this factor is much larger than $k_\perp^2/(2p_2^-)$. 
As a result, this pole will lead to a much smaller contribution, as the soft gluon PDF will not be large at these values of $k^+ $. 
Hence, this diagram [Fig.~\ref{fig:NLONLT-qqbar-soft-G-t-u-channel}-(i)], and diagrams with similar propagator structures, generate a subleading contribution in the $q_\perp \sim Q$ limit and will be neglected.

There is an aspect of nuance in the above statement. 
If these poles are taken, the value of $k_1^+$ will not always equal $ k_2^+$.
For example, one could take the $r_1$ pole on the left and the $q_2$ pole on the right of the cut [see Eq.~\eqref{eq:NLONLT-fourpoles}].
As a result, one does not always obtain a forward PDF but rather a combination of forward and off-forward PDFs. 
We assume that even off-forward PDFs show a similar enhancement at $x \rightarrow 0$ as regular PDFs do.

We now compute a dominant contribution in the $q_\perp \sim Q$ limit. 
In Fig.~\ref{fig:NLONLT-qqbar-soft-G-t-u-channel}-(b), the positions $z_2$/$z_1$ and $x_2$/$x_1$ coincide in spacetime. 
Therefore, we reassign $z_2$ and $z_1$ to the vertices where the radiated gluon connects to the quark line at the real and complex conjugate side after scattering. 
The hadronic tensor for Fig.~\ref{fig:NLONLT-qqbar-soft-G-t-u-channel}-(b) is given as follows, where the color structure has already been traced over:
\begin{align}
    W^{\mu \nu} &= C(p_\alpha, p_\beta, \Delta )  \frac{e^2 g^4(N_C^2 - 1)}{ 4 N_C^3} 
    \int d^4 x_1 d^4 x_2 d^4 y_2 d^4 z_1 d^4 z_2 
    \frac{d^4 r_1}{ (2\pi)^4} \frac{d^4 r_2}{ (2\pi)^4} 
    \frac{d^4 q_1}{ (2\pi)^4} \frac{d^4 q_2}{ (2\pi)^4}
    \frac{d^4 \ell}{ (2\pi)^4} \nonumber
    \\
    &\times \langle \ob{p_B | \psibar}(x_2) \gamma^\rho \frac{\f r_2}{r_2^2 - i\epsilon} e^{-ir_2 \cdot(x_2 - z_2)} 
\gamma^\zeta \frac{\f q_2}{q_2^2-i\epsilon} e^{-iq_2 \cdot (z_2 - y_2)}\gamma^{\mu} e^{-iq.(y_2 - 0)}\nonumber \\
&\times \langle p_\beta \ob{ - \Delta | \psi}(y_2) \ob{\psibar(0) | p_\beta + } \Delta \rangle
\gamma^\nu \frac{\f q_1}{q_1^2+i\epsilon} e^{-iq_1\cdot(0-z_1)}\gamma^{\sigma}\frac{ \f r_1}{r_1^2 + i \epsilon} e^{-ir_1 \cdot (z_1 - x_1)}\gamma^\beta \ob{\psi(x_1) | p_B} \rangle
\nonumber \\
    &\times d_{\zeta \sigma} (\ell)
     2\pi \delta^+ (\ell^2) e^{-i\ell \cdot (z_2 - z_1)} \langle p_\alpha \ob{+ \Delta | A}\!_\rho^c (x_2) \ob{A_\beta^c(x_1) | p_\alpha -} \Delta \rangle\;.
    \label{eq:q_qbar_hadronic_tensor_Fig_5b}
\end{align}
Collecting the phases [Eq.~\eqref{eq:extracted-phases-fig-2}] and introducing the delta functions [Eq.~\eqref{eq:introduced-deltas-fig-2}], we construct the quark, antiquark, and gluon matrix elements [Eq.~\eqref{eq:q_qbar_g_matrix_element_Fig_3}]. 
Performing the $k_1^+$ and $k_2^+$ integrations over the propagator denominators,
\begin{equation}
    \frac{1}{(p_2 \!+\! k_1)^2\!+\!i\epsilon}  \frac{1}{(p_2 \!+\! k_2)^2\!-\!i\epsilon} = 
    \frac{1}{ 2p_2^- k_1^+ \!- ( k_\perp^2\! + 2 \vp_{2,\perp}\cdot\vk_{\perp} ) +i\epsilon } 
    \cdot
     \frac{1}{ 2p_2^- k_2^+ \!- ( k_\perp^2\! + 2 \vp_{2,\perp}\cdot\vk_{\perp} ) -i\epsilon } ,
     \label{eq:k+=k_perp2/2p_2^-}
\end{equation}
yields the poles shown in Eq.~\eqref{eq:contour_integration_fig_2}. 
Combining these with the gauge correlator allows for the construction of the gluon TMDPDF, as expressed in Eq.~\eqref{eq:gauge_corr_gluon_pdf}. 
The remaining denominators do not contribute to these poles in the considered limit, instead yielding the factor 
\begin{equation*}
    \frac{1}{q_1^2+i\epsilon} \frac{1}{q_2^2-i\epsilon} =  \frac{y^2}{|{\ell}_{\perp} - y(p_{2\perp} + k_{\perp})|^4}\;.
\end{equation*}

After further modification and contraction with the metric, the squared matrix element is given by the following form with no off-forwardness in the incoming TMDPDFs:
\begin{align}
\abs{ \mathcal{M}_{ \mathrm{\ref{fig:NLONLT-qqbar-soft-G-t-u-channel}-b} } }^2
   	&= \intnlonlt \nonumber \\
   	&\quad \times \frac{ -16 \pi^6 (\nc^2 - 1) \alphaem^2 \fq^2 \alphas^2 \Rminus }{ 3 Q^2 \nc^3 (x_Bp_B^-)^3 } \frac{y^2 }{y \abs{\vlp  - y(\vp_{2\perp} + \vkp)}^4}\nonumber \\
    &\quad \times  \mathrm{Tr}\left[\frac{\gamma^+}{2}\gamma^-(\slashed{p}_2+\slashed{k}_2)\gamma^{\zeta}(\slashed{p}_2+\slashed{k}_2 -\slashed{\ell})\gamma^{\mu}\frac{\gamma^-}{2}\gamma_{\mu}(\slashed{p}_2+\slashed{k}_2-\slashed{\ell})\gamma^{\sigma}(\slashed{p}_2+\slashed{k}_2)\gamma^{-}\right]d_{\zeta \sigma}(\ell)\nonumber \\
    &\quad \times f_A(x_A, \vppone)\, f_B(x_B, \vpptwo)\, G_A(x_{k}, \vkp)\, C(p_\alpha, p_\beta)\;. 
\label{eq:M5-b-prefinal-result}
\end{align}
Carrying out the trace over spinor indices, and contracting with the gluon projector $d_{\zeta\sigma}(\ell)$, yields the simple expression
\begin{align}
    \frac{-64(x_Bp_B)^2}{y^2}[1+(1-y)^2]|\vlp - y(\vpptwo + \vkp)|^2\;. 
\end{align}
Keeping only the dominating $\vlp$ piece in the denominator, we get the following straightforward result 
\begin{align}
\abs{ \mathcal{M}_{ \mathrm{\ref{fig:NLONLT-qqbar-soft-G-t-u-channel}-b} } }^2
   	&= \intnlonlt \nonumber \\
   	&\quad \times \frac{ 1024 \pi^6 (\nc^2 - 1) \alphaem^2 \fq^2 \alphas^2 \Rminus }{ 3 Q^2 \nc^3 x_Bp_B^- } \frac{[1 + (1-y)^2] }{y \abs{\vlp }^2}\nonumber \\
    &\quad \times f_A(x_A, \vppone)\, f_B(x_B, \vpptwo)\, G_A(x_{k}, \vkp)\, C(p_\alpha, p_\beta)\;.
\label{eq:M5-b-final-result}
\end{align}
All remaining expressions for diagrams will be presented in the above form. 
Following the typical integrals over transverse momenta and longitudinal momentum fractions ($x_A, x_B, y$) are the four-momentum $\delta$-functions.  
This is followed by the overall normalization constants and the hard factor on the 4$^{\rm th}$ line, and the soft TMDPDFs on the final line. 

The above represents a leading contribution at next-to-leading order and next-to-leading twist. 
It is a leading term because the argument of the soft gluon PDF $x_k = \sfrac{k_\perp^2}{2 p_A^+ p_2^-}$ is small, leading to a large value of the PDF. 
This is the case as the intrinsic transverse momentum within a nucleon is of the order of the QCD scale $\Lambda_{QCD}$, and is thus much smaller than the $q_\perp \sim Q$ scale. 
Thus, even though 5 factors of momentum appear in the transverse momentum $\delta$-function, both $q_\perp$ and $\ell_\perp$ are much larger than the remaining 3 momentum factors. 
To keep $x_k$ as small as possible, no factor of $q_\perp$ or $\ell_\perp$ should appear in the definition of $x_k$. 

Following the above reasoning, we will retain the diagram from Fig.~\ref{fig:NLONLT-qqbar-soft-G-t-u-channel}-(b) and neglect the diagram from 
Fig.~\ref{fig:NLONLT-qqbar-soft-G-t-u-channel}-(i). 
In the subsequent sub-section, the above condition will be used to identify a subset of leading diagrams, from the large number of possible diagrams at NLO and NLT.

%% file: Sect_NLO_NLT_leading_expressions.tex

In the preceding subsection, we derived expressions for two diagrams from Fig.~\ref{fig:NLONLT-qqbar-soft-G-t-u-channel}: diagrams (b) and (i). 
In the case of diagram (i) the argument of the gluon PDF was 
$x = \sfrac{ \vl_\perp \cdot (\vk_\perp + \vp_{2,\perp} ) }{ 2(p_2^- - \ell^-) p_A^+ } $ which is considerably larger than the argument in diagram (b), where 
$x_k = \sfrac{k_\perp^2}{2 p_2^- p_A^+}$. 
This is true in the region where $q_\perp \sim \ell_\perp \gg k_\perp \sim p_{2,\perp}$.

Remarkably, a majority of diagrams have a factor of $\vl_\perp$ in the numerator of the definition of the ``soft" gluon momentum fraction. 
In order to obtain the smallest value of $x_k \sim \sfrac{k_\perp^2}{2p_2^- p_A^+}$, with no factor of $\vl_\perp$ in the numerator of $x_k$, the soft scattering has to take place much before and completely removed (i.e. not within or interfering) from the hard process, where a hard gluon (or quark in the case of Compton scattering) recoils off the high $q_\perp$ dilepton pair. 

Alternatively stated, we only retain terms that engender a length enhancement factor [see the discussion before Eq.~\eqref{eq:W2-final-result}].
In order to obtain a factor of length enhancement ($R^-$), an internal line has to go \emph{on shell}.
If that line is between a hard emission (with $\vl_\perp$) and the recoiling dilepton, then a large momentum has to be brought in by the gluon (with momentum $k$), leading to a reduction of the PDF associated with this gluon. 
In the diagrams in Fig.~\ref{fig:NLONLT-qqbar-soft-G-t-u-channel}, the $x_k$ is small (i.e., does not contain any factors of $
\vl_\perp$ or $\vq_\perp$) only for diagrams (b), (j), (n) and (p). 
Thus we only retain these 4 diagrams and neglect all others. 
The TMDPDFs that result from these 4 diagrams are all forward, with no off-forwardness, if one assumes transverse translational invariance in the nucleon [see the discussion leading up to and including Eq.~\eqref{eq:translation_invariance}].
The expression for the diagram of Fig.~\ref{fig:NLONLT-qqbar-soft-G-t-u-channel}-(b) was derived in the preceding subsection and expressed in Eq.~\eqref{eq:M5-b-final-result}.
We will only present the final expression for Fig.~\ref{fig:NLONLT-qqbar-soft-G-t-u-channel}-(j) below [as the derivation is similar to Fig.~\ref{fig:NLONLT-qqbar-soft-G-t-u-channel}-(b)]:
\begin{align}
\abs{ \mathcal{M}_{ \mathrm{\ref{fig:NLONLT-qqbar-soft-G-t-u-channel}-j} } }^2
	&= \intnlonlt \nonumber \\
    &\quad \times \frac{ 1024 \pi^6 (\nc^2 - 1) \alphaem^2 \fq^2 \alphas^2 \Rminus }{ 3 Q^2 \nc^3 x_Bp_B^- }
    \frac{ \abs{\vlp}^2}{y [2yx_Ap_A^+x_Bp_B^-]^2} \nonumber \\
    &\quad \times f_A(x_A, \vppone)\, f_B(x_B, \vpptwo)\, G_A(x_{k}, \vkp)\, C(p_\alpha, p_\beta)\;.
\label{eq:M5-j-final-result}
\end{align}
The above form is almost identical to the expression for the diagram of Fig.~\ref{fig:NLONLT-qqbar-soft-G-t-u-channel}-(b) in Eq.~\eqref{eq:M5-b-final-result}, except for the hard factor. The expressions for the diagrams in Fig.~\ref{fig:NLONLT-qqbar-soft-G-t-u-channel}-(n) and (p) are identical (the diagrams are mirror images of each other) and are expressed as
%
\begin{align}
\abs{ \mathcal{M}_{ \mathrm{\ref{fig:NLONLT-qqbar-soft-G-t-u-channel}-n} } }^2 = \abs{ \mathcal{M}_{ \mathrm{\ref{fig:NLONLT-qqbar-soft-G-t-u-channel}-p} } }^2
	&= - \intnlonlt \nonumber \\
	&\quad \times \frac{ 1024 \pi^6 (\nc^2 - 1) \alphaem^2 \fq^2 \alphas^2 \Rminus } { 3 Q^2 \nc^3 x_Bp_B^- } \frac{1}{y[2y x_Ap_A^+x_Bp_B^-] } \nonumber \\
    &\quad \times f_A(x_A, \vppone)\, f_B(x_B, \vpptwo)\, G_A(x_{k}, \vkp)\, C(p_\alpha, p_\beta)\;.
\label{eq:M5-np-final-result}
\end{align}

\begin{figure}[h!]
    \includegraphics[width=0.95\textwidth]{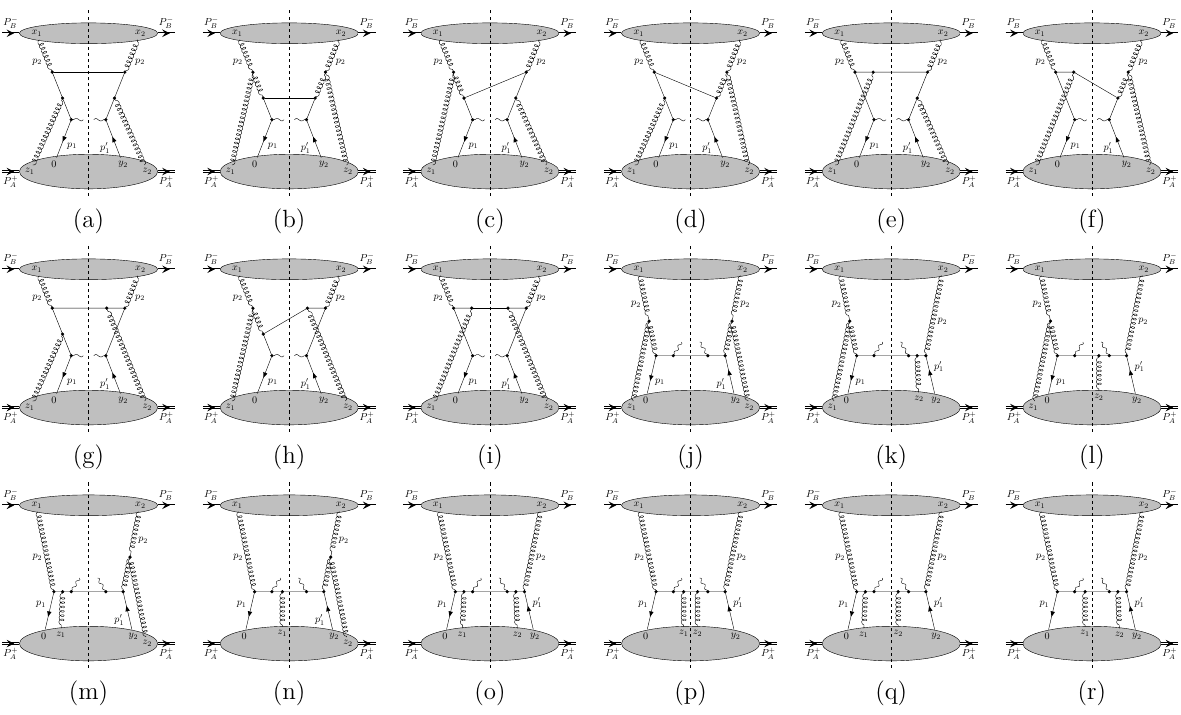}
    \centering
    \caption{Compton diagrams at NLO and NLT in $t$-channel and $s$-channel with soft gluon scattering, and the hard gluon from the proton.}
    \label{fig:NLONLT-Compton-soft-G-t-and-s-channel}
\end{figure}

Once again, almost all factors are identical except for the hard factors. Given these similarities in structure, as well as the similarity in the \emph{in} and \emph{out} and soft scattering states, we can combine all 4 diagrams to yield the leading matrix elements in the $q_\perp \sim Q$ limit from all annihilation diagrams with soft gluon scattering in Fig.~\ref{fig:NLONLT-qqbar-soft-G-t-u-channel}, as
\begin{align}
\sum_{ \mathrm{\ref{fig:NLONLT-qqbar-soft-G-t-u-channel}-bjnp} } \abs{ \mathcal{M}_{qqg} }^2
	&= \intnlonlt \nonumber \\
    &\quad \times \frac{ 1024 \pi^6 (\nc^2 - 1) \alphaem^2 \fq^2 \alphas^2 \Rminus }{ 3 Q^2 \nc^3 x_Bp_B^- } \nonumber \\
    &\quad \times \left[  \left[\frac{1 + (1-y)^2}{y}\right]\frac{1}{\abs{\vlp}^2} + \frac{\abs{\vlp}^2 - 4yx_Ap_A^+x_Bp_B^-}{y[2yx_Ap_A^+x_Bp_B^-]^2}  \right] \nonumber \\
    &\quad \times f_A(x_A, \vppone)\, f_B(x_B, \vpptwo)\, G_A(x_{k}, \vkp)\, C(p_\alpha, p_\beta)\;.
\label{eq:qqg-final-result}
\end{align} 
In the above expression, we have ignored all factors of $\vp_{1,\perp},\vp_{2,\perp}$ and $\vk_{\perp}$ where they appear next to a factor of the large dilepton transverse momentum $\vq_\perp$ or the large recoil momentum $\vl_\perp$. The small factors of transverse momenta are only retained in the transverse momentum $\delta$-function, where the sum of the opposing momenta $ |\vl_\perp + \vq_\perp | \sim k_\perp \sim p_{1,\perp} \sim p_{2,\perp}$.

\begin{figure}[h!]
    \includegraphics[width=0.95\textwidth]{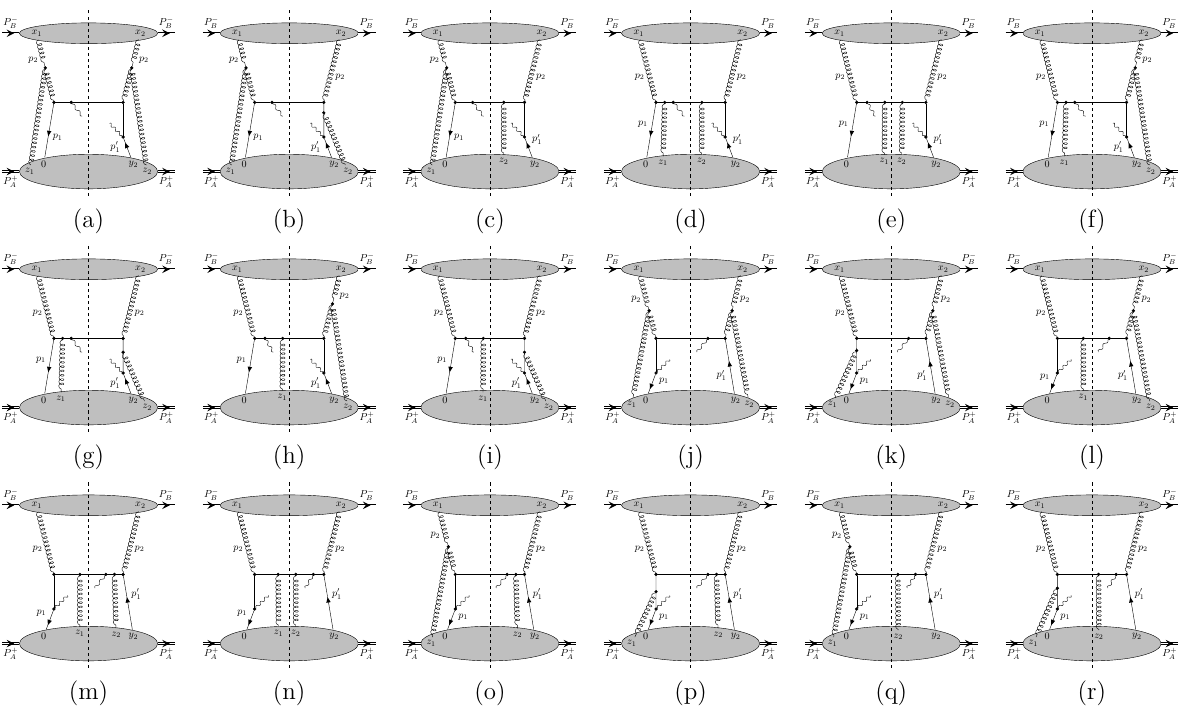}
    \centering
    \caption{Compton interference diagrams at NLO and NLT with soft gluon scattering, and the hard gluon from the proton.}
    \label{fig:NLONLT-Compton-soft-G-ts-channel-interference}
\end{figure}

\begin{figure}[h!]
    \includegraphics[width=0.95\textwidth]{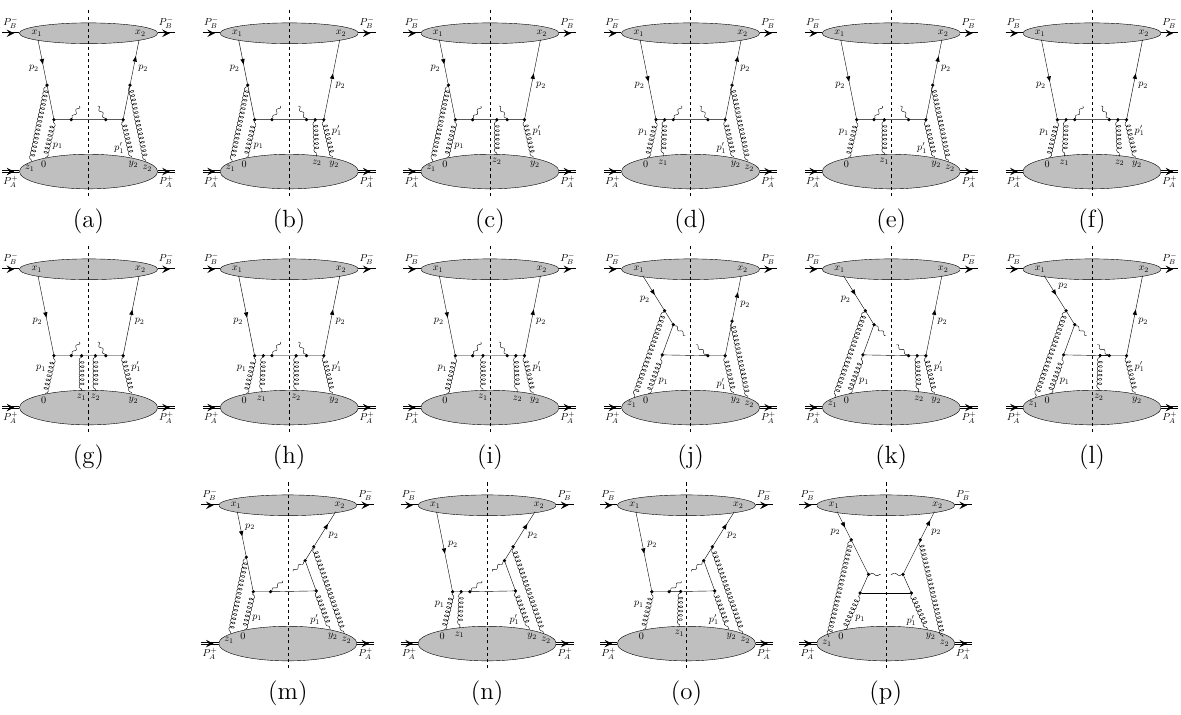}
    \centering
    \caption{Compton diagrams at NLO and NLT, where the hard quark (anti-quark) emanates from the proton, with soft gluon scattering, and the hard gluon from the nucleus.}
    \label{fig:NLONLT-reverse-Compton-soft-G-t-channel}
\end{figure}

The next case to consider is that of Compton scattering. 
In Fig.~\ref{fig:NLONLT-Compton-soft-G-t-and-s-channel} we list all diagrams where the hard process (in the amplitude and complex conjugate) is either in the $t$ or the $s$ channels. 
In Fig.~\ref{fig:NLONLT-Compton-soft-G-ts-channel-interference}
we list all diagrams where there is an interference between the $t$ and $s$ channels. 
Both Figs.~\ref{fig:NLONLT-Compton-soft-G-t-and-s-channel} and \ref{fig:NLONLT-Compton-soft-G-ts-channel-interference} include diagrams where the incoming hard gluon emanates from the projectile proton. 
The flipped processes, where the hard gluon emanates from the nucleus, are included in Fig.~\ref{fig:NLONLT-reverse-Compton-soft-G-t-channel}. 

Following the criteria for including only leading diagrams in the $q_\perp \sim Q$ limit, we notice that in the diagrams in Fig.~\ref{fig:NLONLT-Compton-soft-G-t-and-s-channel}, only diagrams (b) and (j) contain contributions where soft scattering occurs in the far past compared to the hard interaction. 
Thus, only these two diagrams are leading. 
Diagrams (a), and (c)-(i) all involve contributions where the soft scattering takes place simultaneously with the hard process, and require an $x \sim \sfrac{\ell_\perp k_\perp }{ (2p_A^+ p_2^-) }$, and are thus neglected. 
Diagrams (k)-(o) and (q,r) all involve soft gluon scattering before the hard process in the amplitude and after the hard process in the complex conjugate. 
Since the soft gluons in the amplitude and complex conjugate have to be located in the same nucleon due to color confinement, this locates the soft gluon to within a nucleon of the hard process. 
As a result, these terms do not engender any length enhancement, and are thus also neglected. 
Finally, we ignore contributions from final state scattering such as in Fig.~\ref{fig:NLONLT-Compton-soft-G-t-and-s-channel}-(p). 
In the case of PHENIX, with a $\sqrt{s_{\rm NN}} = 200$~GeV, and a detection rapidity of $1.2 < |Y| < 2.2$ , these hard partons travel almost perpendicular to the beam, and thus, the nucleus has mostly passed the partons prior to any re-interaction.

Given these constraints, we only retain diagrams (b) and (j) from Fig.~\ref{fig:NLONLT-Compton-soft-G-t-and-s-channel}. The expression for the $t$-channel process of diagram (b) is given in the standard form as
\begin{align}
\abs{ \mathcal{M}_{ \mathrm{\ref{fig:NLONLT-Compton-soft-G-t-and-s-channel}-b} } }^2
   	&= \intnlonlt \nonumber \\
    &\quad \times \frac{ 2048 \pi^6 \alphaem^2 \fq^2 \alphas^2 \Rminus }{ 3 Q^2 (\nc^2 - 1) x_Bp_B^- } 
    \frac{[(1-y)^2 + y^2]}{\abs{\vlp}^2} \nonumber \\
    &\quad \times f_A(x_A, \vppone)\, G_B(x_B, \vpptwo)\, G_A(x_{k}, \vkp)\, C(p_\alpha, p_\beta)\;.
\label{eq:M6-b-final-result}
\end{align}
Similar to the case of annihilation considered before, the Compton process with soft scattering continues to possess the collinearly divergent splitting function (as is the case without soft scattering). The expression for the $s$-channel process of the diagram in Fig.~\ref{fig:NLONLT-Compton-soft-G-t-and-s-channel}-(j) is given as 
\begin{align}
\abs{ \mathcal{M}_{ \mathrm{\ref{fig:NLONLT-Compton-soft-G-t-and-s-channel}-j} } }^2
   	&= \intnlonlt \nonumber \\
    &\quad \times \frac{ 2048 \pi^6 \alphaem^2 \fq^2 \alphas^2 \Rminus }{ 3 Q^2 (\nc^2 - 1) x_Bp_B^- } \frac{ \abs{\vlp}^2}{ [2yx_Ap_A^+ x_Bp_B^-]^2} \nonumber \\
    &\quad \times f_A(x_A, \vppone)\, G_B(x_B, \vpptwo)\, G_A(x_{k}, \vkp)\, C(p_\alpha, p_\beta)\;,
\label{eq:M6-j-final-result}
\end{align}
which, as in the case without soft scattering, has no collinear divergence. As in the case of the $t$-channel Compton process with scattering, we only retain contributions with scattering in the initial state, which are far removed in distance from the hard process. These terms give rise to large length enhancement factors and are further enhanced by the magnitude of the soft gluon PDF with the smallest $x$ possible. 

In Fig.~\ref{fig:NLONLT-Compton-soft-G-ts-channel-interference}, we list all the contributions from the interference between $t$ and $s$ channel scattering. 
Once again, only 2 diagrams (a) and (j) are dominant in the limit $q_\perp \sim Q$. 
Both of these have the same structure and are listed below in the standard form:
\begin{align}
\abs{ \mathcal{M}_{ \mathrm{\ref{fig:NLONLT-Compton-soft-G-ts-channel-interference}-a} } }^2 = \abs{ \mathcal{M}_{ \mathrm{\ref{fig:NLONLT-Compton-soft-G-ts-channel-interference}-j} } }^2
   	&= \intnlonlt \nonumber \\
    &\quad \times \frac{ 2048 \pi^6 \alphaem^2 \fq^2 \alphas^2 \Rminus }{ 3 Q^2 (\nc^2 - 1) x_Bp_B^- } \frac{1}{2 x_A p_A^+ x_B p_B^-} \nonumber \\
    &\quad \times f_A(x_A, \vppone)\, G_B(x_B, \vpptwo)\, G_A(x_{k}, \vkp)\, C(p_\alpha, p_\beta)\;. 
\label{eq:M7-aj-final-result}
\end{align}
The $s$ and $t$ channel interference terms also do not possess a collinear divergence. 
Combining all these 4 terms together yields the full NLO and NLT contribution from proton-induced Compton scattering (hard gluon from proton) in a $p$-$A$ collision as 
\begin{align}
\sum_{ \mathrm{\ref{fig:NLONLT-Compton-soft-G-t-and-s-channel}-bj,\   \ref{fig:NLONLT-Compton-soft-G-ts-channel-interference}-aj} } \abs{ \mathcal{M}_{gqg} }^2
   	&= \intnlonlt \nonumber \\
    &\quad \times \frac{ 2048 \pi^6 \alphaem^2 \fq^2 \alphas^2 \Rminus }{ 3 Q^2 (\nc^2 - 1) x_Bp_B^- } \nonumber \\
    &\quad \times \left[ \left[y^2 + (1-y)^2\right]\frac{1}{\abs{\vlp}^2} + \frac{\abs{\vlp}^2 + 4y^2x_Ap_A^+x_Bp_B^-}{[2yx_Ap_A^+x_Bp_B^-]^2}  \right] \nonumber \\
    &\quad \times f_A(x_A, \vppone)\, G_B(x_B, \vpptwo)\, G_A(x_{k}, \vkp)\, C(p_\alpha, p_\beta)\;.
\label{eq:gqg-final-result}
\end{align}
The hard factor for the equation above is contained in the fourth line. 
It contains terms which are both singular in $\ell_\perp$ and terms that are not singular. 
Unlike the case where $q_\perp \ll Q$, where only the singular term dominates, in the region where $q_\perp \sim Q$, both terms contribute similar portions to the matrix element.

The last set of terms to consider that involve soft gluon scattering are the cases where the hard gluon in Compton scattering emanated from the nucleus. These are represented in Fig.~\ref{fig:NLONLT-reverse-Compton-soft-G-t-channel}.
Because of the pre-scattering in the nucleus, these diagrams cannot be directly obtained using crossing symmetry from the Compton scattering diagrams of Figs.~\ref{fig:NLONLT-Compton-soft-G-t-and-s-channel} and \ref{fig:NLONLT-Compton-soft-G-ts-channel-interference}.
These include diagrams in the $s$-channel, $u$-channel, and their interferences. 
The leading terms in the $q_\perp \sim Q$ limit arise from soft gluon scattering in the far past, away from the hard process. 
The diagrams that contribute in this limit are the diagrams in Fig.~\ref{fig:NLONLT-reverse-Compton-soft-G-t-channel}-(a), (j), (m), and (p). The combination of all four diagrams yields the factor:
\begin{align}
\sum_{ \mathrm{\ref{fig:NLONLT-reverse-Compton-soft-G-t-channel}-ajmp} } \abs{ \mathcal{M}_{qgg} }^2
   	&= \intnlonlt \nonumber \\
    &\quad \times \frac{ 512 \pi^6 \alphaem^2 \fq^2 \alphas^2 \Rminus }{ 3 Q^2 \nc^2 (x_Bp_B^-)^2 } \frac{1}{\big[ 2yx_Ap_A^+x_Bp_B^- \big]^{2}}  \nonumber \\
    &\quad \times \frac{1}{x_Ap_A^+} \left\{ \left[ 2x_Ap_A^+x_Bp_B^- - \frac{\abs{\vlp}^2}{y} \right]^2 + \left[ 2yx_Ap_A^+x_Bp_B^- + \frac{\abs{\vlp}^2}{y} \right]^2  \right\} \nonumber \\
    &\quad \times G_A(x_A, \vppone)\, f_B(x_B, \vpptwo)\, G_A(x_{k}, \vkp)\, C(p_\alpha, p_\beta)\;.
\label{eq:qgg-final-result}
\end{align}

With the above equation, we have now considered all central cut diagrams at next-to-leading order (NLO) and next-to-leading twist with soft gluon rescattering. 
If the soft gluons were removed, the \emph{skeleton} of the diagram would reduce to the leading twist NLO processes of annihilation and Compton scattering. 
Leading contributions at NLO and next-to-leading twist include processes where the hard partons in the proton undergo soft scattering in a nucleon of the large nucleus, prior to the hard process of high-$q_T$, high-$Q$ dilepton production. 

While these processes are suppressed by a factor of the hard momentum $p_B^-$, they are enhanced by both the length of the nucleus $R^-$ and the large value of the PDF at low-$x$. 
The factorization of the soft scattering off of a completely separate nucleon allows for very small values of $x=\frac{k_\perp^2}{2p_2^- p_A^+}$.
It also removes the possibility of off-forward distributions for the soft gluons, allowing for straightforward numerical evaluation.
The soft scattering can take place at any nucleon along the path of incidence up to the hard scattering that leads to the formation of the Drell-Yan pair and recoiling jet. 
Averaging over all locations of the hard scattering yields the factor of $R^- = R_0^- (A^{1/3} -1)$, where $R_0^- = \sqrt{2}R_0$, and $R_0$ is half the average distance between a subsequent pair of nucleons.

\subsection{Leading contributions from soft quark (anti-quark) scattering}
\label{Sec:NLO_NLT_leading_Q}

In Sec.~\ref{sec:exotic_LO_NLT}, we highlighted the possibility of new diagrams that could arise at next-to-leading twist, even at leading order (not counting the order from scattering), due to soft re-scattering off quarks (or anti-quarks) in the nucleons. 
At next-to-leading order and next-to-leading twist, the number of these novel contributions is quite large. 
The contributions from these diagrams are not parametrically suppressed compared to the case of soft gluon scattering in the preceding subsection.

\begin{figure}[h!]
    \includegraphics[width=0.95\textwidth]{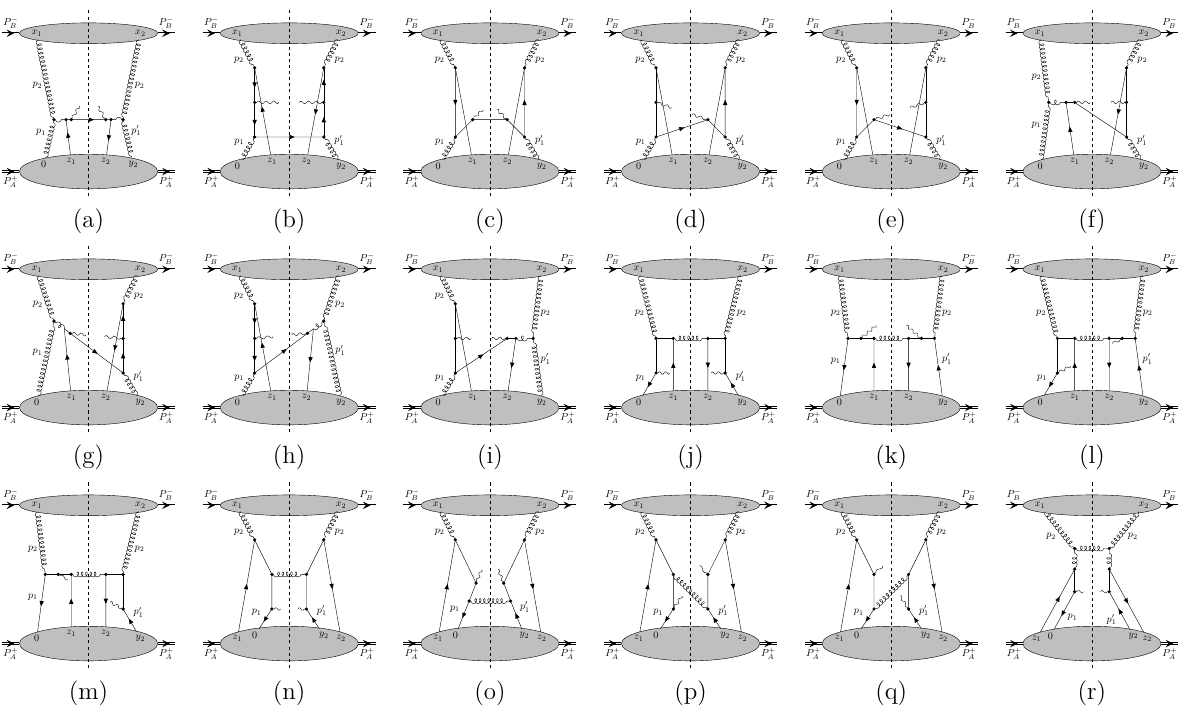}
    \centering
    \caption{Gluon annihilation and Compton diagrams at NLO and NLT with soft quark anti-quark scattering, and the hard gluon from the proton.}
    \label{fig:NLONLT-gluon-annihilation-Compton-soft-Q-channel}
    \label{fig:gqq}
\end{figure}

We start with the case of hard gluon annihilation with soft quark (anti-quark) scattering as shown in diagrams (a)-(i) in Fig.~\ref{fig:NLONLT-gluon-annihilation-Compton-soft-Q-channel}. 
In order not to cause confusion with Compton scattering, we remind the reader that the hard partons emanate from locations $0$ and $y_2$ in the nucleus, and from $x_1$ and $x_2$ in the proton. 
The soft partons originate at $z_1$ and $z_2$ in the nucleus.

Of these 9 gluon annihilation diagrams, only diagrams (b), (c), (d), and (e) are leading. 
In these diagrams the soft scattering is far removed from the hard process, and thus we obtain the dual factors of length enhancement and the large value of the PDF due to small values of the quark (anti-quark) momentum fraction $x$. 
While the spinor trace and gluon polarization sum structure of these diagrams may be slightly different from the case of soft gluon scattering, the pole and residue structure (guided by momentum flow in the diagram) is identical. 
As a result, the values of the resulting momentum fractions are the same, with the soft quark momentum fraction [in diagrams (b), (c), (d) and (e)] given as $x_k = \sfrac{k_\perp^2}{2p_A^+ p_2^-} $, where $k_\perp$ is now the transverse momentum of the soft quark, off of which the hard gluon scatters and converts to a hard quark itself. 

We start with the case of the diagram in Fig.~\ref{fig:NLONLT-gluon-annihilation-Compton-soft-Q-channel}-(b). 
Here, the incoming gluon from the proton, with light cone momentum $x_B p_B^-$ scatters off a soft quark in a nucleon in the nucleus, and converts to a hard quark which possesses the majority of the momentum of the original hard gluon. 
The incoming hard gluon from a nucleon in the nucleus, with light cone momentum $x_A p_A^+$, splits into a quark anti-quark pair with large transverse momenta $\vl_\perp$ and $-\vl_\perp$. The hard anti-quark, moving in the ($+$)-direction, annihilates the hard quark moving in the ($-$)-direction, leading to the formation of the dilepton pair with large transverse momentum $q_\perp \sim \ell_\perp$. The expression for this diagram in Fig.~\ref{fig:NLONLT-gluon-annihilation-Compton-soft-Q-channel}-(b) is given as
%
\begin{align}
\abs{ \mathcal{M}_{ \mathrm{\ref{fig:NLONLT-gluon-annihilation-Compton-soft-Q-channel}-b} } }^2
	&= \intnlonlt \nonumber \\
	&\quad \times \frac{ 512 \pi^6 \alphaem^2 \fq^2 \alphas^2 \Rminus }{ 3 Q^2 \nc^2 (x_Bp_B^-)^2 } \frac{1}{\big[ 2yx_Ap_A^+x_Bp_B^-\big]^{2}} \nonumber \\
    &\quad \times \Bigg\{ \frac{x_Ap_A^+}{\abs{\vppone}^2} \bigg\{ 4(x_Bp_B^-)^2 \abs{\vlp}^2 \bigg\} \nonumber \\
    &\quad \quad \quad + \frac{1}{x_Ap_A^+} \bigg\{ \left[ 2x_Ap_A^+x_Bp_B^- - \frac{1}{y}\abs{\vlp}^2\right]^2  + \frac{1}{y^2} \abs{\vlp}^4 \nonumber \bigg\} \Bigg\} \nonumber \\
    &\quad \times G_A(x_A, \vppone)\, G_B(x_B, \vpptwo)\, f_A(x_{k}, \vkp)\, C(p_\alpha, p_\beta)\;.
\label{eq:M9-b-final-result}
\end{align}
One notes immediately that the overall momentum conserving $\delta$-functions are the same as in the preceding section on soft gluon scattering. 
One notes the presence of the soft factors $G_A(x_A, \vppone)$, $G_B(x_B, \vpptwo)$, and $f_A(x_{k}, \vkp)$, which represent the two hard gluons (from the nucleus and proton) and the soft quark from the nucleus $A$.
Given the small value of $x_k$, the soft quark or anti-quark is most likely drawn from the sea distribution within a nucleon.
As such, it is approximately a factor of $2$ less in magnitude compared to the soft gluon PDF at low-$x$~\cite{H1:2009pze}. 
Hence, quark scattering contributions are not parametrically suppressed compared to soft gluon scattering contributions. 

The hard part of the above process, which includes the recoiling quark and the high $q_\perp$ dilepton, is in the $t$-channel. The $s$-channel version of diagram is in Fig.~\ref{fig:NLONLT-gluon-annihilation-Compton-soft-Q-channel}-(c), with the final form expressed as 
%
\begin{align}
\abs{ \mathcal{M}_{ \mathrm{\ref{fig:NLONLT-gluon-annihilation-Compton-soft-Q-channel}-c} } }^2
	&= \intnlonlt \nonumber \\
	&\quad \times \frac{ 512 \pi^6 \alpha_{\mathrm{EM}}^2 f_q^2 \alpha_S^2 R^- }{ 3 Q^2 \nc^2 (x_Bp_B^-)^2 } \frac{1}{\big[ 2yx_Ap_A^+x_Bp_B^- \big]^{2}} \nonumber \\
	&\quad \times \Bigg\{ \frac{x_Ap_A^+}{\abs{\vppone}^2} \bigg\{ 4(x_Bp_B^-)^2 \abs{\vlp}^2 \bigg\} + \frac{1}{x_Ap_A^+} \bigg\{ \left[2yx_Ap_A^+x_Bp_B^-\right]^2 \bigg\} \Bigg\} \nonumber \\
	&\quad \times G_A(x_A, \vppone)\, G_B(x_B, \vpptwo)\, f_A(x_{k}, \vkp)\, C(p_\alpha, p_\beta)\;. 
\label{eq:M9-c-final-result}
\end{align}
The interference between the $s$ and $t$ channel diagrams are contained in Figs.~\ref{fig:NLONLT-gluon-annihilation-Compton-soft-Q-channel}-(d) and (e). 
Both of these have the same formula, expressed as 
%
\begin{align}
\abs{ \mathcal{M}_{ \mathrm{\ref{fig:NLONLT-gluon-annihilation-Compton-soft-Q-channel}-d} } }^2 = \abs{ \mathcal{M}_{ \mathrm{\ref{fig:NLONLT-gluon-annihilation-Compton-soft-Q-channel}-e} } }^2 
	&= -\intnlonlt \nonumber \\
    &\quad \times \frac{ 512 \pi^6 \alphaem^2 \fq^2 \alphas^2 \Rminus }{ 3 Q^2 \nc^2 (x_Bp_B^-)^2 }  \frac{1}{\big[ 2yx_Ap_A^+x_Bp_B^-\big]^{2}} \nonumber\\
    &\quad \times \Bigg\{ \frac{x_Ap_A^+}{\abs{\vppone}^2} \bigg\{ 4(x_Bp_B^-)^2 \abs{\vlp} \bigg\} - \frac{1}{x_Ap_A^+} \bigg\{2x_Ap_A^+x_Bp_B^-\abs{\vlp}^2 \bigg\} \Bigg\} \nonumber \\
    &\quad \times G_A(x_A, \vppone)\, G_B(x_B, \vpptwo)\, f_A(x_{k}, \vkp)\, C(p_\alpha, p_\beta)\;.
\label{eq:M9-de-final-result}
\end{align}

All four terms above possess a collinear divergence in $p_{1,\perp}$. However, this divergence cancels in the sum of all four terms to yield the full expression for gluon-gluon annihilation with soft quark scattering as
\begin{align}
\sum_{ \mathrm{\ref{fig:gqq}-bcde} } \abs{ \mathcal{M}_{ggq} }^2
	&= \intnlonlt \nonumber \\
    &\quad \times \frac{ 512 \pi^6 \alphaem^2 \fq^2 \alphas^2 \Rminus }{ 3 Q^2 \nc^2 (x_Bp_B^-)^2 }  \frac{1}{\big[ 2yx_Ap_A^+x_Bp_B^-\big]^{2}} \nonumber\\
    &\quad \times \frac{1}{x_Ap_A^+} \left\{ \left[ 2x_Ap_A^+x_Bp_B^- - \frac{\abs{\vlp}^2}{y} \right]^2 + \left[ 2yx_Ap_A^+x_Bp_B^- + \frac{\abs{\vlp}^2}{y} \right]^2  \right\} \nonumber \\
	&\quad \times G_A(x_A, \vppone)\, G_B(x_B, \vpptwo)\, f_A(x_{k}, \vkp)\, C(p_\alpha, p_\beta)\;.
\label{eq:ggq-final-result}
\end{align}
A close examination of Eq.~\eqref{eq:ggq-final-result} above (for gluon annihilation with soft quark scattering) and Eq.~\eqref{eq:qgg-final-result} (for Compton scattering with the hard gluon from the nucleus with a hard quark from the proton and soft gluon scattering) will show that these terms are identical other than the flavors of the incoming partons, as realized through their TMDPDF products in the last line of either equation.
This is not surprising, as the basic hard part of either diagram is the process of Compton scattering with a hard quark from the proton side [with large light-cone momentum in the ($-$)-direction], and a hard gluon from the nuclear side [with large light-cone momentum in the ($+$)-direction]. 

\begin{figure}[h!]
    \includegraphics[width=0.95\textwidth]{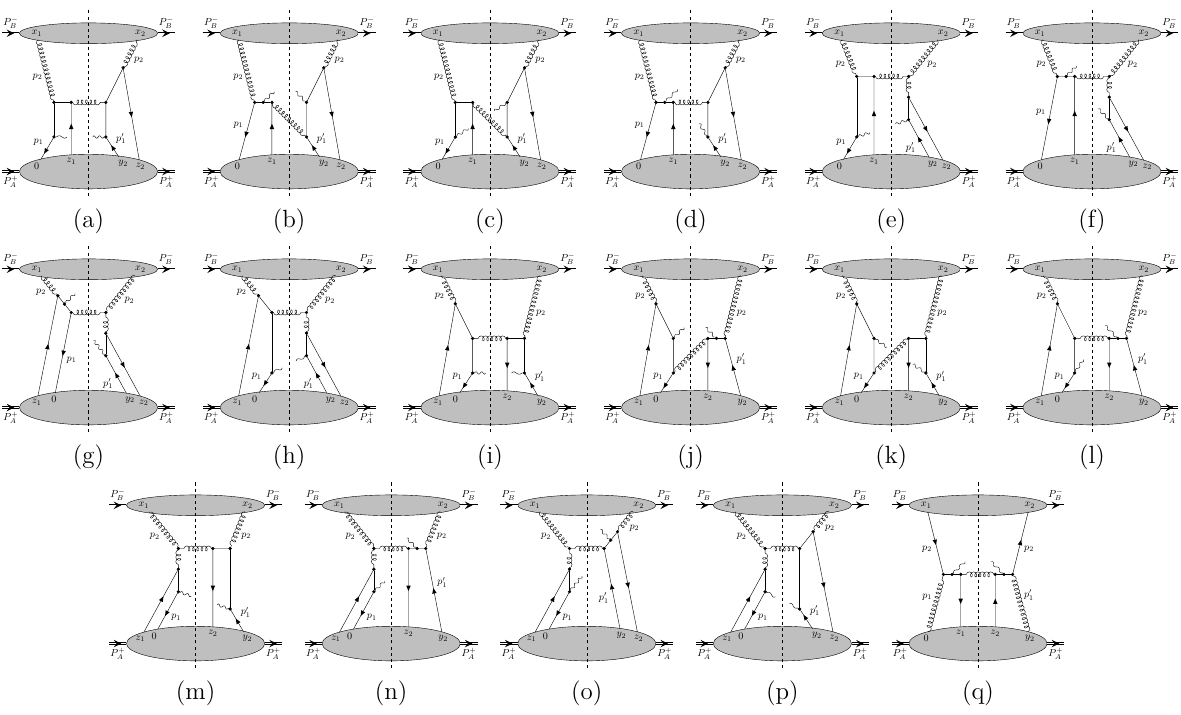}
    \centering
    \caption{Compton like interference diagrams at NLO and NLT with soft quark anti-quark scattering, and the hard gluon from the proton. None of these diagrams include a factor of length enhancement and a PDF at small-$x$, hence none are leading in the $q_\perp \sim Q$ limit.}
    \label{fig:NLONLT-Compton-interference-soft-Q-channel}
\end{figure}

The next set of diagrams that are leading in the $q_\perp \sim Q$ limit are diagrams (n), (o), (p), and (q) in Fig.~\ref{fig:NLONLT-gluon-annihilation-Compton-soft-Q-channel}. 
These involve a hard gluon from the proton that scatters off a soft quark (anti-quark) in a nucleon from the nucleus and turns into a hard quark (anti-quark); these then radiate a hard gluon and annihilate off hard anti-quarks (quarks) from another nucleon in the nucleus [$t$-channel as in Fig.~\ref{fig:NLONLT-gluon-annihilation-Compton-soft-Q-channel}-(n)]. Alternatively, the hard anti-quark (quark) from the nucleon in the nucleus could radiate a hard gluon [$u$-channel as in Fig.~\ref{fig:NLONLT-gluon-annihilation-Compton-soft-Q-channel}-(o)], and then annihilate off the hard quark (anti-quark) coming from the proton going direction. 
The diagrams in Fig.~\ref{fig:NLONLT-gluon-annihilation-Compton-soft-Q-channel}-(p) and (q) represent interference between the $t$ and $u$ channels.

The hard part of this diagram, i.e. the part of the diagram past the soft scattering off the quark (anti-quark) from the nucleon in the nucleus, is essentially the process of annihilation. As a result, summing the Feynman rules from the four diagrams yields, 
\begin{align}
\sum_{ \mathrm{\ref{fig:gqq}-nopq} } \abs{ \mathcal{M}_{gqq} }^2
	&= \intnlonlt \nonumber \\
    &\quad \times \frac{ 1024 \pi^6 (\nc^2 - 1) \alphaem^2 \fq^2 \alphas^2 \Rminus }{ 3 Q^2 \nc^3 x_Bp_B^- } \nonumber \\
    &\quad \times \left[  \left[\frac{1 + (1-y)^2}{y}\right]\frac{1}{\abs{\vlp}^2} + \frac{\abs{\vlp}^2 - 4yx_Ap_A^+x_Bp_B^-}{y[2yx_Ap_A^+x_Bp_B^-]^2}  \right] \nonumber \\
    &\quad \times f_A(x_A, \vppone)\, G_B(x_B, \vpptwo)\, f_A(x_{k}, \vkp)\, C(p_\alpha, p_\beta)\;.
\label{eq:gqq-final-result}
\end{align}
As in the case of Eq.~\eqref{eq:ggq-final-result} above, the preceding equation is almost identical to the case of annihilation with soft gluon scattering in Eq.~\eqref{eq:qqg-final-result}. 
The only difference is in the soft TMDPDF factors, which indicate that a hard gluon emanates from the proton, and a soft quark (anti-quark) from a nucleon in the nucleus. 
Once the hard gluon scatters with the soft quark (anti-quark), it turns into a hard quark (anti-quark), which then propagates through the nucleus and annihilates off a hard anti-quark (quark), with an associated hard gluon radiation.  
All other factors, such as the arguments of the $\delta$-functions, the normalization factors of color, coupling, constants, momentum and distance, as well as the hard part, are identical to that in Eq.~\eqref{eq:qqg-final-result}.

\begin{figure}[h!]
    \includegraphics[width=0.95\textwidth]{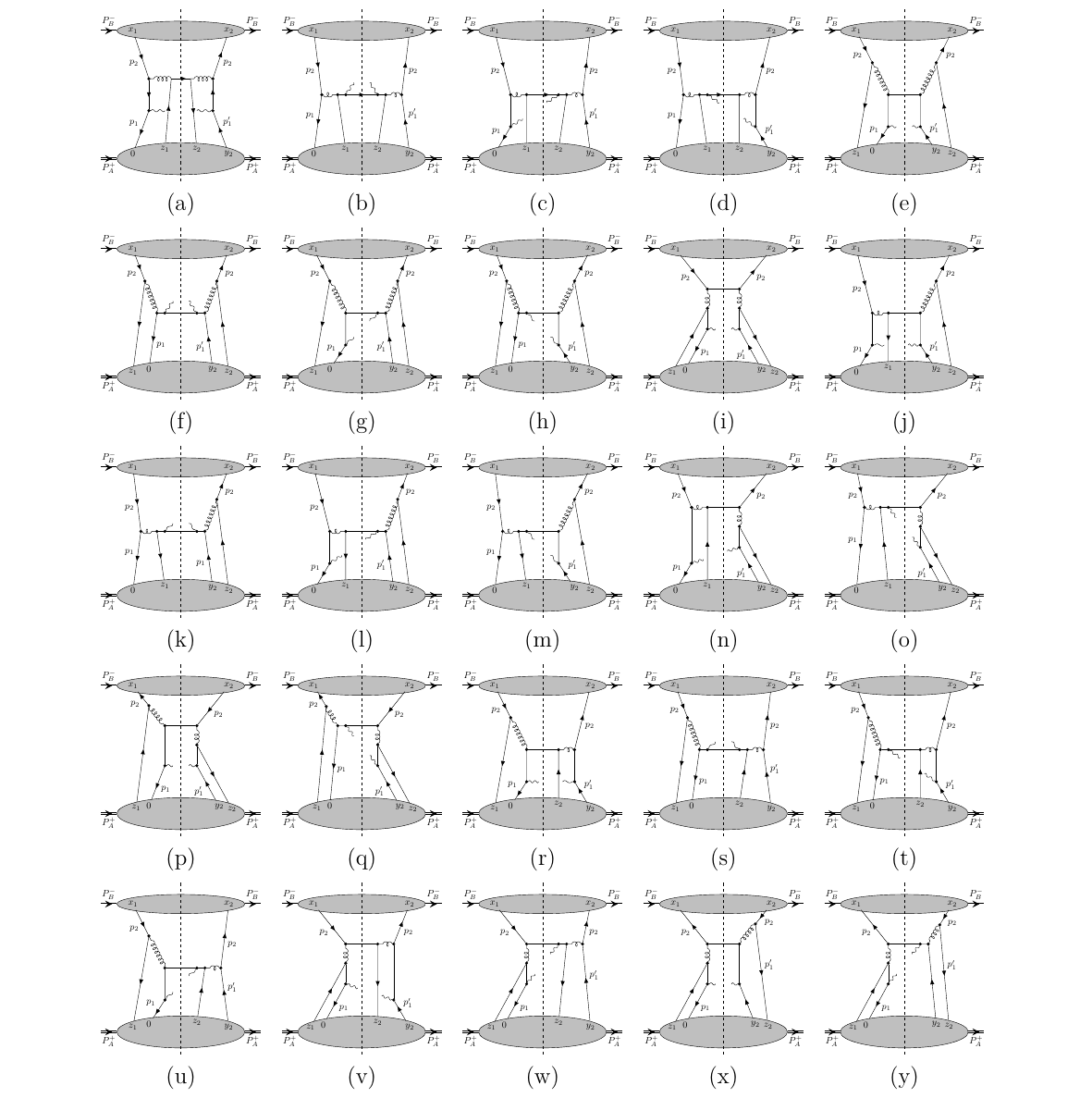}
    \centering
    \caption{Quark (anti-quark) annihilation diagrams at NLO and NLT with soft quark anti-quark scattering. Leading contributions are only contained in (e), (f), (g), and (h).}
    \label{fig:NLONLT-annihilation-soft-Q-channel}
    \label{fig:qqq}
    \label{fig:NLONLT-all-quark-channel}
\end{figure}

The erudite reader would have guessed that there are several configurations with a hard gluon from the proton, a hard quark (anti-quark) from one nucleon of the nucleus, and a soft anti-quark (quark) from another nucleon in the nucleus, along the path of the hard parton from the proton. 
These are listed in Fig.~\ref{fig:NLONLT-Compton-interference-soft-Q-channel}. 
The reader will note that none of these diagrams have the soft scattering completely separated from the hard process. 
As the soft scatterings are on either side of the hard process in the amplitude and complex conjugate, or they have factors of $\ell_\perp$ in the numerator of the expression for the momentum fraction of the soft quark (anti-quark) $x_k$, these produce no length enhancement, and, as a result, none of these diagrams are leading and will be neglected. 

We now discuss the last set of diagrams where all incoming partons are quarks (or anti-quarks). 
These diagrams are collected in Fig.~\ref{fig:NLONLT-all-quark-channel}. 
Of these only diagrams (e), (f), (g), and (h) have the soft scattering separated from the hard process. 
As a result, only these diagrams are leading.
Beyond the soft scattering where the hard quark from the proton is converted into a gluon, the remaining hard part of the diagram is essentially the process of Compton scattering where the gluon is in the direction of the proton. 
As a result, combining the Feynman rules of the four diagrams yields
\begin{align}
\sum_{ \mathrm{\ref{fig:qqq}-efgh} } \abs{ \mathcal{M}_{qqq} }^2
	&= \intnlonlt \nonumber \\
    &\quad \times \frac{ 1024 \pi^6 (\nc^2 - 1) \alphaem^2 \fq^2 \alphas^2 \Rminus }{ 3 Q^2 \nc^3 x_Bp_B^- } \nonumber \\
    &\quad \times \left[ \left[y^2 + (1-y)^2\right]\frac{1}{\abs{\vlp}^2} + \frac{\abs{\vlp}^2 + 4y^2x_Ap_A^+x_Bp_B^-}{[2yx_Ap_A^+x_Bp_B^-]^2}  \right] \nonumber \\
    &\quad \times f_A(x_A, \vppone)\, f_B(x_B, \vpptwo)\, f_A(x_k, \vkp)\, C(p_\alpha, p_\beta)\;.
\label{eq:qqq-final-result}
\end{align}
Similar to the two prior cases considered above, the Feynman rule in Eq.~\eqref{eq:qqq-final-result} is almost identical to the Compton scattering contribution from Eq.~\eqref{eq:gqg-final-result}, where a hard gluon from the proton scatters off a soft gluon from a nucleon in the nucleus prior to the hard process. 

In this section, we have surveyed all possible diagrams at NLO and next-to-leading twist that contribute to Drell-Yan in $p$-$A$ collisions. 
We have focused on \emph{real central cut} diagrams where the radiated recoiling hard gluon or quark line is cut, meaning there is a hard recoiling gluon or quark (anti-quark) in the final state. 
Also in \emph{central cut} diagrams, the soft scattering has an incoming line on one side of the cut and the outgoing line on the other side of the cut. 
This represents the physical process of a hard parton undergoing a single scattering off a soft gluon prior to the hard process.
Diagrams where a hard parton undergoes double scattering off the soft gluon field prior to the hard process are discussed in the subsequent section. 

Of all possible diagrams, we have only retained the most leading contributions in the limit of large dilepton transverse momentum $q_\perp \sim Q$, which contain both a factor of length enhancement (the nuclear radius $R^-$), and the large magnitude of a TMDPDF at $x \rightarrow 0$.
This is only true for diagrams where the soft scattering takes place completely removed from the hard process where a high transverse momentum gluon recoils off the high $q_\perp$ dilepton.

%% file: Sect_NonCentralCut.tex

In the preceding sections, we have considered all diagrams that contribute to Drell-Yan production at next-to-leading order and symmetric (central cut) next-to-leading twist (NLO-NLT). Symmetric next-to-leading twist contributions correspond to diagrams in which there is a single scattering off a soft gluon in the amplitude and a single scattering in the complex conjugate, in each term that contributes to the squared matrix element. 
In this section, we briefly consider diagrams that have asymmetric scattering around the cut line, i.e. both scatterings are in the amplitude (right cut diagrams), or both in the complex conjugate (left cut diagrams).

\begin{figure}[h!]
   \includegraphics[width=0.95\textwidth]{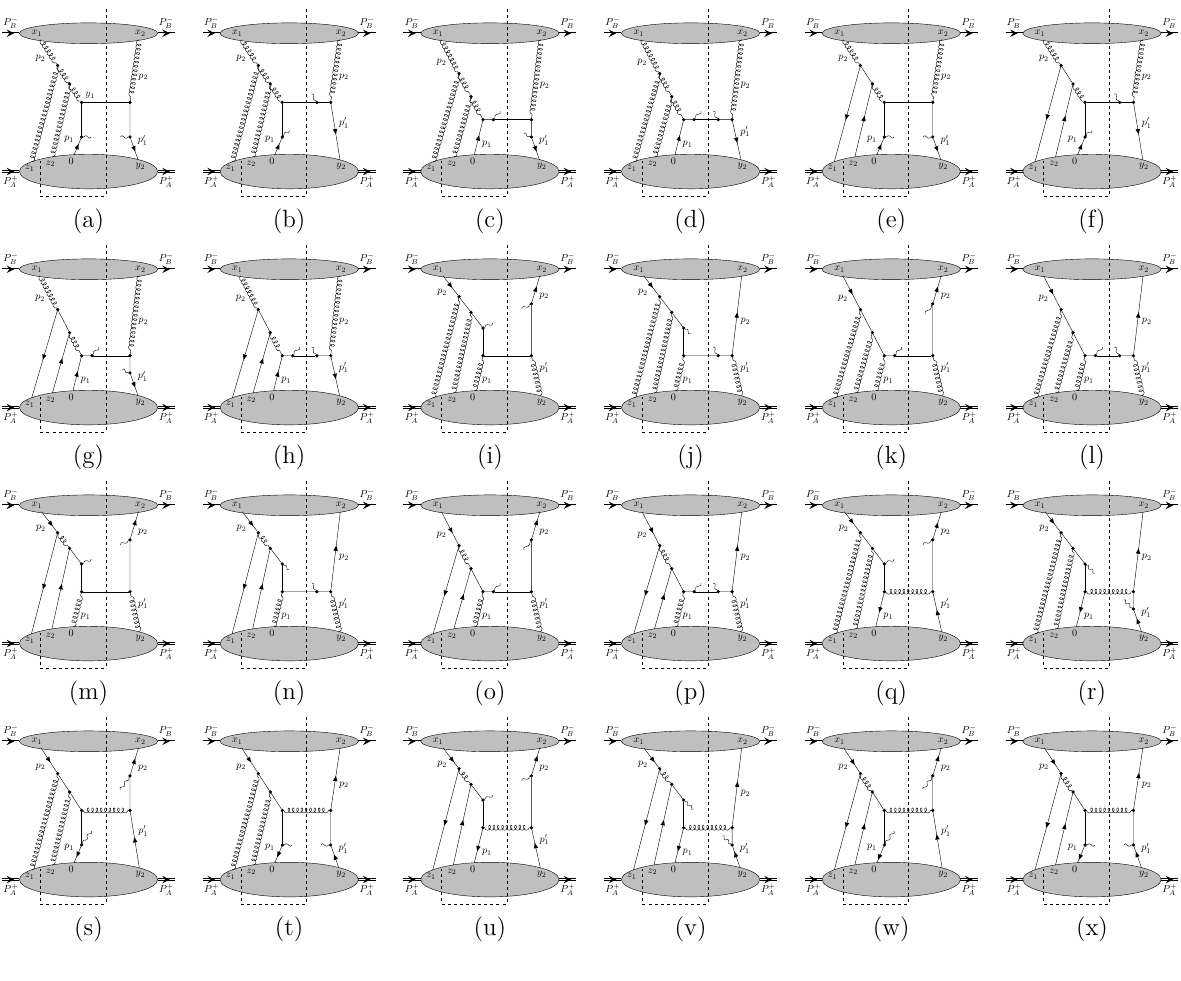}
    \centering
    \caption{Annihilation and Compton diagrams at NLO and NLT with both gluon scatterings taking place in the amplitude. These represent the leading contributions to right cut diagrams. The meandering cut line indicates the presence of a gluon (or quark, anti-quark) parton distribution function in the resulting expression.}
    \label{fig:nonCentral}
\end{figure}

In Fig.~\ref{fig:nonCentral}, we list the leading contributions to annihilation and Compton scattering diagrams that involve double scattering in the amplitude. 
A similar set of diagrams exists with double scattering in the complex conjugate. 
These contributions are leading as the soft scattering is completely removed from the hard process, and as a result, the momentum fraction of the incoming partons  of the soft scattering is given by 
$x = \sfrac{k_\perp^2}{2 p_A^+ p_2^-}$. 
In this limit, there are 24 diagrams listed in Fig.~\ref{fig:nonCentral}. 
These involve both scattering off soft gluons and soft quarks (anti-quarks).

We begin with the simplest case of double scattering in the case of the Compton process where the hard gluon emanates from the proton. 
There are 4 such diagrams that involve the Compton process, with soft gluon scattering, in the $t$-channel [Fig.~\ref{fig:nonCentral}-(a)], $s$-channel [Fig.~\ref{fig:nonCentral}-(d)] and the interferences between $s$ and $t$ channel diagrams [Figs.~\ref{fig:nonCentral}-(b) and (c)]. 
These diagrams should be understood as the asymmetric scattering versions of the  diagrams in Fig.~\ref{fig:NLONLT-Compton-soft-G-t-and-s-channel}-(b), (j), and Fig.~\ref{fig:NLONLT-Compton-soft-G-ts-channel-interference}-(j), and (a), respectively.

In the presence of non-central contributions, such as those shown in Fig.~\ref{fig:nonCentral}, the PDFs inevitably exhibit a momentum shift between the amplitude and its complex conjugate unless we assume $k_1^+ = k_2^+$. 
Following the derivation in Sec.~\ref{Sec:LOLTandNLT}, we assume that the partons extracted from the proton are close to on-shell. In this section, we demonstrate that this assumption not only resolves the issues with contour integration, but also addresses the IR divergence in $k_\perp$.

The hadronic tensor for Fig. \ref{fig:nonCentral}-(a), which represents the process of the virtual photon produced in the $t$-channel of Compton scattering with double gluon scattering in the amplitude, is given by
\begin{align}
W^{\mu\nu} ={}& \frac{e^2}{(2\pi)}\int d^4x_1\, d^4x_2\, d^4y_1\, d^4y_2\, d^4z_1\, d^4z_2
\int \frac{d^4r_1}{(2\pi)^4}\frac{d^4r_2}{(2\pi)^4}\frac{d^4q_1}{(2\pi)^4}\frac{d^4q_2}{(2\pi)^4}\frac{d^4\ell}{(2\pi)^4}\, e^{-iq\cdot y_2} \nonumber \\
&\times \langle P_AP_B|\,\bar\psi(y_2)\,\gamma^\mu\, \frac{-i\slashed{r}_2}{r_2^2-i\epsilon}\,e^{-ir_2\cdot(y_2-x_2)}\,
\gamma^\zeta(-i)g\,t^a A^a_\zeta(x_2)\;\slashed{\ell}\,(2\pi)\delta^+(\ell^2)\,e^{-i\ell\cdot(x_2-y_1)} \nonumber \\
&\times i g\, t^b\gamma^{\sigma_1}\,\frac{i\slashed{r}_1}{r_1^2+i\epsilon}\,e^{-ir_1\cdot y_1}\,\gamma^\nu\,\psi(0)\;
\frac{i d_{\sigma_1\sigma_2}}{q_2^2+i\epsilon}\,e^{-iq_2\cdot(y_1-z_2)}\delta^4(x_1 - z_1) A^c_\alpha(z_2)(g)f^{bdc} \nonumber \\
&\times\big[g^{\sigma_2\rho_1}(-q_2-q_1)^\alpha+g^{\rho_1\alpha}(q_1+k_2)^{\sigma_2}+g^{\alpha\sigma_2}(-k_2+q_2)^{\rho_1}\big]
\frac{i d_{\rho_1\rho_2}}{q_1^2+i\epsilon}\,e^{-iq_1\cdot(z_2-z_1)}(g)f^{dge} \nonumber \\
&\times\big[g^{\rho_2\eta}(-q_1-p_2)^\beta+g^{\eta\beta}(p_2-k_1)^{\rho_2}+g^{\beta\rho_2}(k_1+q_1)^\eta\big]
A^e_\beta(z_1)\,A^g_\eta(x_1)\,|P_AP_B\rangle\;.
\label{eq:12_mid_step1}
    \end{align}
In the above equation, $y_1$ represents the quark gluon vertex to the left of the cut line. 
Carrying out the integrations over all locations, we obtain the usual energy momentum conserving $\delta$-functions. Introducing the incoming momenta and locations to form the correlators and introducing the delta functions similar to the previous section, we can perform the contour integration over the soft momenta $k_1^+$ and $k_2^+$ to obtain the $\theta$-functions that constrain the location of the soft scattering away from the hard vertex at $z^- \rightarrow 0$:
\begin{align}
I_1 &= \int\frac{dk_1^+}{(2\pi)}\frac{dk_2^+}{(2\pi)}\,
\frac{1}{\big((\ell-p_2)^2-i\epsilon\big)\big((\ell-p_2-k_1+k_2)^2+i\epsilon\big)}\,
\frac{e^{-ik_2^+z_2^-}\,e^{ik_1^+z_1^-}}{\big((p_2+k_1-k_2)^2+i\epsilon\big)\big((p_2+k_1)^2+i\epsilon\big)} \nonumber \\
&= -\frac{1}{16\,(p_2^-\ell^+)^2\,(p_2^-)^2}\,\theta(-z_2^-)\,\theta(z_2^- -z_1^-)\,e^{ix_k p_A^+(z_1^--z_2^-)} \nonumber \\
&= -\frac{y^2}{4\,(p_2^-)^2\,\ell_\perp^4}\,\theta(0-z_2^-)\,\theta(z_2^--z_1^-)\,e^{ix_k p_A^+(z_1^--z_2^-)},
    \label{eq:12_mid_step2}
\end{align}
where $x_k = \sfrac{k_\perp^2}{(2p_2^- p_A^+)} $, and we have integrated out the offset in the transverse momentum $\delta k_\perp = {k_1}_\perp - {k_2}_\perp$. 
The trace calculation can now be carried out to obtain a factor times the typical splitting function for gluon to quark anti-quark:
\begin{align}
-g_{\mu\nu}T^{\mu\nu} &\equiv -g_{\mu\nu}\,(2p_2^-)^2\Big(\!-\frac{g_{\perp\rho\sigma}}{2}\Big)\,
\mathrm{Tr}\Big[\frac{\gamma^-}{2}\gamma^\mu(\slashed\ell-\slashed p_2)\gamma^\rho\slashed\ell\gamma^\sigma
(\slashed\ell-\slashed p_2-\slashed k_1+\slashed k_2)\gamma^\nu\Big] \nonumber \\
&\simeq \frac{16(p_2^-)^3}{y}\Big[(1-y)^2\ell_\perp^2+y^2(\ell_\perp-p_{2\perp})^2\Big]
\simeq 16(p_2^-)^4\,\frac{\ell_\perp^2}{y\,x_BP_B^-}\,\big[(1-y)^2+y^2\big].
    \label{eq:12_mid_step3}
\end{align}

Substituting the above simplifications, we obtain a simpler form for the hadronic tensor, where we have decomposed the nuclear state into one where 2 nucleons are affected by the process in the amplitude, yet only one in the complex conjugate:
\begin{align}
W^{\mu\nu} ={}& -\frac{e^2f_q^2g^4}{2(N_C^2-1)}\,C(p_\alpha,p_\beta)
\int dx_A\,p_A^+\,d^2\vec p_{1,\perp}\,dx_B\,p_B^-\,d^2\vec p_{2,\perp}\,d^2\vec k_\perp
\int\frac{dy\,d^2\vec\ell_\perp}{2y\,(2\pi)^3} \nonumber \\
&\times\frac{y^2\,T^{\mu\nu}}{4(p_2^-)^2\,\ell_\perp^4}\;
2\pi\int_{-R^-}^{0}dz^-\int_{0}^{\infty}d\delta z^-\int\frac{d^2\delta z_\perp}{(2\pi)^3}\,
e^{-ik^+\delta z^-+i\vec k_\perp\cdot\delta\vec z_\perp} \nonumber \\
&\times\big\langle p_\alpha\big|A^+\big(0,z^-+\tfrac{\delta z^-}{2},\tfrac{\delta\vec z_\perp}{2}\big)\,
A^+\big(0,z^--\tfrac{\delta z^-}{2},-\tfrac{\delta\vec z_\perp}{2}\big)\big|p_\alpha\big\rangle \nonumber \\
&\times(2\pi)^4\,\delta\big(p_1^+-q^+-\ell^+\big)\,\delta\big(p_2^--q^--\ell^-\big)\,
\delta^{(2)}\big(\vec p_{1,\perp}+\vec p_{2,\perp}-\vec q_\perp-\vec\ell_\perp\big) \nonumber \\
&\times f_A(x_A,\vec p_{1,\perp})\,\frac{G_B(x_B,\vec p_{2,\perp})}{p_2^-}\;,
\end{align}
with $k^+=x_kp_A^+=k_\perp^2/(2p_2^-)$, $p_1^+=x_Ap_A^+$, $p_2^-=x_Bp_B^-$ and
$\ell^+=\ell_\perp^2/(2yp_2^-)$. Because both soft scatterings are in the amplitude, the
soft gluon gives back the momentum it brings in: $k$ enters only through $x_k$, and the
momentum-conserving $\delta$-functions contain only $p_1$, $p_2$, and $\ell$.

The gluon matrix element in the above equation should be understood to always contain a sum over all states within it:
\begin{align}
    &\big\langle p_\alpha\big|A^+\big(z^-\!\!+\tfrac{\delta z^-}{2},\tfrac{\delta\vec z_\perp}{2}\big)\,
A^+\big(z^-\!\!-\tfrac{\delta z^-}{2},\tfrac{-\delta\vec z_\perp}{2}\big)\big|p_\alpha\big\rangle \nonumber \\
&=  \sum_X
\big\langle p_\alpha\big|A^+\big(z^-\!\!+\tfrac{\delta z^-}{2},\tfrac{\delta\vec z_\perp}{2}\big)\,
\big| X \big\rangle \big\langle X \big|
A^+\big(z^-\!\!-\tfrac{\delta z^-}{2},\tfrac{-\delta\vec z_\perp}{2}\big)\big|p_\alpha\big\rangle\;.
\end{align}
This is indicated in the diagrams with the meandering cut line~\cite{Jeon:1994if} passing between the $z_1 = z + \delta z/2$ and $z_2 = z - \delta z/2$ points. The reader will note that the $\theta$-functions are somewhat different than for a central cut diagram. The presence of the added constraint $\theta (z_2^- - z_1^-) \rightarrow \theta(\delta z^- )$ restricts the off set to only the positive values. We once again assume translation invariance and set $\int_0^{\infty} d \delta z^- = \frac{1}{2} \int_{-\infty}^{\infty} d \delta z^-$.

Multiplying and dividing the soft gluon matrix element by $k^+=k_\perp^2/(2p_2^-)$, turns it into the gluon TMDPDF, times a factor: 
\begin{align}
&2\pi\int_{-R^-}^{0}dz^- \frac{1}{2} \int_{-\infty}^\infty d\delta z^-\int\frac{d^2\delta z_\perp}{(2\pi)^3}\,
e^{-ik^+\delta z^-+i\vec k_\perp\cdot\delta\vec z_\perp}\,\langle p_\alpha|A^+A^+|p_\alpha\rangle \nonumber \\
&\qquad\simeq \pi R^-\,\frac{k^+}{k_\perp^2}\,G_A(x_k,\vec k_\perp)=\frac{\pi R^-}{2 p_2^-}\,G_A(x_k,\vec k_\perp)\;.
\end{align}
The factors of $\pi R^- / (2 p_2^-)$ above can be combined with the remaining factors that constitute the gluon to quark anti-quark splitting function, the length enhancement, and power suppression. These terms and the overall color-spin-charge factor can be simplified as
\begin{gather}
\frac{1}{2y}\cdot\frac{4y\,p_2^-}{\ell_\perp^2}\big[(1-y)^2+y^2\big]\cdot\frac{\pi R^-}{2 p_2^-}\cdot\frac{1}{p_2^-}\cdot\frac{(2\pi)^4}{(2\pi)^3}
=(2\pi)^2\,\frac{R^-}{2x_B p_B^-}\,\frac{(1-y)^2+y^2}{\ell_\perp^2}\;, \nonumber \\
\frac{4}{3Q^2}\cdot\frac{e^4f_q^2g^4}{2(N_C^2-1)}\,(2\pi)^2=\frac{2048\,\pi^6\alpha_{EM}^2f_q^2\alpha_S^2}{3Q^2(N_C^2-1)}\;.
\end{gather}
Combining all these terms and taking the inner product of the leptonic and hadronic tensors, we obtain the matrix element for the diagram in Fig.~\ref{fig:nonCentral}-(a) as $|\mathcal M_{12-a}|^2=-\frac{4e^2}{3Q^2}\,g_{\mu\nu}W^{\mu\nu}$:
\begin{align}
\abs{ \mathcal{M}_{\mathrm{\ref{fig:nonCentral}-a }} }^2 
   	&= -\int d x_A \, d^2 \vppone \,
	d x_B \, d^2 \vpptwo \,
	d^2 \vkp \, d y
	\ \delta \left( x_A - \frac{q^+}{p_A^+} - \frac{1}{2yp_A^+ x_Bp_B^-}\abs{\vlp}^2  \right) \nonumber \\
	&\quad \times \delta \left( x_B(1-y) - \frac{q^-}{p_B^-} \right) \delta^{(2)} ( \vppone + \vpptwo  - \vqp - \vlp ) \nonumber \\
    &\quad \times \frac{ 1024 \pi^6 \alphaem^2 \fq^2 \alphas^2 \Rminus }{ 3 Q^2 (\nc^2 - 1) x_Bp_B^- \abs{\vlp}^2 } [(1-y)^2 + y^2]\nonumber \\
    &\quad \times f_A(x_A, \vppone)\, G_B(x_B, \vpptwo)\, G_A(x_{k}, \vkp)\, C(p_\alpha, p_\beta)\;. 
\end{align}

The above equation should be compared with Eq.~\eqref{eq:M6-b-final-result}, which corresponds to the diagram in Fig.~\ref{fig:NLONLT-Compton-soft-G-t-and-s-channel}-(b). 
The equation above differs from Eq.~\eqref{eq:M6-b-final-result} in 4 ways: the overall negative sign, the lack of $k_\perp$ in the transverse momentum $\delta$-function, the corresponding lack of an $x_k$ factor in the positive light-cone $\delta$-function, and the overall factor of $1/2$. 
The reader will recall that we have only considered the right cut diagrams and there is a corresponding left cut diagram which has the same Feynman rule. The sum of both left and right cut diagrams will have the same overall numerical factor as in Eq.~\eqref{eq:M6-b-final-result}. The lack of $k_\perp$ in either $\delta$-function indicates that these diagrams contribute at $k_\perp = 0$, where the contribution is negative. These contributions maintain unitarity, reducing the strength of the distribution at $k_\perp=0$, while terms such as Eq.~\eqref{eq:M6-b-final-result} increase the strength at $|\vec{k}_\perp| > 0$.

Following similar techniques, the diagrams which include the interference between photon production in the $s$ and $t$ channel with double scattering in the amplitude, shown in Fig.~\ref{fig:nonCentral}-(b) and (c), can be expressed as
\begin{align}
\abs{ \mathcal{M}_{\mathrm{\ref{fig:nonCentral}-b }} }^2 = \abs{ \mathcal{M}_{\mathrm{\ref{fig:nonCentral}-c }} }^2 
   	&= -\int d x_A \, d^2 \vppone \,
	d x_B \, d^2 \vpptwo \,
	d^2 \vkp \, d y
	\ \delta \left( x_A - \frac{q^+}{p_A^+} - \frac{1}{2yp_A^+ x_Bp_B^-}\abs{\ell_\perp}^2 \right) \nonumber \\
	&\quad \times \delta \left( x_B(1-y) - \frac{q^-}{p_B^-} \right) \delta^{(2)} ( \vppone + \vpptwo  - \vqp - \vlp ) \nonumber \\
    &\quad \times \frac{ 512 \pi^6 \alphaem^2 \fq^2 \alphas^2 \Rminus }{ 3 Q^2 (\nc^2 - 1) x_Ap_A^+ (x_Bp_B^-)^2  } \nonumber \\
    &\quad \times f_A(x_A, \vppone)\, G_B(x_B, \vpptwo)\, G_A(x_{k}, \vkp)\, C(p_\alpha, p_\beta)\;. 
\end{align}
The above expression should be considered as the unitarity correction to the diagrams in Fig.~\ref{fig:NLONLT-Compton-soft-G-ts-channel-interference}-(j) and (a). Similar to the case of the diagram in Fig.~\ref{fig:nonCentral}-(a), these diagrams also have counterparts with double scattering in the complex conjugate. 

The last contribution that completes the square will be the diagram in Fig.~\ref{fig:nonCentral}-(d), which includes the virtual photon produced in the $s$-channel.
The Feynman rule for this diagram can be expressed as
\begin{align}
\abs{ \mathcal{M}_{\mathrm{\ref{fig:nonCentral}-d }} }^2 
   	&= -\int d x_A \, d^2 \vppone \,
	d x_B \, d^2 \vpptwo \,
	d^2 \vkp \, d y
	\ \delta \left( x_A - \frac{q^+}{p_A^+} - \frac{1}{2yp_A^+ x_Bp_B^-}\abs{\vlp}^2  \right) \nonumber \\
	&\quad \times \delta \left( x_B(1-y) - \frac{q^-}{p_B^-} \right) \delta^{(2)} ( \vppone + \vpptwo  - \vqp - \vlp ) \nonumber \\
    &\quad \times \frac{ 256 \pi^6 \alphaem^2 \fq^2 \alphas^2 \Rminus }{ 3 Q^2 (\nc^2 - 1)} 
    \frac{\abs{\vlp}^2}{y^2 (x_Ap_A^+)^2 (x_Bp_B^-)^3} \nonumber \\
    &\quad \times f_A(x_A, \vppone)\, G_B(x_B, \vpptwo)\, G_A(x_{k}, \vkp)\, C(p_\alpha, p_\beta)\;. 
\end{align}
The above diagram, along with the corresponding diagram with double scattering in the complex conjugate, provides the unitarity correction to the diagram in Fig.~\ref{fig:NLONLT-Compton-soft-G-t-and-s-channel}-(j). 

Each of the remaining diagrams in Fig.~\ref{fig:nonCentral}, provides a unitarity correction to the 24 dominant central cut diagrams considered in Sec.~\ref{Sec:NLO_NLT_diagram_discussion}. These right cut diagrams, in concert with the corresponding left cut diagrams, provide the appropriate unitarity correction. In the subsequent section, we will carry out numerical calculations using the results in this and all preceding sections. In this first attempt to carry out the higher twist correction to high transverse momentum Drell-Yan production in $p$-$A$ collisions, unitarity in transverse momentum will be included with the use of normalized Gaussian distributions [Eq.~\eqref{eq:simpleTMD}], as has been argued for the case of deep-inelastic scattering in a large nucleus~\cite{Majumder:2007hx,Majumder:2009ge}.

%% file: Sect_Numerical.tex

In the preceding sections, we have evaluated the leading contributions to Drell-Yan dilepton production at high transverse momentum $q_\perp \sim Q$ (the dilepton mass), in both $p$-$p$ and $p$-$A$ collisions. Calculations have been carried out at leading order and next-to-leading order for the case of $p$-$p$, and up to next-to-leading order and next-to-leading twist for $p$-$A$ collisions. For the case of next-to-leading twist, only the leading contributions in the high energy limit have been retained. These explicitly involve the cases where the forward momentum fraction of the scattering parton 
$x = \sfrac{k_\perp^2}{2p_2^- p_A^+} \rightarrow 0$ ($k_\perp$ is the transverse momentum of the scattering parton, $p_2^-$ is the light cone momentum of the hard parton from the proton, and $p_A^+$ is the average light-cone momentum of a nucleon in a nucleus). 

The small $x$ $(= \sfrac{k_\perp^2}{2p_2^- p_A^+} \rightarrow 0)$ leading to large PDFs, is an assumption that holds typically at the highest energies. As a result, in this paper, we will restrict numerical computations to the highest energy $p$-$A$ collisions where the transverse momentum dependent spectrum has been measured. These were recently measured by the PHENIX collaboration at $\sqrt{s_{\rm NN}} = 200$~GeV, and presented in Refs.~\cite{PHENIX:2018dwt,Leung:2018tql} (while Drell-Yan pairs have been measured at the LHC, the $q_\perp$ differential spectrum has not yet been presented or published). As such, we will only present comparisons to the recent PHENIX data. Calculations for the data at lower energies will be presented elsewhere. 

\subsection{The $q_\perp$ spectrum in $p$-$p$ collisions}

We start by computing the baseline transverse momentum spectrum of Drell-Yan pairs in $p$-$p$ collisions. In the interest of readability, we repeat the discussion around Eq.~\eqref{CSS-qT}. The Collins-Soper-Sterman formula for the differential spectrum of Drell-Yan pairs as a function of invariant mass $Q^2$, rapidity $Y$, and transverse momentum $q_\perp$ is broken up into two parts: a part that dominates at low $q_\perp \ll Q$, and a hard part that dominates at $q_\perp \sim Q$ (the invariant mass of the dilepton pair)
\begin{align}
\frac{\mathrm{d}^3\sigma}{\mathrm{d}Q^2\,\mathrm{d} Y\,\mathrm{d}q_\bot^2}
&=
\frac{4\pi^2\alpha_{EM}^2}{3 N_C Q^2 s}  \int \frac{\mathrm{d} b_\perp b_\perp}{2\pi} \,
 J_0 (b_\perp q_\perp) \sum_{j,a} e_j^2 
\,f_{a/A}(x_A, b_\perp, \mu, \zeta_A)
\,f_{\Bar{a}/B}(x_B, b_\perp, \mu, \zeta_B)
\nonumber\\
& +
\frac{4\pi^2\alpha_{EM}^2}{3 N_C Q^2 s}
\mathcal{Y}(q_\perp,Q,x_A,x_B)\;. \label{eq:CSS-qT-2}
\end{align}
In the above equation,  $b_\perp$ is the magnitude of the impact parameter, conjugate to the transverse momentum $q_\perp$. 
$J_0$ is the zeroth order Bessel function of the first kind. 
The first line of the equation above represents the contributions at $q_\perp \ll Q$, while the second line represents the contributions at $q_\perp \sim Q$.  
The factors $f_{(a,\bar{a})/(A,B)}  $
represent the evolved transverse momentum dependent parton distribution functions (TMDPDFs) in impact parameter form, with the renormalization and rapidity scales $\mu$ and $\zeta_{A,B}$ respectively.

The first line of Eq.~\eqref{eq:CSS-qT-2}, which deals with the low-$q_\perp\,(\ll Q)$  portion of the Drell-Yan transverse momentum spectrum, has been extensively discussed in Refs.~\cite{Alrashed:2021csd,Echevarria:2020hpy}. We follow these authors and set $\mu = \sqrt{\zeta_A} = \sqrt{\zeta_B} = Q$, and define the TMDPDF as
\begin{equation}
    f_{q/X} (x,b_\perp, Q) = 
    [ C_{ q\leftarrow i } \otimes f_{i/X} ] (x, \mu_{b_*}) e^{ - S_{\rm pert} - S_{\rm NP}}\;. 
    \label{eq:TMDPDF-low-qT-evolved}
\end{equation}
In the above equation, the $\otimes$ represents convolution of the collinear PDF ($f_{i/X}$) with the Wilson coefficient functions $C_{q \leftarrow i}$. The TMD scale is $\mu_{b_*} = 2 e^{-\gamma_E} / b_*$, with $\gamma_E$ the Euler constant. 
The modified impact parameter $b_*$ is formulated to yield a maximum value of $b_{\rm max} = 1.5$~GeV$^{-1}$
\begin{equation}
    b_* = \frac{b_\perp}{ \sqrt{ 1 + b_\perp^2/b_{\rm max}^2}}\;.
\end{equation}
The non-perturbative Sudakov form factor in Eq.~\eqref{eq:TMDPDF-low-qT-evolved}, is given as
\begin{equation}
    S_{\mathrm{NP}}(b,Q)
=
g_2(b)\ln\left(\frac{\sqrt{Q}}{\sqrt{Q_0}}\right)
+
g_q b^2 ,
\end{equation}
where $g_2(b) = g_2 \ln(b_\perp/b_*) $ parametrizes the large-$b_\perp$ behavior of the non-perturbative form factor. The coefficients are taken from Ref.~\cite{Echevarria:2020hpy}, with $g_2 = 0.84$, $g_q = 0.106$~GeV$^2$. 
In this effort, we have made a minor change of setting $Q_0 = 3$~GeV, which is somewhat larger than the value used in Ref.~\cite{Echevarria:2020hpy}. 
This seems to produce a better fit to the specific set of Drell-Yan data we consider. 
One expects that $g_q \simeq \sfrac{|k_\perp|^2}{4} = \sfrac{\sigma}{4}$; this implies $\sigma \simeq 0.4$~GeV$^2$ [See Eq.~\eqref{eq:simpleTMD}]. This condition connects the transverse momentum width at $q_\perp \ll Q$ to the width at large $q_\perp \sim Q$. 
The expressions for the perturbative Sudakov form factor $S_{\rm pert}$ are taken from Ref.~\cite{Kodaira:1981nh,Ellis:1983fg}.

\begin{figure}[!htb]
    \centering
    \includegraphics[width=0.75\linewidth]{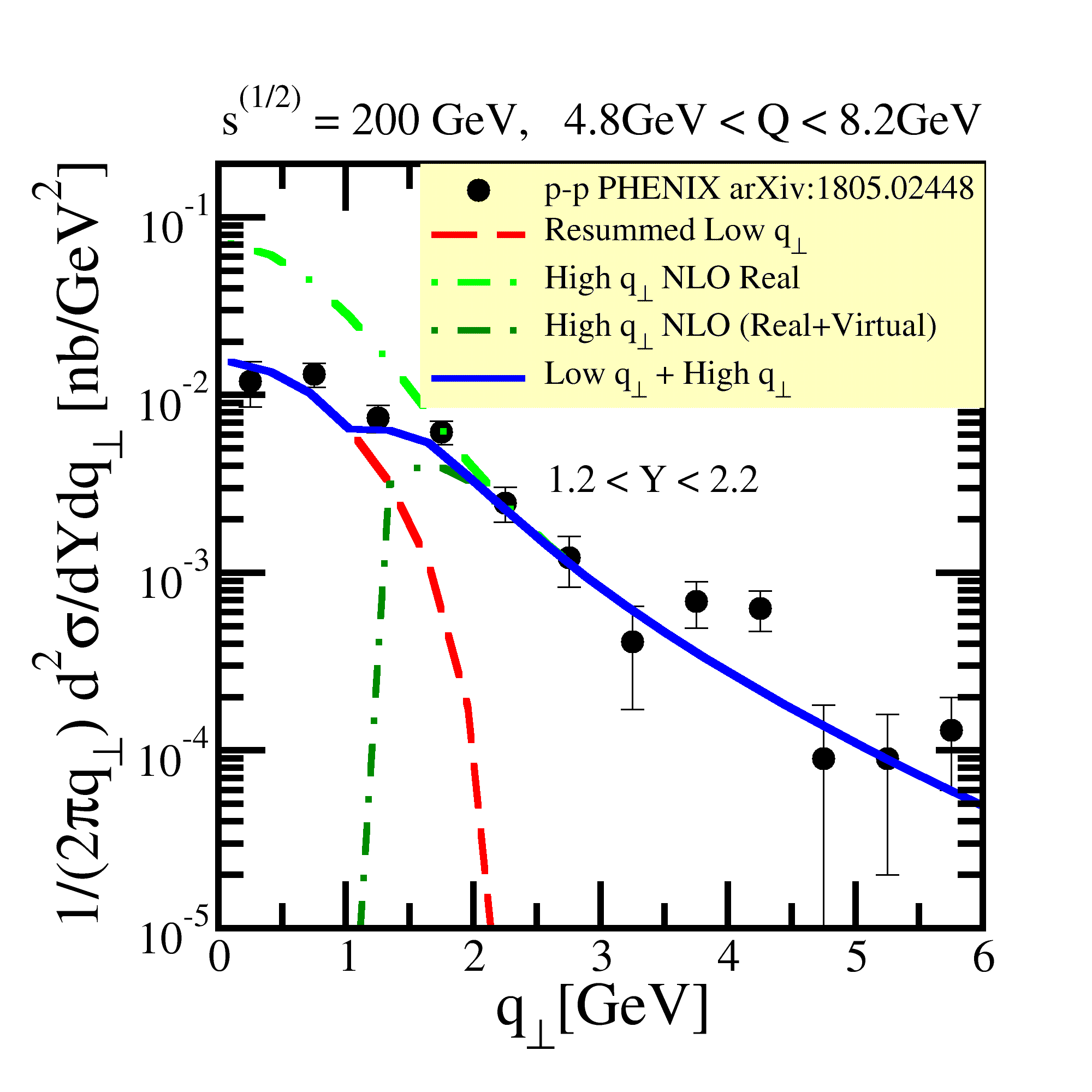}
    \caption{The transverse momentum ($q_\perp$) and rapidity ($Y$) dependent differential cross section for the production of Drell-Yan dilepton pairs with a mass $Q$ between 4.8 and 8.2~GeV (i.e.~between the $J/\Psi$ and the $\Upsilon$ resonances) in $p$-$p$ collisions. Experimental data were measured by the PHENIX collaboration and presented in Ref.~\cite{PHENIX:2018dwt}. The red dashed line represents the low $q_\perp \ll Q$ contributions and includes resummed LO calculations taken from Refs.~\cite{Alrashed:2021csd,Echevarria:2020hpy}, with $Q_0=3$~GeV and all other parameters the same (see text for details). The light green dot-dashed line represents the real part of the high $q_\perp \sim Q$ contribution, calculated using the NLO spectrum from Eqs.~(\ref{eq:NLO_Compton_final}, \ref{eq:NLO_annihilation}). The dark green dot-dashed line includes both real and virtual NLO corrections using Eq.~\eqref{eq:NLO_virtual}. The solid blue line represents the full Collins-Soper-Sterman spectrum, which includes both the low-$q_\perp$ and high-$q_\perp$ contributions in their positive regions, as indicated by Eq.~\eqref{eq:positive_sum_match}.
    }
    \label{fig:pp-qT-spectra}
\end{figure}

The resulting $q_\perp$ spectra for $q_\perp \ll Q$ is plotted as the red dashed line in Fig.~\ref{fig:pp-qT-spectra}. The form in Eq.~\eqref{eq:TMDPDF-low-qT-evolved} is valid in the region of $q_\perp \ll Q$. The authors of Ref.~\cite{Alrashed:2021csd} institute the requirement that Eq.~\eqref{eq:CSS-qT-2} is valid up to $q_\perp \leq Q/3 $. The differential cross section in Fig.~\ref{fig:pp-qT-spectra} is integrated over the invariant mass of the dilepton pair from $4.8 \leq Q \leq 8.2$~GeV. Assuming the dominant contribution at the lowest $Q$, we obtain the upper limit of reliability of the low-$q_\perp$ expression to be $q_\perp \lesssim 1.6 $~GeV.

The main goal of this paper is to identify the largest contributions at next-to-leading order and next-to-leading twist to the $q_\perp$ distributions of dileptons in $p$--$A$ collisions, specifically at large $q_\perp \sim Q$. This corresponds to the term indicated as $\mathcal{Y}$ in Eq.~\eqref{eq:CSS-qT-2} above. In the case of $p$-$p$ collisions, next-to-leading twist terms are suppressed, and the leading contribution at large $q_\perp \sim Q$ is given by the next-to-leading order terms. These are represented by the light green dot-dashed lines in Fig.~\ref{fig:pp-qT-spectra}. We are not the first to consider both the resummed low-$q_\perp$ and fixed order high-$q_\perp$ terms side by side. This has been extensively discussed in Ref.~\cite{Bacchetta:2019tcu}. The lower energy fixed target experimental data~\cite{NA10:1987azm,Alde:1990im,NuSea:1999egr} at high-$q_\perp$ has posed a challenge to the fixed order expansion. However, the fixed order expansion was found to work quite well for the higher energy data from PHENIX~\cite{PHENIX:2018dwt}. Since our primary goal is to understand the behavior of Drell-Yan production at high-$q_\perp$ in $p$-$A$ collisions, we will simply focus on the data from PHENIX~\cite{PHENIX:2018dwt} in this effort. Comparisons to the lower energy data will be carried out in a future effort.

The real part of the NLO contribution is described in Sec.~\ref{Sec:NLO_LT}. It involves two sets of contributions from Compton scattering [Eq.~\eqref{eq:NLO_Compton_final}] and quark anti-quark annihilation~[Eq.~\eqref{eq:NLO_annihilation}]. These terms, which constitute the second line of Eq.~\eqref{eq:CSS-qT-2}, dominate over the leading order resummed contribution in the first line of the equation. This is especially true at large $q_\perp \sim Q$, where the resummed LO contribution falls off much faster than the NLO contribution, which has a hard power law tail.  

While the domination of the NLO contribution at large $q_\perp$ is expected, the light green dot-dashed line seems to dominate over the low-$q_\perp$ resummed LO contribution even at lower values of $q_\perp$. This is because the virtual correction has not been added in this term. An examination of these real contributions indicates that both have a factor of $1/\ell_\perp^2$. Thus, in the limit of $q_\perp \rightarrow 0$, these become large contributions, even larger than the low-$q_\perp$ contribution (see the light green dot-dashed line in Fig.~\ref{fig:pp-qT-spectra}). The reason this term is not visually divergent in the limit of $q_\perp \rightarrow 0 $ (i.e. does not become infinite at $q_\perp \rightarrow 0$), is due to the presence of $p_{1,\perp}$ and $p_{2,\perp}$ terms, that regulate this divergence. In fact, in the limit of $p_{1,\perp} \simeq p_{2,\perp} \simeq 0$, the real parts would indeed diverge in the limit of $q_\perp \rightarrow 0$. As a result, simply adding the low-$q_\perp$ contribution with the real parts of the NLO Compton and annihilation terms will not yield a realistic result.

\begin{figure}[h!]
    \includegraphics[width=0.95\textwidth]{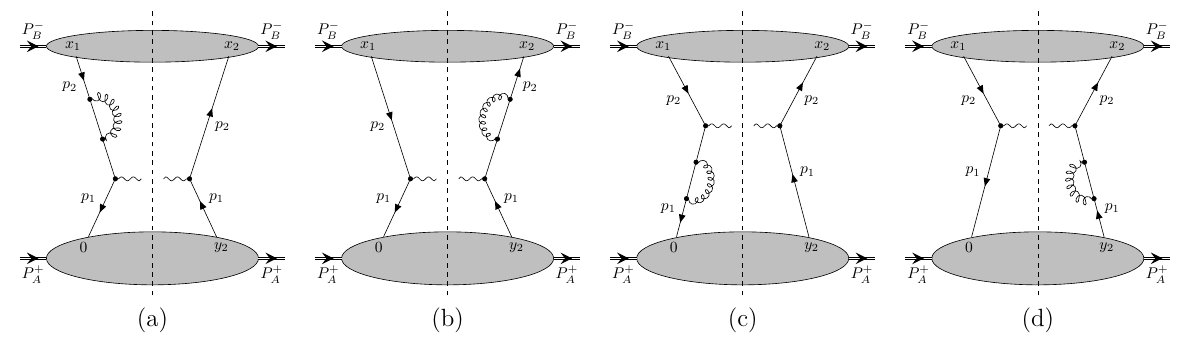}
    \centering
    \caption{Diagrams that contribute to the imaginary part of the Drell-Yan cross section at NLO. }
    \label{fig:NLO_virtual}
\end{figure}

In order to transition from the LO resummed (low-$q_\perp$) contribution to the NLO term (high-$q_\perp$), one needs a matching prescription where one gradually transitions from the limit of $q_\perp \ll Q$ to the case of $q_\perp \sim Q$. 
One could simply include the virtual correction at NLO (from the diagrams in Fig.~\ref{fig:NLO_virtual}), and then add the two terms. 
However, some portion of the virtual correction is already included in the LO resummed contribution. 
Also, whatever matching prescription we use must extend to the case of next-to-leading twist in a straightforward manner. 
Since the virtual correction at next-to-leading twist is rather involved and not evaluated in this effort, it is not clear if this will lead to a sensible prescription, or if additional parameters will be required for matching. 

Motivated by the prescription in Ref.~\cite{Field:1989uq}, we integrate the real part of the NLO contribution over all $q_\perp$. We factorize the TMDPDFs as in Eq.~\eqref{eq:simpleTMD}, imparting a width of $\sigma = 0.4$~GeV$^2$, consistent with the choice at $q_\perp \ll Q$. Dropping all terms of $\vp_{1,\bot}$  and $\vp_{2,\perp}$ from the hard part of the matrix element and isolating the transverse momentum portions of the TMDPDFs, we obtain the sum of Eqs.~\eqref{eq:NLO_Compton_final} and \eqref{eq:NLO_annihilation} as (the average over rapidity $Y$ is implied)
\begin{align}
    f^{NLO}_{\rm Real} (\vq_\perp) &=  \int  dx_A d x_B dy d^2 p_{1,\perp} d^2 p_{2,\perp} d^2 \ell_\perp 
    \frac{\delta^2 ( \vp_{1,\perp} + \vp_{2,\perp} - \vq_\perp - \vec{\ell}_\perp )  
    h^{NLO}(y,\ell_\perp,x_A, x_B) }{ \ell_\perp^2 } \nonumber \\
    & \times \frac{ e^{ - \frac{ p_{1,\perp}^2  }{ \sigma } } }{\pi \sigma } 
    \frac{ e^{ - \frac{  p_{2,\perp}^2  }{ \sigma } } }{\pi \sigma }\;.
\end{align}
In the above expression, all other factors of $x_A$, $x_B$, $y$, $\ell_\perp$, and $q_\perp$ are contained in the  term $h^{NLO}$. This includes all $\delta$-functions other than the transverse momentum $\delta$-function, all numerical factors including coupling, color, and overall factors of $Q^2$, the portion in square brackets in Eqs.~\eqref{eq:NLO_Compton_final} and \eqref{eq:NLO_annihilation}, and the collinear PDFs whose transverse momentum parts have been factored out and included separately as Gaussian factors. An overall factor of $\sfrac{1}{\ell_\perp^2}$ has been factored out and included separately, in order to clearly indicate the source of the collinear divergence. 
The collinear parts of the PDF are also included in $h^{NLO}$ and are evaluated using the CT-14 NLO PDFs~\cite{Dulat:2015mca}.

Changing integration variables to $ \vp_\perp = \vp_{1,\perp} + \vp_{2,\perp}$ and $\delta \vp_\perp = \vp_{1,\perp} - \vp_{2,\perp}$, then integrating out $\delta \vp_\perp$,
lets us carry out the $d^2 \ell_\perp$ integration using the $\delta$-function. Further shifting $\vp_\perp \rightarrow \vp_\perp + \vq_\perp$ yields, 
\begin{align}
    f^{NLO}_{\rm Real} (\vq_\perp)&=  \frac{ e^{ - \frac{ q_{\perp}^2 }{ 2\sigma } } }{ 2 \pi \sigma }
    \int \frac{d p_\perp }{p_\perp}dx_A d x_B dy e^{ - \frac{ p_{\perp}^2 }{ 2\sigma } } 2\pi 
    h^{NLO}( y, p_\perp, x_A, x_B ) I_0 \left( \frac{ p_\perp q_\perp }{\sigma } \right)\;,  
\label{eq:NLO-pT-integrated}
\end{align}
where $I_0$ is the zeroth modified Bessel function of the first kind. 
The above transformations make the infra-red divergence manifest.
We include the virtual correction, using the standard unitarity argument that 
\begin{align}
    f^{NLO}_{\rm Virtual}(\vq_\perp) &= - \frac{ e^{ - \frac{ q_{\perp}^2 }{ 2\sigma } } }{ 2 \pi \sigma }
    \int d^2 q_\perp
    f^{NLO}_{\rm Real} (\vq_\perp)\;.  \label{eq:NLO_virtual}
\end{align}
The form of the virtual term above implies that $\int d^2 q_\perp f^{NLO}_{\rm Real} (\vq_\perp) + f^{NLO}_{\rm Virtual} (\vq_\perp) = 0$. Including the above virtual correction yields the ``dark" green dot-dashed line in Fig.~\ref{fig:pp-qT-spectra}. The dark green dot-dashed line should be understood as the sum $ \sfrac{d^2 \sigma}{d^2 q_\perp} = d\sigma_{\rm Real} + d \sigma_{\rm Virtual}$, where each cross section is obtained from the corresponding squared matrix element ($f_{\rm Real}$  and $f_{\rm Virtual}$) using Eq.~\eqref{eq:cross_section_from_matrix_element}.

We take the simplest matching prescription of just adding the terms from the LO resummed and the NLO contribution when they are positive:  
\begin{align}
    d \sigma_{\rm total} &= \theta(d\sigma_{\rm q_\perp \ll Q} ) d\sigma_{\rm q_\perp \ll Q} 
    + \theta(d\sigma_{\rm q_\perp \sim Q} ) d\sigma_{\rm q_\perp \sim \rm Q}.
    \label{eq:positive_sum_match}
\end{align}
This yields the solid blue line in Fig.~\ref{fig:pp-qT-spectra}, which provides a very good description of the experimental data for the Drell-Yan $q_\perp$ differential cross section in $p$-$p$ collisions.
However, the transition region from the low-$q_\perp$ to the high-$q_\perp$ region (between 1 and 2 GeV) demonstrates a shift in the slope. 
Our results in this section should be compared with those in Ref.~\cite{Bacchetta:2019tcu}, who have carried out a far more exhaustive comparison of the low-$q_\perp$ and high-$q_\perp$ portions at NLO and even NNLO. 
In the subsequent subsection, we will carry out a similar prescription for the case of next-to-leading order and next-to-leading twist for the case of $p$-$A$ collisions.

\subsection{The $q_\perp$ spectrum and ratio in $p$-$A$ collisions}

\begin{figure}
    \centering
    \includegraphics[width=0.50\linewidth]{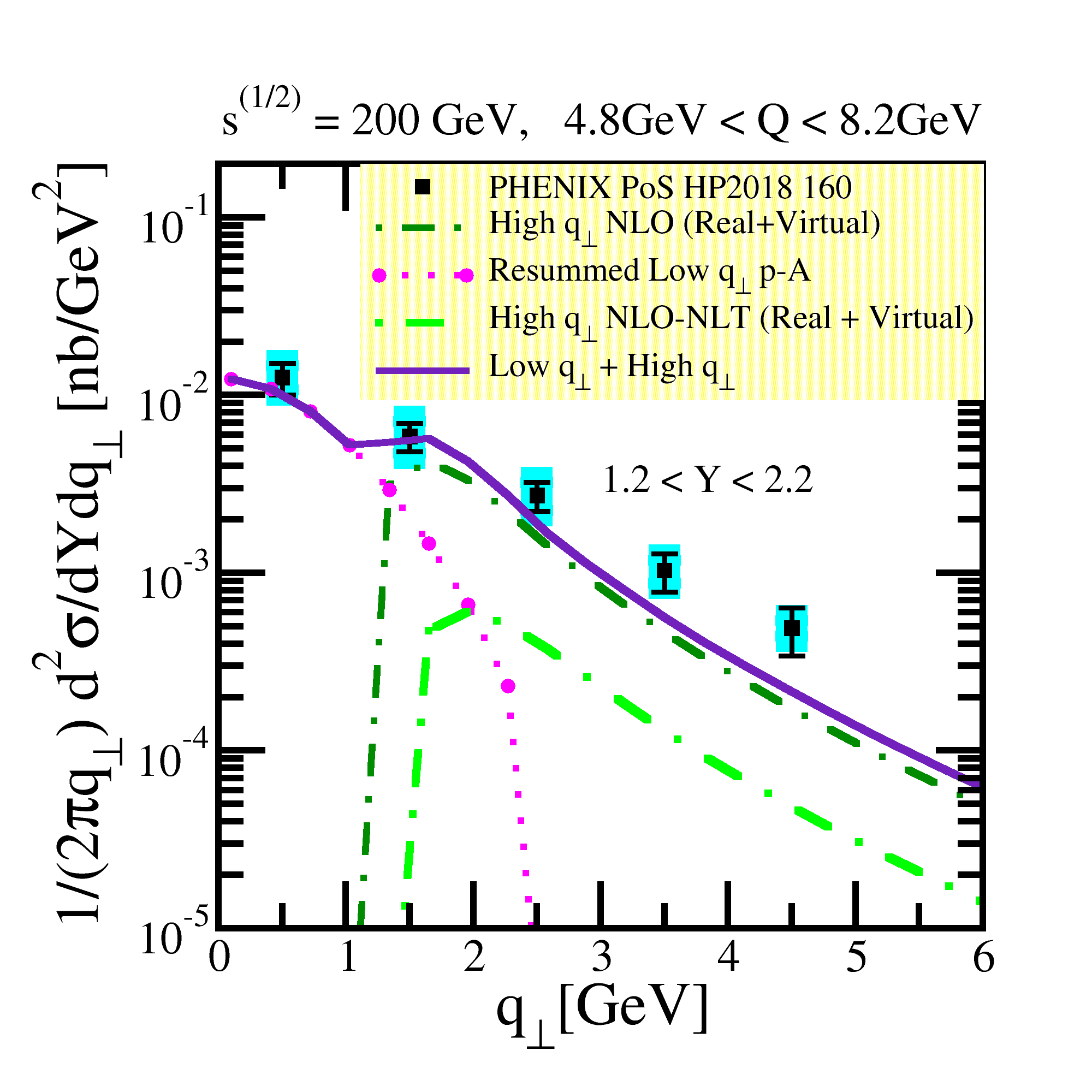}
    \hspace{-0.75cm}
    \includegraphics[width=0.50\linewidth]{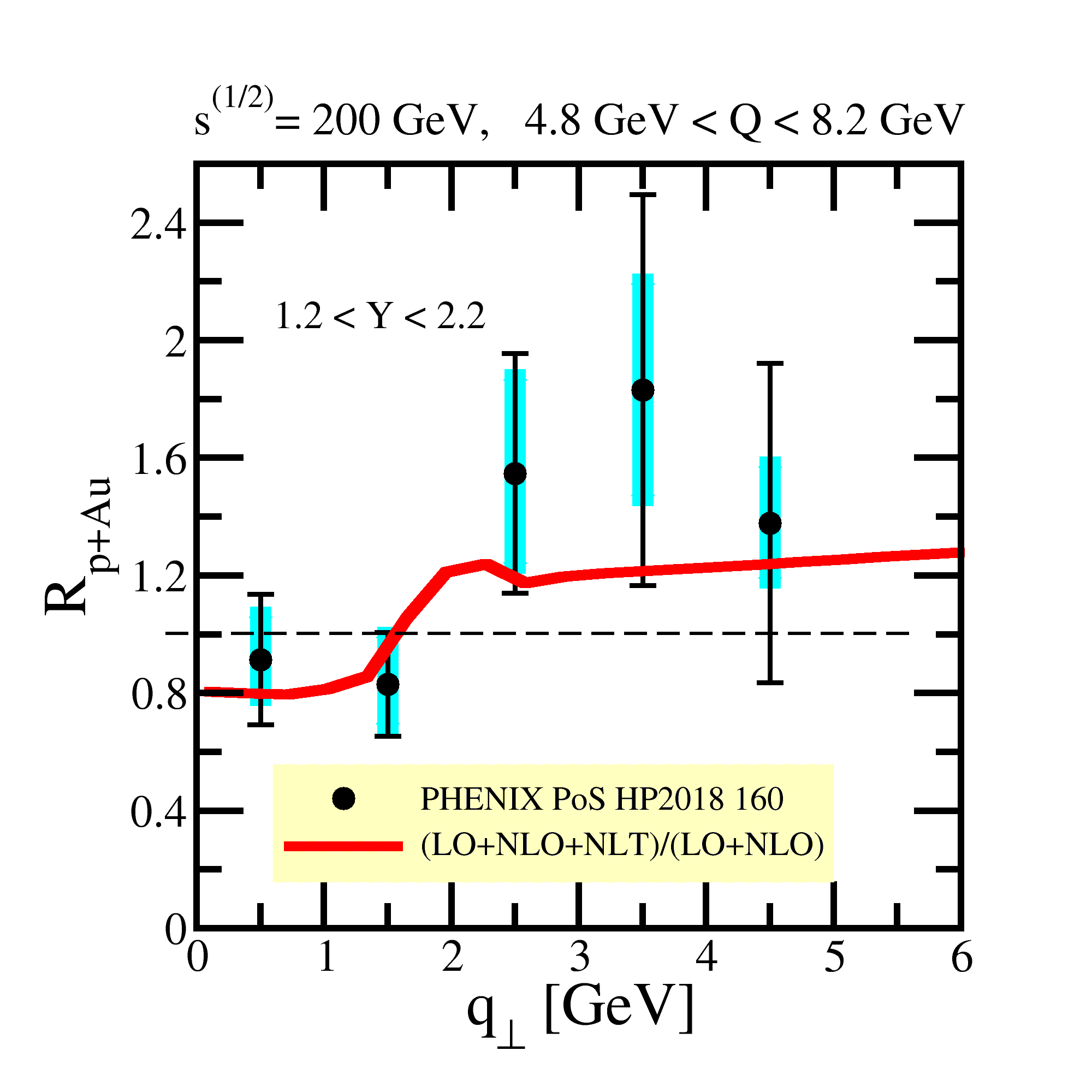}
    \caption{Left: The transverse momentum ($q_\perp$) and rapidity ($Y$) dependent differential cross section for the production of Drell-Yan dilepton pairs with a mass $Q$ between 4.8 and 8.2~GeV (i.e.~between the $J/\Psi$ and the $\Upsilon$ resonances) in $p$-$A$ collisions. Experimental data were measured by the PHENIX collaboration and presented in Ref.~\cite{Leung:2018tql}. The magenta dotted line with filled circles represents the low $q_\perp \ll Q$ contributions for the case of $p$-$A$ and includes the product of a TMDPDF and a nuclear TMDPDF, evolved using the Collins-Soper equation, with a medium modified non-perturbative Sudakov form factor, taken from Refs.~\cite{Alrashed:2021csd,Echevarria:2020hpy}, with $Q_0=3$~GeV and all other parameters the same (see text for details). The dark green dot-dashed line is the same line as in Fig.~\ref{fig:pp-qT-spectra}, and represents the leading twist NLO calculation at high $q_\perp \sim Q$ from the matrix elements in Eqs.~(\ref{eq:NLO_Compton_final}, \ref{eq:NLO_annihilation}), with virtual corrections from Eq.~\eqref{eq:NLO_virtual}. The light green dot-dashed line represents contributions from NLO and next-to-leading twist from the matrix elements in Eqs.~(\ref{eq:qqg-final-result}, \ref{eq:gqg-final-result}, \ref{eq:qgg-final-result}, \ref{eq:ggq-final-result}, \ref{eq:gqq-final-result}, \ref{eq:qqq-final-result}), with the virtual corrections calculated using Eq.~\eqref{eq:NLT_virtual}. All contributions are summed using Eq.~\eqref{eq:positive_sum_match_NLT}, resulting in the solid purple line. Right: The mass number $A$ scaled ratio of differential Drell-Yan cross section in $p$-$A$ to that in $p$-$p$. The solid red line is the ratio of the full contribution from the sum of the low-$q_\perp$ and high-$q_\perp$ terms in $p$-$A$ (purple line in left panel) to the full contribution in the case of $p$-$p$ (solid blue line in Fig.~\ref{fig:pp-qT-spectra}).
    }
    \label{fig:pA-qT}
\end{figure}

In the preceding subsection, we calculated the NLO contribution to the transverse momentum dependent spectrum of Drell-Yan pairs in the case of $p$-$p$ collision. 
The NLO spectrum dominates at large $q_\perp \sim Q$ (where the mass $Q$ is also large, in this case 4.8~GeV$<Q<$ 8.2~GeV). 
This was combined with the resummed LO spectrum, containing TMDPDFs evolved using the Collins-Soper equation, which dominates at small $q_\perp \ll Q$, using a simple matching scheme in Eq.~\eqref{eq:positive_sum_match}. 
In this subsection, we will generalize these to the case of $p$-$A$ collisions.

The evolved TMDPDFs in the resummed low-$q_\perp$ contribution were taken from Ref.~\cite{Alrashed:2021csd}. 
While alternate TMDPDF parameterizations are available, for example, from Ref.~\cite{Aybat:2011zv}, we persist with the formulation from Ref.~\cite{Alrashed:2021csd}, as they provide a straightforward extension to nuclear TMDPDFs (nTMDPDFs), which can be used  for the case of $p$-$A$ collisions. 
The authors of Ref.~\cite{Alrashed:2021csd} assume that the TMD factorization formula at 
$q_\perp \ll Q$ retains the same form in the case of $p$-$A$ collisions as in the case of $p$-$p$ collisions, with the only modification being that TMDPDFs are replaced with nTMDPDFs. 
In this effort, we have gone one step further, and assumed that the entire CSS formula of Eq.~\eqref{CSS-qT} remains the same, with two modifications: first, in the low-$q_\perp$ region,  TMDPDFs are replaced with nTMDPDFs; second, the NLO contribution at large $q_\perp \sim Q$ is replaced with the sum of the NLO term (with nuclear PDFs) and leading contributions at NLO and next-to-leading twist (also with nuclear PDFs). 

In Ref.~\cite{Alrashed:2021csd}, the authors make the additional assumption that the perturbative portions of the evolved TMDPDFs remain unchanged in the nuclear environment. 
Thus, both the perturbative Sudakov form factor, as well as the DGLAP equations that evolve the collinear functions, remain unchanged. The only change is in the non-perturbative Sudakov form factor, given as
\begin{align}
S^{A}_{\mathrm{NP}}(b,Q)
=
g_2(b)\ln\left(\frac{\sqrt{Q}}{\sqrt{Q_0}}\right)
+
g_q^A b^2\;,
\end{align}
where the only change is in the second term where $g_q^A = g_q + A_N(A^{\sfrac{1}{3}} - 1)$. The authors of Ref.~\cite{Alrashed:2021csd} justify this choice with fits to a variety of data, extracting the value of $A_N = 0.016$~GeV$^2$. 
Following these assumptions and using the same value for $A_N$, we obtain the nuclear modified low-$q_\perp$ spectrum, as shown by the magenta dotted line (with solid circles) in the left panel of Fig.~\ref{fig:pA-qT}. We should point out that the nuclear modification is only used on one TMDPDF, as this is for a $p$-$A$ collision. 
Besides the change in the non-perturbative Sudakov factor, we also use nuclear shadowing for the collinear portion of the TMDPDF; shadowing (EPPS16) factors are taken from Ref.~\cite{Eskola:2016oht}.
We point out all lines and experimental data in this $p$-$A$ plot represent the cross section scaled by the number of possible binary collisions, equal to $A$, the mass number of the large nucleus (in this case $Au$ with $A=197$).

At large $q_\perp \sim Q$, there are now two contributions. The larger contribution originates from the leading twist NLO term, from the matrix elements in Eq.~\eqref{eq:NLO_Compton_final} and \eqref{eq:NLO_annihilation}, along with the virtual correction, calculated using Eq.~\eqref{eq:NLO_virtual}. The sum of real and virtual corrections are indicated by the dark green dot-dashed line. The only difference between this and the same line in Fig.~\ref{fig:pp-qT-spectra}, is that the PDF on the $Au$ side has EPPS16 shadowing corrections. 

The smaller contribution at $q_\perp \sim Q$ originates from the next-to-leading twist contributions at NLO. These include the leading 24 diagrams, isolated in Sec.~\ref{Sec:NLO_NLT_diagram_discussion}, that are combined into the three sets of diagrams with soft gluon pre-scattering prior to dilepton production in Eqs.~(\ref{eq:qqg-final-result}, \ref{eq:gqg-final-result}, \ref{eq:qgg-final-result}), and the three sets of diagrams with soft quark (anti-quark) scattering prior to dilepton production in Eqs.~(\ref{eq:ggq-final-result}, \ref{eq:gqq-final-result}, \ref{eq:qqq-final-result}). All of these contributions, along with their virtual corrections, described below, are included in the light green dot-dashed line in Fig.~\ref{fig:pA-qT}. As expected, the higher-twist terms are suppressed by almost a factor of five compared to the leading twist NLO contribution.

The aforementioned six sets of contributions are from real diagrams. 
As for the case at leading twist, we factorize the TMDPDFs into a collinear PDF and a transverse momentum Gaussian as in Eq.~\eqref{eq:simpleTMD} (with $\sigma = 0.4$~GeV$^2$). We drop all factors of the soft transverse momenta: $\vp_{1,\perp}$, $\vp_{2,\perp}$, and $\vk_{\perp}$ from the hard parts in square brackets in Eqs.~(\ref{eq:qqg-final-result}, \ref{eq:gqg-final-result}, \ref{eq:qgg-final-result}, \ref{eq:ggq-final-result}, \ref{eq:gqq-final-result}, \ref{eq:qqq-final-result}), and obtain the sum of all 6 terms in the form
\begin{align}
    f^{NLT}_{\rm Real} (\vq_\perp) &=  \int  dx_A d x_B  dy d^2 p_{1,\perp} d^2 p_{2,\perp} 
    d^2 k_\perp d^2 \ell_\perp 
    \frac{\delta^2 ( \vp_{1,\perp} + \vp_{2,\perp} + \vk_\perp - \vq_\perp - \vec{\ell}_\perp )  h^{NLT}(y,\ell_\perp,x_A, x_B) }{ \ell_\perp^2 } \nonumber \\
    & \times \frac{ e^{ - \frac{ p_{1,\perp}^2  }{ \sigma } } }{\pi \sigma } 
    \frac{ e^{ - \frac{  p_{2,\perp}^2  }{ \sigma } } }{\pi \sigma } 
    \frac{ e^{ - \frac{  k_{\perp}^2  }{ \sigma } } }{\pi \sigma }\;.
\end{align}
One should note the presence of the third Gaussian, a function of the transverse momentum of the soft gluon ($\vk_\perp$), as well as the factor of $\vk_\perp$ in the transverse momentum $\delta$-function. 
In the above expression, all other factors of $x_A$, $x_B$, $y$, $\ell_\perp$, and $q_\perp$ are contained in the  term $h^{NLT}$. 
We also approximate $x_k \simeq x_\sigma = \sfrac{\sigma}{ 2p_2^- p_A^+}$ in the soft PDF in $h^{NLT}$. 
As before, we have extracted the overall factor of $\sfrac{1}{\ell_\perp^2}$. 

Changing integration variables to $\vp_\perp = \vp_{1,\perp} + \vp_{2,\perp} + \vk_\perp$ (and keeping $\vp_{2,\perp}$ and $\vk_\perp$ as is), we can integrate out both $\vp_{2,\perp}$ and $\vk_\perp$.
Simultaneously carrying out the $\ell_\perp$ integral using the $\delta$-function and shifting $\vp_\perp \rightarrow \vp_\perp + \vq_\perp$ yields, 
\begin{align}
    f^{NLT}_{\rm Real} (\vq_\perp)&=  \frac{ e^{ - \frac{ q_{\perp}^2 }{ 3\sigma } } }{ 3 \pi \sigma }
    \int \frac{d p_\perp }{p_\perp}dx_A d x_B dy e^{ - \frac{ p_{\perp}^2 }{ 3\sigma } } 2\pi 
    h^{NLT}( y, p_\perp, x_A, x_B ) I_0 \left( \frac{ 2p_\perp q_\perp }{3\sigma } \right)  .
\label{eq:NLT-pT-integrated}
\end{align}
Comparing the above equation to the case of NLO at leading twist [Eq.~\eqref{eq:NLO-pT-integrated}], one notes that the overall Gaussian now has a width of $3\sigma$ and the argument of the modified Bessel function is also $\sfrac{2}{3}$ times that in Eq.~\eqref{eq:NLO-pT-integrated}. 

The imaginary part of the NLO next-to-leading twist contribution is obtained using unitarity as
\begin{align}
    f^{NLT}_{\rm Virtual}(\vq_\perp) &= - \frac{ e^{ - \frac{ q_{\perp}^2 }{ 3\sigma } } }{ 3 \pi \sigma }
    \int d^2 q_\perp
    f^{NLT}_{\rm Real} (\vq_\perp)\;,  \label{eq:NLT_virtual}
\end{align}
where the width of the virtual correction is the same as the factor in the real correction ($=3\sigma$). Adding the real and virtual parts of the next-to-leading-order-next-to-leading-twist (NLONLT) contribution yields the light green dot-dashed line in the left panel of Fig.~\ref{fig:pA-qT}. The larger width of the virtual correction leads to the positive shift of the maximum of the NLONLT line by about $\sqrt{\sigma}$ from the maximum of the NLO line. 

The shifted bump from the NLONLT leads to an additional increase in the full cross section, obtained using the same matching procedure as for the case of $p$-$p$, 
\begin{align}
    d \sigma^{pA}_{\rm total} &= \theta(d\sigma^{pA}_{\rm q_\perp \ll Q} ) d\sigma^{pA}_{\rm q_\perp \ll Q} 
    + \theta(d\sigma^{NLO}_{\rm q_\perp \sim Q} ) d\sigma^{NLO}_{\rm q_\perp \sim \rm Q}
  + \theta(d\sigma^{NLONLT}_{\rm q_\perp \sim Q} ) d\sigma^{NLONLT}_{\rm q_\perp \sim \rm Q}\;,
    \label{eq:positive_sum_match_NLT}
\end{align}
where we have neglected to write the superscript $pA$ in the second and third terms. This slight bump around 2~GeV is more clearly visible in the ratio of cross sections, scaled by the mass number $A$ of the large nucleus. This is presented in the right panel of Fig.~\ref{fig:pA-qT}. Beyond the bump around 2~GeV, the ratio of cross sections remains nearly constant as a function of the transverse momentum $q_\perp$.

The $A$ scaled ratio of cross sections, presented in the right panel of Fig.~\ref{fig:pA-qT}, displays an interesting property. There clearly seem to be two different slopes in the ratio as a function of $q_\perp$: a shallow slope at very low $q_\perp \ll Q$, which begins to rise sharply around $q_\perp = 1.5$~GeV, and then transitions with a bump around 2~GeV into an almost constant plateau. This is manifest from the theoretical calculation, as we have one formalism for $q_\perp < 1.5$~GeV, transitioning to a different formalism for $q_\perp > 1.5$~GeV. It is interesting that a similar pattern also seems to be suggested by the data. While this one data set may not make this point definitive, a variety of similar data at lower energy $p$-$A$ collisions~~\cite{NA10:1987azm,Alde:1990im,NuSea:1999egr,Leung:2018tql} bear this trend of the ratio starting below unity at small $q_\perp$, then rising sharply around 2 GeV and then either settling into a plateau or dropping slowly at large $q_\perp$. 
At the very least, the data in the right panel of Fig.~\ref{fig:pA-qT} do strongly indicate two different ratios, below unity at $q_\perp < 1.5$~GeV and above unity and remaining near constant for $q_\perp > 1.5$~GeV (with a possible bump-like structure in the transition region).

%% file: summary_outlook.tex

In this paper, we have presented a new calculation of Drell-Yan dilepton production
at large transverse momentum, $\Lambda_{\rm QCD} \ll q_\perp \sim Q$, in $p$-$A$
collisions, at next-to-leading order (NLO) in the hard process and at
next-to-leading twist (NLT) in the nuclear-enhanced multiple scattering expansion.
The incoming hard parton from the proton interacts with two nucleons; it undergoes a soft scattering off a gluon,
or off a quark (anti-quark), in one nucleon of the nucleus, before the hard process in a second nucleon leading to the production of a virtual photon with a large $q_\perp \sim Q \gg \Lambda_{\rm QCD}$ and
a recoiling hard parton. 
These calculations at large $q_\perp$ were then matched with calculations carried out using the known formalism at low-$q_\perp$, involving TMDPDFs evolved with the Collins-Soper equation~\cite{Alrashed:2021csd}. 
The goal was to demonstrate that the nuclear mass number ($A$) scaled ratio of the $q_\perp$ dependent spectrum in $p$-$A$ to that in $p$-$p$ undergoes a jump from a value below unity to a value above unity, with or without a bump around $q_\perp \simeq 2$~GeV. 
Our calculations indicate that the ratio is nearly constant both before the jump and after. 
Our calculated ratio at low-$q_\perp \ll Q$ is consistent with the calculations in Ref.~\cite{Alrashed:2021csd}, whose parameterization we have adopted for the low-$q_\perp$ part of the calculation.

The calculations presented in this paper fill a void in the canon of available calculations of Drell-Yan in $p$-$p$ and $p$-$A$. 
Under the framework of the Collins-Soper equation, there exist calculations of the Drell-Yan spectrum at low-$q_\perp \ll Q$ involving evolved TMDPDFs~\cite{Alrashed:2021csd,Aybat:2011zv,Echevarria:2020hpy}, and calculations at fixed order at high-$q_\perp \sim Q$~\cite{Bacchetta:2019tcu}. 
The resummed low-$q_\perp$ calculations have been extended to $p$-$A$.
However, there has been no fixed order, next-to-leading twist calculation for the high-$q_\perp$ portion in $p$-$A$. 
The current paper addresses this need. 
It also suggests a phenomenological enhancement by trying to suggest a matching methodology that allows a smooth transition from the low-$q_\perp$ resummed calculations to the fixed order high-$q_\perp$ calculations.

An exception to the statement in the above paragraph would be calculations in Ref.~\cite{Ke:2024ytw}, where SCET-Glauber theory~\cite{Idilbi:2008vm,Ovanesyan:2011xy} was used to describe the entire $q_\perp$ range of the dilepton spectrum in $p$-$A$ Drell-Yan. The authors consistently find a rising ratio of the $A$ scaled spectrum in $p$-$A$ to that in $p$-$p$, for all energies studied. Their ratio does not saturate at high-$q_\perp$, in contradiction with most of the available data. This may be indicative of the fact that SCET assumptions, particularly with regard to collinear emission, may not hold at $q_\perp \sim Q$.

The current effort attempts to address the entire range of $q_\perp$ within the ambit of the Collins-Soper-Sterman equation, with the focus being on the high $q_\perp$ region in $p$-$A$. This involves the computation of a large number of next-to-leading twist (NLT) contributions. 
While there are only 2 diagrams at LO and NLT, at NLO and NLT there are 128 central cut diagrams that involve soft gluon or
soft quark (anti-quark) scattering (Figs.~\ref{fig:NLONLT-qqbar-soft-G-t-u-channel}--\ref{fig:qqq}). From these, we have identified the most leading contributions. The key
organizing principle is that a diagram is leading only if it combines a length
enhancement, $\propto R^- \sim A^{1/3}$, with a soft parton at the smallest possible
momentum fraction, $x_k = k_\perp^2/(2p_2^- p_A^+)$. This happens only when the soft
scattering is entirely separate from, and before, the hard process in which a hard
parton recoils against the dilepton. If the soft scattering takes place inside the
hard process, the soft momentum fraction picks up factors of $\vec{\ell}_\perp$ and
is no longer small. If the soft scatterings in the amplitude and the complex
conjugate sit on opposite sides of the hard vertex, the soft partons are confined to
the nucleon that hosts the hard process and there is no length enhancement. Within these criteria, we find that only 24
of the 128 central cut diagrams are leading. In this first effort, we only include these 24 leading diagrams and ignore the remainder. These fall into six classes, and their hard
parts reduce to both typical and novel contributions (see Secs.~\ref{Sec:NLO_NLT_leading} and \ref{Sec:NLO_NLT_leading_Q}). Most importantly, they involve regular \emph{forward} TMDPDFs, which we factorize into a Gaussian with a width of $\sigma = 0.4$~GeV$^2$, consistent with the width from the low-$q_\perp$ sector, and a regular collinear PDF. As a result, the numerical evaluation of the high-$q_\perp$ sector is parameter free for both $p$-$p$ and $p$-$A$. 
The asymmetric (left and right cut) double-scattering diagrams which have the same leading
structure contribute at $k_\perp\!=\!0$ with a negative sign, serving to restore unitarity in
the transverse momentum distributions (Sec.~\ref{Sect_non_central}).

For numerical estimates we combined these results with the
Collins-Soper-Sterman resummed cross section at $q_\perp \ll Q$, using nuclear
TMDPDFs with a medium-modified non-perturbative Sudakov factor and EPPS16 nuclear
PDFs~\cite{Eskola:2016oht}. For the regular collinear PDFs we use the CT14 parametrization~\cite{Dulat:2015mca}. We used a simple matching scheme that adds the positive parts of the
low-$q_\perp$ and high-$q_\perp$ contributions, together with a unitarity-based model
for the virtual corrections. 
Our matching criterion maintains the same non-perturbative transverse width of the TMDPDF in both the low-$q_\perp$ and high-$q_\perp$ sectors ($\sigma = 0.4$~GeV$^2$). 

In $p$-$p$ collisions at $\sqrt{s} = 200$~GeV, this
describes the PHENIX $q_\perp$ spectrum for $4.8 < Q < 8.2$~GeV well. In $p$-Au
collisions, the NLO-NLT contribution is about a factor of five smaller than the
leading twist NLO term at large $q_\perp$. Its wider transverse momentum
distribution, however, moves strength to larger $q_\perp$. As a result, the
$A$-scaled ratio $R_{pAu}$ stays below unity for $q_\perp \lesssim 1.5$~GeV, rises
sharply near $q_\perp \approx 2$~GeV, and then levels off at a nearly constant value
above unity. This pattern follows from the different functional forms that dominate
at low and high $q_\perp$, and it is consistent with the trend in the PHENIX data and
in earlier fixed-target measurements. Given the present experimental uncertainties,
the comparison should be regarded as qualitative.

It goes without saying that there are several assumptions and approximations in this paper which will be improved upon in future work. An incomplete list is as follows:

\emph{The issue of factorization:} Crucial to the ratio at high-$q_\perp$ is the assumption of factorizing the twist-4 matrix element into two twist-2 matrix elements [see Eq.~\eqref{eq:twist-4-to-twist-2}]. We have further assumed that there is minimal correlation between the two nucleons that are struck by the hard parton from the proton. 
In addition, there remains the overarching issue of the assumption that the Collins-Soper-Sterman equation [Eq.~\eqref{CSS-qT}], which decomposes the Drell-Yan $q_\perp$ spectrum into two parts, holds at next-to-leading twist.

 \emph{Matching and virtual corrections:}
  The virtual corrections
  at NLO-NLT, modeled here through unitarity, should be computed explicitly. This may lead to a shift in the matching between the low-$q_\perp$ and high-$q_\perp$ regions. A
  systematic variation of the matching region, the non-perturbative parameters
  ($b_{\max}$, $Q_0$, $g_q$, $A_N$, $\sigma$) and the factorization and
  renormalization scales is needed. This would show how robust the predicted
  structure in $R_{pA}$ is and provide a theoretical uncertainty band.

\emph{Realistic TMDPDFs at large $q_\perp$:}
  At high $q_\perp$ we used TMDPDFs factorized into a collinear PDF and a fixed-width
  Gaussian. Evolved TMDPDFs, with correlated $x$, $k_\perp$, and scale dependence, and
  nuclear TMDPDFs for the soft scattering partons, should be used in both regions. We did not carry out a full integration over $\vk_\perp$, and instead approximated $x_k = \sfrac{k_\perp^2}{2p_A^+ p_2^-} \sim \sfrac{\sigma}{2p_A^+ p_2^-}$. While this was helpful in the numerical portion of the $p$-$A$ calculation, it should be studied more carefully in future efforts. 
  This, along with the variation of parameters above, will require a more serious numerical approach in a future effort.

\emph{Small-$x$ dynamics and coherence:}
  The leading contributions at next-to-leading twist come from the scattering off soft partons at very small $x_k \approx 10^{-4} - 10^{-3}$. It is not clear if the coherence length of the exchanged parton can approach the nuclear size in this region. 
  While comparisons of NLO-DGLAP to the HERA $e$-$p$ DIS data~\cite{H1:2009pze} indicate that saturation effects may not have set in around $x \sim 10^{-4}$, the presence of nuclear effects may lead to modifications of the presented results~\cite{Baier:2004tj}. Alternate studies using a saturation based approach have been carried out and applied to lower energy Drell-Yan data~\cite{Johnson:2006wi}. However, these authors did not address the entire $q_\perp$ spectrum.

 \emph{Off-forward distributions and factorization:}
  We assumed that transverse off-forwardness within a nucleon is negligible. We further assumed that
  the cross section factorizes into multiple forward TMDPDFs at NLT. This is only true for the leading terms, where the soft scattering is far removed from the hard process. Sub-leading terms explicitly involve off-forward distributions. The role of generalized
  TMDPDFs will be explored in a future effort. The incorporation of the subleading terms will also naturally introduce energy loss of the hard partons. Given that these are subleading in the $q_\perp$ distribution, it is not clear what role these will play (however, see Refs.~\cite{Gavin:1991qk,Guo:1997it,Xing:2011fb}).

 \emph{Phenomenology across energies and systems:}
  The calculation should be extended to the lower-energy fixed-target data (NA10,
  E772, E866/NuSea, E906/SeaQuest), where the bump-like structure in the ratio was
  first observed, and to $p$-Pb collisions at the LHC once $q_\perp$-differential
  Drell-Yan spectra are available. These comparisons will test the energy dependence
  of the location and height of the structure in $R_{pA}$. The same formalism, in some sense,  applies to semi-inclusive DIS on nuclei at large transverse momentum, which will be
  measured with high precision at the Electron-Ion Collider, and can also be extended to
  $A$-$A$ collisions. It has also been suggested that the increased transverse momentum in $p$-$A$ collisions may lead to some of the novel effects seen in these collisions, such as the elliptic anisotropy at high-$p_T$~\cite{Soudi:2023epi,Soudi:2024slz}.

The present work provides the complete set of leading diagrams, their hard
coefficients, and a first numerical estimate of nuclear-enhanced higher twist effects
on high-$q_\perp$ Drell-Yan production in $p$-$A$ collisions (within the Collins-Soper-Sterman framework). They provide the first realistic explanation of the jump (or bump) like structure in the Drell-Yan $R_{pA}$ as a function of $q_\perp$. Unlike similar attempts, the current calculation is parameter free (the parameters in the low-$q_\perp$ portion were already determined in Ref.~\cite{Alrashed:2021csd}). With the improvements listed above, these
results provide a basis for a quantitative description of the transverse momentum
dependence of Drell-Yan production in $p$-$A$ collisions over the full $q_\perp$
range.